\documentclass[
    aps,
    prx,
    superscriptaddress,
    twocolumn,
    a4paper,
    floatfix,
    longbibliography
]{revtex4-2}

\usepackage{tikz}
\usepackage{pgfplots}
\usepackage{bm}
\usepgfplotslibrary{groupplots}
\pgfplotsset{compat=1.18}

\usepackage[american]{babel}

\usepackage{svg}

\usepackage{amsmath}
\usepackage{amssymb}
\usepackage{graphicx}
\usepackage[caption=false]{subfig}
\usepackage{color}
\usepackage[percent]{overpic}
\usepackage{bm}
\usepackage{rotating}

\usepackage{hyperref}

\usepackage{calligra}

\usepackage{pbox}
\usepackage{array}
\usepackage{physics}
\usepackage{mathtools}
\usepackage{enumerate}
\usepackage{leftidx}
\usepackage{comment}
\usepackage{booktabs}
\usepackage{cancel}

\usepackage[scr=boondox,
            cal=esstix]
           {mathalpha}

\usepackage{xcolor}

\usepackage{enumitem}

\usepackage[normalem]{ulem}

\usepackage{float}

\usepackage{cleveref}

\DeclareFontFamily{U}{BOONDOX-calo}{\skewchar\font=45 }
\DeclareFontShape{U}{BOONDOX-calo}{m}{n}{
  <-> s*[1.05] BOONDOX-r-calo}{}
\DeclareFontShape{U}{BOONDOX-calo}{b}{n}{
  <-> s*[1.05] BOONDOX-b-calo}{}
\DeclareMathAlphabet{\mathcalboondox}{U}{BOONDOX-calo}{m}{n}
\SetMathAlphabet{\mathcalboondox}{bold}{U}{BOONDOX-calo}{b}{n}
\DeclareMathAlphabet{\mathbcalboondox}{U}{BOONDOX-calo}{b}{n}

\newcommand{\ii}{\mathrm{i}}
\newcommand{\kk}{\mathrm{k}}
\newcommand{\ddd}{\mathrm{d}}

\usepackage{suffix}

\usepackage[export]{adjustbox}%

\DeclareMathOperator{\e}{\mathrm{e}}

\DeclareFontFamily{OMS}{oasy}{\skewchar\font48 }
\DeclareFontShape{OMS}{oasy}{m}{n}{%
         <-5.5> oasy5     <5.5-6.5> oasy6
      <6.5-7.5> oasy7     <7.5-8.5> oasy8
      <8.5-9.5> oasy9     <9.5->  oasy10
      }{}
\DeclareFontShape{OMS}{oasy}{b}{n}{%
       <-6> oabsy5
      <6-8> oabsy7
      <8->  oabsy10
      }{}
\DeclareSymbolFont{oasy}{OMS}{oasy}{m}{n}
\SetSymbolFont{oasy}{bold}{OMS}{oasy}{b}{n}

\DeclareMathSymbol{\smallleftarrow}     {\mathrel}{oasy}{"20}
\DeclareMathSymbol{\smallrightarrow}    {\mathrel}{oasy}{"21}
\DeclareMathSymbol{\smallleftrightarrow}{\mathrel}{oasy}{"24}

\DeclareMathAlphabet\mathbfcal{OMS}{cmsy}{b}{n}

\RequirePackage[normalem]{ulem}
\RequirePackage{color}\definecolor{RED}{rgb}{1,0,0}\definecolor{BLUE}{rgb}{0,0,1}

\providecommand{\DIFaddbegin}{}
\providecommand{\DIFaddend}{}
\providecommand{\DIFdelbegin}{}
\providecommand{\DIFdelend}{}

\providecommand{\DIFaddbeginFL}{}
\providecommand{\DIFaddendFL}{}
\providecommand{\DIFdelbeginFL}{}
\providecommand{\DIFdelendFL}{}

\newcommand{\DIFscaledelfig}{0.5}
\RequirePackage{settobox}
\RequirePackage{letltxmacro}
\newsavebox{\DIFdelgraphicsbox}
\newlength{\DIFdelgraphicswidth}
\newlength{\DIFdelgraphicsheight}
\LetLtxMacro{\DIFOincludegraphics}{\includegraphics}
\newcommand{\DIFaddincludegraphics}[2][]{{\color{blue}\fbox{\DIFOincludegraphics[#1]{#2}}}}
\newcommand{\DIFdelincludegraphics}[2][]{%
\sbox{\DIFdelgraphicsbox}{\DIFOincludegraphics[#1]{#2}}%
\settoboxwidth{\DIFdelgraphicswidth}{\DIFdelgraphicsbox}
\settoboxtotalheight{\DIFdelgraphicsheight}{\DIFdelgraphicsbox}
\scalebox{\DIFscaledelfig}{%
\parbox[b]{\DIFdelgraphicswidth}{\usebox{\DIFdelgraphicsbox}\\[-\baselineskip] \rule{\DIFdelgraphicswidth}{0em}}\llap{\resizebox{\DIFdelgraphicswidth}{\DIFdelgraphicsheight}{%
\setlength{\unitlength}{\DIFdelgraphicswidth}%
\begin{picture}(1,1)%
\thicklines\linethickness{2pt}
{\color[rgb]{1,0,0}\put(0,0){\framebox(1,1){}}}%
{\color[rgb]{1,0,0}\put(0,0){\line( 1,1){1}}}%
{\color[rgb]{1,0,0}\put(0,1){\line(1,-1){1}}}%
\end{picture}%
}\hspace*{3pt}}}
}
\LetLtxMacro{\DIFOaddbegin}{\DIFaddbegin}
\LetLtxMacro{\DIFOaddend}{\DIFaddend}
\LetLtxMacro{\DIFOdelbegin}{\DIFdelbegin}
\LetLtxMacro{\DIFOdelend}{\DIFdelend}
\DeclareRobustCommand{\DIFaddbegin}{\DIFOaddbegin \let\includegraphics\DIFaddincludegraphics}
\DeclareRobustCommand{\DIFaddend}{\DIFOaddend \let\includegraphics\DIFOincludegraphics}
\DeclareRobustCommand{\DIFdelbegin}{\DIFOdelbegin \let\includegraphics\DIFdelincludegraphics}
\DeclareRobustCommand{\DIFdelend}{\DIFOaddend \let\includegraphics\DIFOincludegraphics}
\LetLtxMacro{\DIFOaddbeginFL}{\DIFaddbeginFL}
\LetLtxMacro{\DIFOaddendFL}{\DIFaddendFL}
\LetLtxMacro{\DIFOdelbeginFL}{\DIFdelbeginFL}
\LetLtxMacro{\DIFOdelendFL}{\DIFdelendFL}
\DeclareRobustCommand{\DIFaddbeginFL}{\DIFOaddbeginFL \let\includegraphics\DIFaddincludegraphics}
\DeclareRobustCommand{\DIFaddendFL}{\DIFOaddendFL \let\includegraphics\DIFOincludegraphics}
\DeclareRobustCommand{\DIFdelbeginFL}{\DIFOdelbeginFL \let\includegraphics\DIFdelincludegraphics}
\DeclareRobustCommand{\DIFdelendFL}{\DIFOaddendFL \let\includegraphics\DIFOincludegraphics}
\RequirePackage{listings}
\RequirePackage{color}
\lstdefinelanguage{DIFcode}{
  moredelim=[il][\color{red}\sout]{\%DIF\ <\ },
  moredelim=[il][\color{blue}\uwave]{\%DIF\ >\ }
}
\lstdefinestyle{DIFverbatimstyle}{
	language=DIFcode,
	basicstyle=\ttfamily,
	columns=fullflexible,
	keepspaces=true
}
\lstnewenvironment{DIFverbatim}{\lstset{style=DIFverbatimstyle}}{}
\lstnewenvironment{DIFverbatim*}{\lstset{style=DIFverbatimstyle,showspaces=true}}{}

\begin{document}

	\title{Theory of finite-mirror effects in open optical resonators
 }

	\author{Jannik Str\"ohle}
	\affiliation{Institut f{\"u}r Quantenphysik and Center for Integrated Quantum
    Science and Technology (IQST), Universit{\"a}t Ulm, Albert-Einstein-Allee 11, D-89069 Ulm, Germany}
        \author{Michael Gaida}
	\affiliation{Institut f{\"u}r komplexe Quantensysteme, Universit{\"a}t Ulm, Albert-Einstein-Allee 11, D-89069 Ulm, Germany}
        \author{Benjamin A. Stickler}
	\affiliation{Institut f{\"u}r komplexe Quantensysteme, Universit{\"a}t Ulm, Albert-Einstein-Allee 11, D-89069 Ulm, Germany}

\begin{abstract}

Precision experiments with atoms, molecules, and nanoparticles in optical cavities require a quantitative understanding of their coupling to the intra-cavity light field. In situations of highly directional radiation and for microscale resonators, the finite extension of the cavity mirrors can become relevant. Here, we show how finite-mirror effects can be accounted for by developing a quasinormal-mode framework for resonators formed by two spherical, perfectly conducting mirrors, which yields resonances, losses, and the full Green's tensor within one formulation. Accounting also for diffraction on the resonator edges yields a reliable numerical framework including fast convergence for mirrors of comparable size to the resonator fields' extent on the mirrors. Based on this, we find analytic corrections with the paraxial resonator modes and resonances at leading order. We validate our results by an independent perfectly-matched-layer solver, thereby confirming large deviations to a mode overcounting model in the bright-state cooperativity.
\end{abstract}

\maketitle



\section{Introduction}

Open optical resonators formed by two curved mirrors are a central platform of cavity QED~\cite{Haroche,Mabuchi,Walther,Reiserer2015}. 
For single emitters, the cavity channels the emission of atoms~\cite{Doherty,Miller,Gallego2018}, ions~\cite{Takahashi2020,Begley2016}, and solid-state emitters in tunable microcavities~\cite{Najer,Tomm2021,Riedel2017} into a single mode. This enables deterministic single-photon sources~\cite{Kuhn2002,McKeever2004,Keller2004}, nondestructive state detection~\cite{Bochmann2010,Gehr2010}, and atom--photon gates and state transfer as building blocks of quantum networks~\cite{Ritter2012,Reiserer2014,Kimble2008,Reiserer2015}.
Ensembles coupled to such a mode are used for entanglement-enhanced metrology~\cite{Leroux2010,Hosten2016,Greve}, for many-body physics with quantum gases~\cite{Brenecke,Baumann2010,Ritsch,Mivehvar2021}, and, more recently, for cavity readout and cavity-mediated interactions in tweezer arrays~\cite{Deist2022,Cosimo1}. In levitated optomechanics, coherent scattering of the trapping light into the cavity mode cools dielectric nanoparticles to the motional ground state~\cite{Delic2020,Piotrowski2023,Dania2025,Troyer2026}.

With increasing complexity of cavity QED applications and the transition to microscale optical cavities, an accurate description of the electromagnetic field in open resonators becomes unavoidable. 
However, this requires solving the Helmholtz equation in presence of two finite mirrors, for which eigenfunctions and eigenfrequencies are in general not accessible.

To render the underlying electromagnetic problem analytically tractable, several approximations are commonly employed. The most widely used description combines the paraxial approximation with the assumption of infinitely extended mirrors and has proven remarkably successful~\cite{Kogelnik,Siegman,Hunger,Kleckner2010}. It neglects, however, corrections beyond the paraxial approximation as well as diffraction at the mirror edges. These deviations become appreciable in two regimes. First, nonparaxial corrections shift the resonances once the radius of curvature of the mirrors is no longer large compared with the optical wavelength~\cite{Zeppenfeld2010,VanExter2022,Hissink2022}. Second, if the mirror extent becomes comparable to the extent of the beam in the mirror plane, the finite aperture causes diffraction losses and can couple the modes of the paraxial description~\cite{Benedikter,Clip2,Vajente}. 
Both regimes are reached in microcavities: to obtain small mode volumes and hence strong coupling at a fixed optical wavelength, the radii of curvature and the diameters of the mirrors are reduced until neither the wavelength nor the beam diameter on the mirror is small compared with them~\cite{Hunger,Benedikter,Najer}. 
The increasing progress in miniaturized and integrated optical systems~\cite{Trupke,Colombe2007,Bitarafan2017,FFPC} therefore raises the question of how far the resulting electromagnetic fields can be accurately described as required for cavity QED experiments.~\cite{Benedikter,Mahrous2025}.

A further approximation commonly employed in cavity QED is to describe the electromagnetic field in terms of discrete cavity modes supplemented by a free-space continuum~\cite{Ritsch, Plankensteiner2017}. Such an additive description, however, counts the emission into the solid angle subtended by the mirrors twice, once in the cavity mode and once in the free-space continuum, which is known as the overcounting of modes~\cite{Gonzalez,TanjiSuzuki2011,Reiserer2015,walls2008quantum,cohen1992atom}.
That the emission into this solid angle deviates strongly from its free-space value is long known: early experiments found it enhanced or suppressed by more than an order of magnitude~\cite{Heinzen2}, and additive descriptions are expected to fail once the mirrors intercept a sizable part of the emission~\cite{Blaha2024,Lednev2026}.
This is especially problematic for emitters distributed along the optical axis, e.g., by ion strings~\cite{Begley2016} or atoms in intracavity lattices~\cite{Ritsch}, and mirrors small enough for clipping to matter are typical of fiber and micro-cavities~\cite{Hunger,Colombe2007}, as in these problems observables strongly radiating into the mirror caps are realized.

Without the approximations discussed above, the field has in general to be obtained numerically, mostly with finite-element solvers using perfectly matched layers (PMLs)~\cite{Berenger1994,Kim,LalaneDivQNM}. As the computation time grows rapidly with decreasing grid spacing, one relies on extrapolation methods to narrow down the solutions of these solvers. On top of this, the artificial boundary layers introduced to account for the radiation condition can produce spurious roots, which have to be sorted out afterwards by scans of the PML parameters or more advanced techniques~\cite{JuanCarlos,Kim}. 

Between these two extremes, only few approaches exist. The most prominent is the round-trip Fresnel integral equation of Fox and Li~\cite{FoxLi,Siegman}, from which the modes of finite mirrors, their diffraction losses, and mode mixing are obtained~\cite{Clip1,Clip2,Clip3,Benedikter}; in the simplest case, the losses are estimated by truncating Gaussian modes at the mirror aperture~\cite{Vajente}.
These descriptions rest on the paraxial approximation and on Kirchhoff boundary conditions, which neglect the field behavior at the mirror edges~\cite{Meixner}, and treat the light passing the mirror edges as a loss. These boundary conditions yield the modes and their round-trip losses but no Green's tensor, which is required to describe the coupling of an emitter to the open directions and to avoid the overcounting of modes.

For a full description of this problem, however, solutions of the Helmholtz equation satisfying the boundary conditions on the finite mirrors and radiation conditions~\cite{Sommerfeld,Silver,Mueller} in the far field have to be obtained. This naturally leads to quasinormal modes (QNMs), the eigensolutions of the Helmholtz equation that satisfy the boundary conditions on the mirrors and the outgoing radiation condition. These are well established for nanophotonic resonators~\cite{LalaneDivQNM,Kristensen2,Sauvan}, but, to our knowledge, have not yet been applied to resonators with finite mirrors. In this work, we close this gap with a QNM description of open resonators with finite mirrors, which yields resonances, losses, and the full Green's tensor within one framework.
Whereas linewidths commonly enter as phenomenological parameters~\cite{Reiserer2015,cohen1992atom,walls2008quantum,TanjiSuzuki2011}, here they follow directly from the complex poles of the Green's tensor, whose residues are given by the QNMs~\cite{Muljarov2,Kristensen2,LalaneDivQNM}. These poles provide both the resonance frequencies and, by their imaginary parts, the linewidths of the finite-mirror resonator.
In a scalar description, resonances and Green's tensor are expressed by single-layer potentials on the mirror surfaces~\cite{MORSE,Kress,Stephan1987} and the free-space scalar Green's function. As our formulation is built on the free-space Green's function, which satisfies the radiation condition by construction~\cite{Sommerfeld,Mueller}, no artificial absorbing layers are needed, in contrast to PML-based solvers~\cite{Berenger1994,LalaneDivQNM}. 
An explicit formulation of the QNMs asymptotics on the mirror edges~\cite{Mittra,Calderon,Hanel} and a suited expansion into Chebyshev polynomials yields a fast converging numerical alternative to the named PML routines. 

Nevertheless, the solution method described above remains numerical: the poles follow from a root search in the complex plane, and the dependence of poles and QNMs on the mirror geometry is not explicit. High-finesse resonators are instead commonly described by the Hermite--Gaussian or Laguerre--Gaussian modes of infinite mirrors~\cite{Kogelnik}, supplemented by the clipping loss to account for the finite apertures~\cite{Clip2,Clip3,Wissenberg}. With a semi-analytical framework we bridge both descriptions by an aperture-corrected Gaussian approach. 

Our semi-analytical description reproduces the Gaussian modes for mirrors large compared with the beam on the mirror and remains reliable for mirrors only slightly larger than the beam. The description consists of two parts. An analytic finite-mirror correction follows from projecting the Gaussian modes onto the mirrors, and a semi-analytic edge correction imposes the edge condition at the cost of only a few quadratures over the mirror surface. The non-resonant remainder of the QNM expansion replaces the free-space continuum of additive descriptions and thereby resolves the overcounting of modes.

We validate the poles and emission rates of both the full description and the aperture-corrected Gaussian description against an independent PML solver. Compared with an additive description that combines the same cavity poles with the free-space continuum, our semi-analytic approach reduces the error in the peak cooperativity of a single emitter from 13--15\,\% to about 4\,\%. For a collective excitation of dipoles along the optical axis, the additive description predicts twice the loss of the excitation, whereas our description stays within 7\,\% of the exact solution of Maxwell's equations. This deviation does not decrease for larger mirrors, which increases the cavities quality factor, but also intercept a larger part of the emission.

This paper is organized as follows: In Sec.~\ref{SecFirst}, we summarize our main findings by comparing our full and semi-analytical descriptions with an overcounting model and a PML solver by means of single- and multiple-dipole cooperativities. Section~\ref{THEORY} lays the theoretical foundation, starting from Maxwell's equations for perfect electric conductors and decomposing the Green's tensor into QNMs and a non-resonant remainder. In Sec.~\ref{SecBIE}, we derive a boundary integral equation for the scalar QNMs and discretize it in a Chebyshev basis that contains the edge asymptotics, which yields the resonance condition. Section~\ref{FullModel} applies this full description to a 2D and a 3D resonator and evaluates its poles, QNMs, and remainder. In Sec.~\ref{EffModel}, we project the infinite-mirror solution onto the finite mirrors and construct the aperture-corrected Gaussian description. Section~\ref{SecCorrections} derives explicit poles and residues from this description and validates them against the full description and the PML solver. We conclude in Sec.~\ref{Summary} with a summary of our results and a brief outlook.

\section{Main results}
\label{SecFirst}

\begin{figure}[t]
\centering
\includegraphics[width = \linewidth]{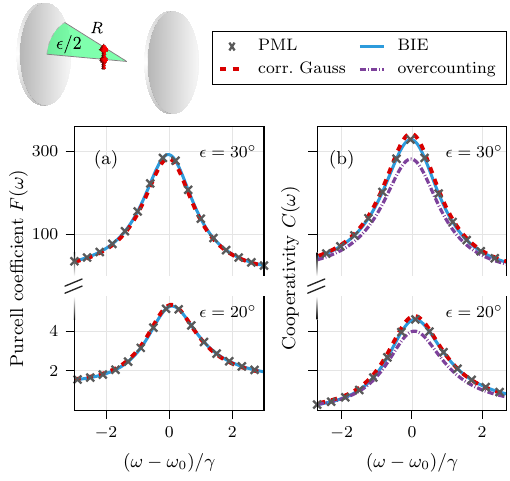}
\caption{Right upper corner: Open resonator formed by two identical spherical PEC mirrors with radius of curvature $R$, separated by the distance $L$ and each extending over the angle $\epsilon$. A dipole oriented transverse to the optical axis is placed at the cavity center. Panel (a): Purcell coefficient of this dipole on a logarithmic scale as a function of  wavenumber $\omega$ around $\omega_{\bm j}= c\mathrm{Re}\,\kappa_{\bm j}$ of the resonance $\kappa_{\bm j}$, with $\bm j=(17,0,0)$, for $\epsilon=20^\circ$ and $30^\circ$ and $g=1-L/R=0.3$. We compare the full description based on the boundary integral equation (BIE) and an independent perfectly matched layer (PML) solver with our semi-analytical approach (aperture-corrected Gaussian ). Panel (b).
Cooperativity $C (\omega)$, Eq.~\eqref{EqCoopResults}, versus its detuning from the resonance in units of the half width $\gamma$, for $\epsilon=30^\circ$ (top) and $20^\circ$ (bottom) and $g=0.3$. All descriptions use the pole of the full approach (BIE) and differ in the denominator of Eq.~\eqref{EqCoopResults}. For the PML solver, the remainder is the total emission rate minus the BIE pole term.
}
\label{FigPRL1}
\end{figure}

We consider an open paraxial resonator formed by two identical spherical mirrors with radius of curvature $R$, separated by the distance $L$ and each extending over the angle $\epsilon$, cf.~Fig.~\ref{FigPRL1}~(a). 
The mirrors are taken as perfect electric conductors so that the linewidth of resonant cavity modes is fully determined by effects by the finite aperture.

The response of emitters placed between the mirrors is fully determined by the retarded transverse Green's tensor $\mathsf{G}_{\mathrm{k}}(\bm r,\bm r')$. It has to satisfy the PEC boundary condition on the mirrors and the outgoing radiation condition far away from the resonator. Analytically continued to complex wavenumbers, it has poles $\kappa_{\bm j} = k_{\bm j} - \ii \gamma_{\bm j}$ in the lower half plane, with multi-index $\bm j$, which constitute the resonances of the open resonator: $k_{\bm j}$ gives the position and $\gamma_{\bm j}$ the half width of the resonance. Around a pole $\kappa_{\bm j}$, the Green's tensor decomposes as
\begin{equation}
    \mathsf{G}_{\mathrm{k}}(\bm r,\bm r') = \sum_{\mathrm p}
    \frac{\bm u_{\bm j,\mathrm p}(\bm r)\otimes\bm u_{\bm j,\mathrm p}(\bm r')}{\kappa_{\bm j} - \mathrm{k}}
    + \mathsf{R}_{\mathrm{k}}(\bm r,\bm r'),
    \label{GreensTensorResults}
\end{equation}
where the quasinormal modes (QNMs) $\bm u_{\bm j,\mathrm p}$ solve the homogeneous problem at $\mathrm k = \kappa_{\bm j}$ with the same boundary and radiation conditions, and the sum runs over the degenerate polarizations $\mathrm p$. All other contributions are contained in the remainder $~\mathsf{R}_{\mathrm{k}}$. 

The decomposition~\eqref{GreensTensorResults} is a Laurent expansion and therefore unique. It defines the cavity (quasi) mode and its coupling to emitters without any fitting procedure.

For the resonant part, we construct the QNMs from scalar QNMs $\phi_{\bm j}$, $\bm u_{\bm j,\mathrm p}\simeq\phi_{\bm j}\,\bm e_{\mathrm p}$, with $\bm e_{\mathrm p}$ a polarization vector transverse to the optical axis, cf.\ Eqs.~\eqref{PertSeries} and~\eqref{Eq15}. This is exact in 2D and holds up to order $1/|\kappa_{\bm j}R|\approx10^{-2}$ in 3D for the parameters considered in Fig.~\ref{FigPRL1}~(a).

The remainder $\mathsf{R}_{\mathrm{k}}$ is non-resonant with respect to $\kappa_{\bm j}$ only. It contains the emission into the free-space directions not intercepted by the mirrors as well as the contributions of all other poles. Since both $\mathsf{G}_{\mathrm{k}}$ and the QNMs satisfy the PEC condition, so does $\mathsf{R}_{\mathrm{k}}$. Splitting $\mathsf{R}_{\mathrm{k}} = \mathsf{G}^{\mathrm{free}}_{\mathrm{k}} + \mathsf{R}^{\mathrm{scatt}}_{\mathrm{k}}$ into the free-space Green's tensor and a non-resonant scattering part, cf.\ Sec.~\ref{Sub:GreenAndRes}, the latter has to cancel the free-space field on the mirrors.

Additive models approximate $\mathsf{R}_{\mathrm{k}}$ by $\mathsf{G}^{\mathrm{free}}_{\mathrm{k}}$ alone, i.e., they treat the cavity mode and the free-space modes as independent decay channels. This is standard in cavity QED~\cite{TanjiSuzuki2011,Reiserer2015,walls2008quantum,cohen1992atom}, in levitated optomechanics~\cite{RomeroIsart2011,Rudolph2020,Schaefer2021}, and for ensembles of dipole-coupled emitters in a cavity~\cite{Plankensteiner2017}. Treating the two channels as independent does not enforce the boundary condition on the mirrors, so that the emission into the solid angle subtended by the mirrors enters twice: once in the pole term and once in the free-space part. This overcounting of modes is usually negligible for detectors or mirrors covering a small solid angle, but can become relevant for large solid angles~\cite{RomeroIsart2011,Mok2026,Rusconi2026,Lednev2026}. 

In contrast, models keeping only the contributions of the other poles describe the mirrors as infinitely extended and thus do not capture the emission into the open directions, as truncated QNM expansions are not complete~\cite{Sauvan,LalaneDivQNM}.
Our approach retains free-space and scattering parts consistently.

We compute both terms of Eq.~\eqref{GreensTensorResults} in two complementary ways. A full numerical framework based on a boundary integral equation (BIE) yields the pole term and the remainder. A semi-analytical description with the paraxial (Gaussian) solutions as leading order provides closed-form expressions for the poles and QNMs and, by the same procedure, for the remainder.

Our description removes the double counting. It retains free-space and scattering part of the remainder consistently, satisfies the boundary condition, and expresses the remainder in closed form through the poles and QNMs, without fit parameters, cf.\ Secs.~\ref{ResSAM} and~\ref{Sec:EffModelRemainder}. Besides the resonant pole term, it requires only the poles and QNMs of the few contributions with transverse index $p=0,1$. Thus, our approach and can serve as a refinement of additive descriptions in regimes where the mirrors subtend a sizable solid angle, at the cost of only a few additional poles and QNMs. Since the remainder enters every observable built from the Green's tensor at the emitter positions, the double counting may equally affect collective decay rates, dipole--dipole couplings of emitters in a cavity~\cite{Plankensteiner2017,TC4}, and recoil heating in levitated optomechanics~\cite{Lednev2026}.

\subsection{Boundary integral equation}
\label{ResBIE}

Our first result is a full numerical description, which determines both terms of Eq.~\eqref{GreensTensorResults} from a boundary integral equation (BIE), cf.\ Sec.~\ref{SecBIE}. In the scalar picture, the BIE is exact. It reduces the problem to unknowns on the mirror surfaces, from which the fields everywhere follow by propagation with the free-space Green's function. The latter satisfies the radiation condition exactly, so no artificial absorbing boundary is required.

The homogeneous BIE yields the poles $\kappa_{\bm j}$ and the scalar QNMs, the driven BIE the scattering part of the Green's tensor, from which the remainder follows by subtracting the pole term, cf.\ Sec.~\ref{sec:Remainder}. All three quantities follow from one single matrix $Y_{\mathrm k}$, Eq.~\eqref{EqSigma}.

Solved directly, the BIE contains the multiple scattering between the mirrors to all orders. A resonant field is thus obtained as a self-consistent field, which reproduces itself after a round trip~\cite{FoxLi}, in contrast to single-scattering approximations such as the Kirchhoff approximation~\cite{Jackson1999,BeckmannSpizzichino1963}.

At the mirror edges, Maxwell's equations allow for singular fields. The energetically permissible of these solutions have -- as is well known for instance from diffraction theory~\cite{Meixner,Mittra} --a distinct inverse square root scaling with the distance to the edge. Including this so-called edge condition~\cite{Hanel,Calderon} we expand the fields on the mirrors in a weighted set of Chebyshev polynomials of the first kind, whose orthogonality weight coincides with this edge behavior. Already a few basis functions converge poles and QNMs.

Compared with volume discretizations such as perfectly matched layer (PML) solvers, the unknowns reside on the mirror surfaces only, and do neither require numerically expensive volume discretizations nor grid size extrapolation. In addition, no spurious roots from artificial boundaries arise. Poles and Purcell coefficients of BIE and an independent PML solver agree, cf.\ Fig.~\ref{FigPRL1}~(a) and Sec.~\ref{Sec:PurcellCoeff}.

\subsection{Semi-analytical framework}
\label{ResSAM}

The BIE remains numerical: the poles follow from a root search in the complex plane, and their dependence on the mirror geometry is implicit. From the same resonance condition, we therefore derive a semi-analytical framework, namely the aperture-corrected Gaussian description, with the paraxial (Gaussian) solutions as leading order, cf.\ Sec.~\ref{EffModel}.

Truncating the Gaussian field on the mirrors at the mirror edges shifts the poles,
\begin{align}
    \kappa_{\bm j} \simeq k_{\bm j} + \Delta k_{\bm j},
    \label{EqDKPRL}
\end{align}
where for the fundamental modes, $\bm j = (q,0,0)$,
\begin{align}
    \Delta k_{\bm j} \simeq \frac{\ii}{L} \ln \frac{1 - 2 I_{\bm j}}{1 - I_{\bm j}}, \qquad I_{\bm j} = e^{-X_{\bm j}^2},
    \label{KMaster}
\end{align}
with $I_{\bm j}$ the fraction of the infinite-aperture mode lying outside the mirror. For higher transverse orders, $I_{\bm j}$ is given by a finite sum of incomplete Gamma functions, cf.\ Sec.~\ref{SecWavenumberCorr}. 

The scalar QNMs are standing waves, $\phi_{\bm j} = \phi^{(-)}_{\bm j} - (-1)^q \phi^{(+)}_{\bm j}$, formed by the fields radiated from the left $(-)$ and the right $(+)$ mirror, cf.\ Sec.~\ref{SecModeCorr}. We approximate
\begin{align}
    \phi_{\bm j}^{(\pm)}(\bm r) \simeq \chi_{\bm j}^{(\pm)}(\bm r) + \Delta\chi_{\bm j}^{(\pm)}(\bm r) + \Xi_{\bm j}^{(\pm)}(\bm r),
    \label{EqDPhiPRL}
\end{align}
where $\chi_{\bm j}^{(\pm)}(\bm r)$ is the respective scalar Laguerre Gaussian mode. The projection onto the finite mirrors yields the aperture correction $\Delta\chi_{\bm j}$, which reads for the fundamental modes on the optical axis
\begin{align}
    \Delta\chi_{\bm j}^{(\pm)} = -\exp\left\{\!\!-\frac{X_{\bm j}^2}{2}\left[1 - \ii\kappa_{\bm j}\mathrm{w}_{\bm j}^2\left(\!\frac{1}{d_\pm(z)}\! - \!\frac{1}{R}\right)\right]\right\}\chi_{\bm j}^{(\pm)},
\end{align}
with the distance $d_\pm(z)=L/2\mp z$ from the mirror at $z=\pm L/2$.
In contrast to the poles, the QNMs are sensitive to how the field is distributed across the mirror surface, and thus to the field near the mirror edges. Since $\chi_{\bm j} + \Delta\chi_{\bm j}$ only describes the Gaussian mode truncated at the mirror edges, we therefore add an edge correction $\Xi_{\bm j}^{(\pm)}$. It incorporates the field behavior at the edges imposed by the edge condition. It is semi-analytic and given in closed form up to only a few numerical quadratures, cf.\ Sec.~\ref{BeyondCorr}.

For the fundamental modes, the poles~\eqref{EqDKPRL} agree with BIE and PML down to $X_{\bm j}\approx1.7$ within a few percent of the linewidth, cf. Sec.~\ref{SecWavenumberCorr}, and the Purcell coefficients agree with the full description at $\epsilon = 20^\circ$ and $30^\circ$, cf.\ Fig.~\ref{FigPRL1}~(a). For higher transverse orders, the leading-order corrections become less reliable. Since small deviations of $k_{\bm j}$ already shift narrow resonance curves, we use the BIE poles in all resonance curves.

With these semi-analytic QNMs, we also obtain a semi-analytic expression for the remainder $\mathsf{R}_{\mathrm{k}}(\bm r,\bm r')$ of Eq.~\eqref{GreensTensorResults}. Expanding the scattering part in the number of reflections between the mirrors, each pass adds the phase factor $e^{\ii(\mathrm k-\kappa_{\bm j})L}$, whose modulus describes the loss per pass. The resulting geometric series yields the scattering part of the remainder in closed form in terms of the scalar QNMs, Eqs.~\eqref{EqEffRemainderReflection2} and~\eqref{EqEffRemainder}. Its residues coincide with those of the pole term by construction, and no fit parameters enter.

Contributions with transverse index $p=0,1$ enter explicitly with their poles and residues; contributions with $p\geq2$ are truncated, since they lose most of their field already in the first pass, cf.\ Sec.~\ref{Sec:EffModelRemainder}.
Our description and the overcounting model, which approximates the remainder by the free-space Green's tensor $\mathsf{G}^{\perp,\mathrm{free}}_{\mathrm{k}}$ alone, thus share the same pole term and differ only in the remainder.

\subsection{Cooperativity}
\label{subsec:Coop}

To illustrate the physical implications, we consider emission of two-level emitters into an open resonator. The cooperativity compares the emission into the cavity mode with the emission into all other channels~\cite{TanjiSuzuki2011}. We consider $N$ emitters at  positions $\bm r_i$ with dipole moments $\bm d_i= \pm d\,\bm e_{\mathrm p}$ transverse to the optical axis. They form a general superposition of single excitations, i.e., they are in the state
\begin{equation}
    \ket{\psi} = \left( \sum_{j=1}^N c_j \hat{\sigma}_j^+ \right) \ket{g}^{\otimes N }
\end{equation}
where $|g\rangle^{\otimes N}$ denotes all $N$ emitters being in the ground state , $\hat\sigma_i^{\pm}$ are the raising and lowering operators of emitter $i$, and  amplitudes $c_i$ with $\sum_i |c_i|^2=1$. For $N=1$, this is the dipole of Fig.~\ref{FigPRL1}~(a). The emitters couple to the field via the transition dipole moment $\bm d_i=\langle g|\hat{\bm d}_i|e\rangle=d\,\bm e_{\mathrm p}$ of their dipole operators $\hat{\bm d}_i$, yielding the excitation to decay at the rate $\Gamma(\omega)$~\cite{Dung2002,AsenjoGarcia2017} at a given frequency $\omega = c \mathrm{k}$.
The decomposition of Eq.~\eqref{GreensTensorResults} splits this rate into the emission $\Gamma_{\bm j}(\omega)$
into the cavity (quasi) mode indexed by $\bm j$ and the emission $\Gamma_0$
into free space and all other modes, given by the remainder, cf. App.~\ref{AppEmissionRates}. Their ratio defines the cooperativity
\begin{equation}
    C(\omega)= \frac{\Gamma_{\bm j}(\omega)}{\Gamma_0(\omega)},
    \label{EqCoopResults}
\end{equation}
between one or several emitters evaluated at a frequency $\omega$ near a single resonance $c \Re (\kappa_{\bm j})$ of the two mirror system.
The prefactor of the emission rates cancels in Eq.~\eqref{EqCoopResults}, such that $C$ is independent of the magnitude of the dipole moment and depends only on its orientation, the emitter positions and the amplitudes $c_i$. 
The overcounting model replaces $\mathsf R_{\mathrm k_0}$ by $\mathsf G^{\mathrm{free}}_{\mathrm k_0}$ in the denominator, including the free-space coupling between the emitters. 
For a single emitter, the denominator then reduces to the free-space emission rate, and $C_{\mathrm k_0}$ to the Purcell coefficient of the pole term.

\begin{figure}[t]
    \centering
    \includegraphics[width=\linewidth]{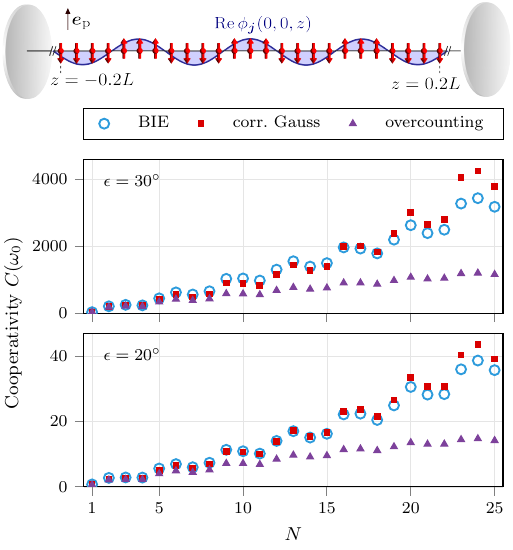}
    \caption{Bright-state cooperativity $C(\omega_0)$ on resonance,
    $\omega_0 = c\,\mathrm{Re}\,\kappa_{\bm j}$ with $\bm j=(17,0,0)$, plotted
    against the number of dipoles $N$ for $\epsilon=30^\circ$ (middle) and
    $\epsilon=20^\circ$ (bottom) and $g=0.3$.
    Top: All dipoles are placed equidistantly on the optical axis and oriented
    along $\bm e_{\mathrm p}$, transverse to it, with the first dipole ($N=1$) at
    $z=-0.2L$ and the last dipole ($N=25$) at $z=0.2L$; for a given $N$, the
    first $N$ dipoles are present. They share a collective excitation whose
    amplitudes follow the cavity mode, $c_i\propto\phi_{\bm j}(0,0,z_i)$ (blue
    curve: $\mathrm{Re}\,\phi_{\bm j}(0,0,z)$); the arrows indicate the sign of
    $c_i$. We compare the full description (BIE) with the aperture-corrected Gaussian approach (corr.\ Gauss) and the overcounting model, which falls increasingly
    below the full description as $N$ grows.  }
    \label{FigDipoleNumbers}
\end{figure}

For several emitters, cf. Fig.~\ref{FigDipoleNumbers}, we choose $c_i\propto\phi_{\bm j}(\bm r_i)$. 
Since the pole term $\phi_{\bm j}(\bm r_i)\phi_{\bm j}(\bm r_l)$ factorizes into the mode function at the two emitter positions, a collective excitation couples to the cavity field only through its overlap $\sum_i c_i\phi_{\bm j}(\bm r_i)$ with the QNM. This overlap is maximal for $c_i\propto\phi_{\bm j}(\bm r_i)$, whereas excitations with vanishing overlap do not emit into the mode but only into the channels contained in the remainder.
This is equivalent to the bright state of the Tavis--Cummings model~\cite{TC1,TC3,TC4}, which is also the excitation stored in and retrieved from cavity-based ensemble memories~\cite{Gorshkov2007}. Its cooperativity is the collective cooperativity $C_{\mathrm k_0}$ that governs the coupling to and the emission into the mode~\cite{TanjiSuzuki2011}.

For such collective excitations, the overcounting model is the standard description, e.g., for ensembles of emitters in cavities~\cite{TanjiSuzuki2011,Ritsch,Gorshkov2007,Plankensteiner2017,TC4}, atom tweezer arrays~\cite{Cosimo1}, and levitated nanoparticles~\cite{RomeroIsart2011,Gonzalez,Rudolph2020,Schaefer2021,RomeroIsart2010,Stickler2016,Barker2010,Chang2010}. It is attractive because it requires only the cavity mode and the free-space emission rate, whereas the full Green's tensor of an open resonator requires a solution of Maxwell's equations in the entire space. It is justified when the mirrors intercept only a small part of the emission~\cite{TanjiSuzuki2011,Lednev2026}. The single-emitter Purcell coefficient is dominated by the pole term near resonance and is therefore largely insensitive to the remainder. The cooperativity, which divides by the remainder, is a more sensitive probe ,cf.\ Fig.~\ref{FigPRL1}~(a) and Sec.~\ref{Sec:PurcellCoeff}.

For the collective excitation, however, the mirrors intercept a large part of the emission. Along the axis, the mode is a standing wave, i.e., the sum of two waves running along $+z$ and $-z$. The amplitudes $c_i\propto\phi_{\bm j}(z_i)$ therefore carry the phases $e^{\pm\ii\mathrm k_0 z_i}$ of these waves, such that the fields emitted by the individual dipoles add up constructively along the optical axis~\cite{Scully2006,TanjiSuzuki2011}. The collective excitation thus emits predominantly into the solid angle subtended by the mirrors, which the overcounting model counts twice. The emission into this solid angle is known to deviate strongly from its free-space value~\cite{Heinzen2}, and additive descriptions are expected to fail once the mirrors intercept a sizable part of it~\cite{Blaha2024,Lednev2026}. This is the case for short cavities with small mirrors, as used in fiber and micro-cavities~\cite{Hunger,Colombe2007}, which subtend large solid angles. 

This is confirmed by Figs.~\ref{FigPRL1}~(b) and~\ref{FigDipoleNumbers} for a single emitter at the cavity center and for multiple emitters equally spaced within $|z|\le0.2L$ on the optical axis. 
We compare the full description (BIE), Sec.~\ref{ResBIE}, the aperture-corrected Gaussian approach, Sec.~\ref{ResSAM}, and an overcounting model, which combines the pole term of the aperture-corrected Gaussian approach with the free-space remainder $\mathsf G^{\mathrm{free}}_{\mathrm k_0}$. An independent PML solver, cf.\ Sec.~\ref{Sec:PurcellCoeff} and Fig.~\ref{FigPRL1}~(a), confirms the full description for both emitter configurations and mirror sizes.
Since the overcounting model and the aperture-corrected Gaussian approach share the pole term, their difference stems solely from the remainder. For a single emitter, the overcounting model underestimates the peak cooperativity of the full description by about $13\,\%$ for $\epsilon=20^\circ$ and $15\,\%$ for $\epsilon=30^\circ$, whereas the aperture-corrected Gaussian approach deviates by about $4\,\%$. 

For the collective excitation in Fig.~\ref{FigDipoleNumbers}, the deviation of the overcounting model grows with the number of emitters to about $60\,\%$ for $N=25$ and both mirror sizes, i.e., it overestimates the loss $1/(1+C_{k_0})$ of the excitation by a factor of about $2.5$. The aperture-corrected Gaussian approach stays within about $15\,\%$ of our full description up to $N\approx 20$.

For larger $N$, our description overestimates $C_{k_0}$ by up to $12\,\%$ ($\epsilon=20^\circ$) and $24\,\%$ ($\epsilon=30^\circ$). Since the pole terms still agree within $2\,\%$, this deviation stems from the remainder, which is underestimated. This is consistent with its restriction to contributions with $p=0,1$, cf. Sec.~\ref{sec:Remainder}, whereas the full description contains all transverse indices.
Between $\epsilon=20^\circ$ and $30^\circ$, the deviation does not decrease, although the diffraction loss per reflection drops by two orders of magnitude: larger mirrors clip less of the cavity mode, but they also intercept a larger part of the emission, which the overcounting model counts twice.

\section{Scattering theory for perfect electric conductors }

\label{THEORY}

We lay the foundation for an efficient approach to solve Maxwell's equations in an open Fabry Perot cavity, which reduces the partial differential equations to finding the kernel of a matrix determined by the mirror geometry.

In Subsection~\ref{Sub:GreenAndRes}, we begin by expressing the desired solution in terms of the electromagnetic Green’s tensor and show how the latter can be decomposed into a sum over so-called quasinormal modes (QNMs) and a remainder. In Subsection~\ref{SecScalarPicture}, we simplify the problem of determining the QNMs further by reducing it to solving the scalar Helmholtz equation. This differential equation will be further rewritten as a scalar boundary integral equation (BIE) in Section~\ref{SecBIE}. 

\begin{figure}[h]
    \centering
    \includegraphics[width=\linewidth]{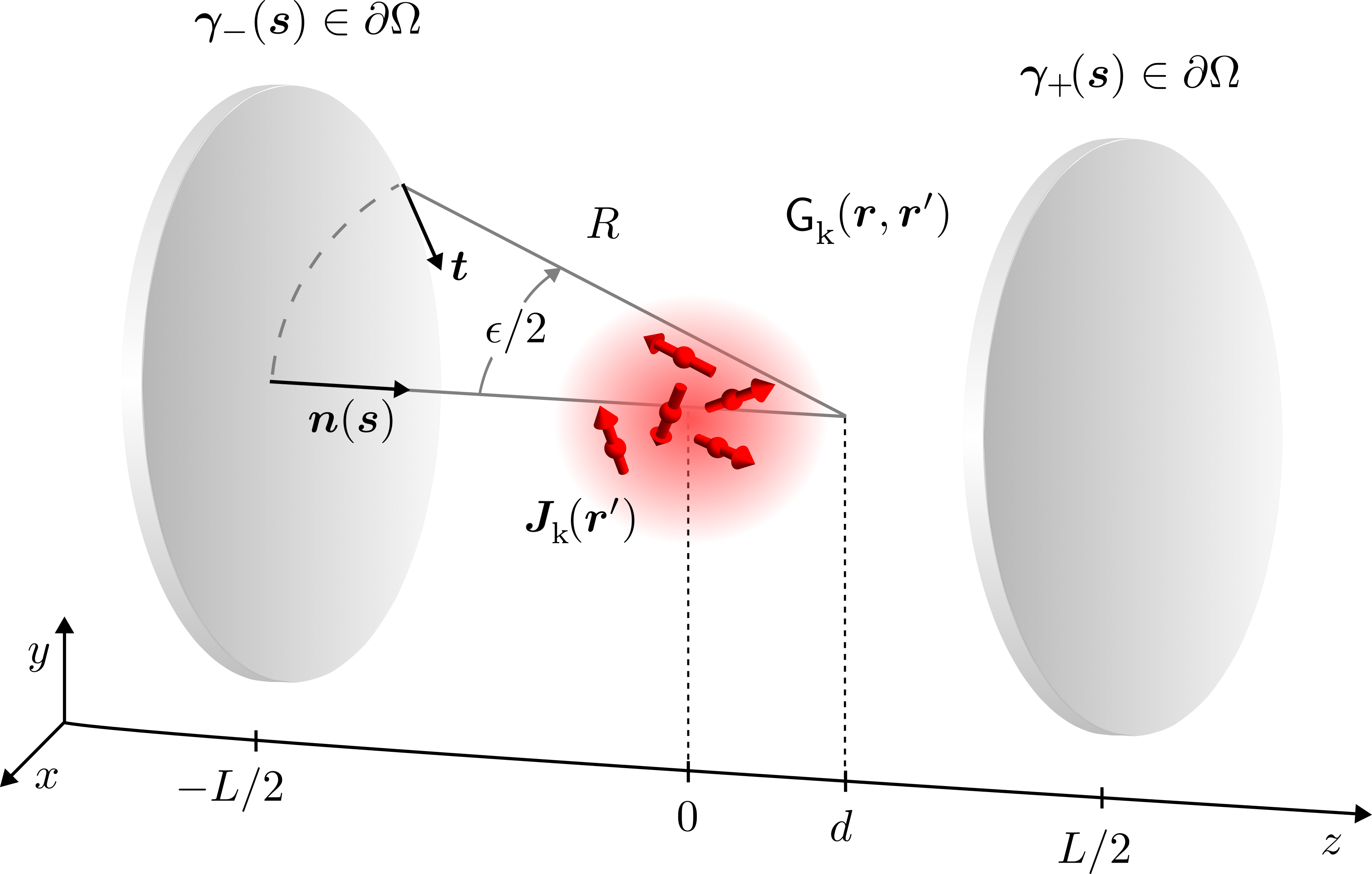}
    \caption{Setup of two identical finite spherical mirrors with surface $\partial \Omega$ that extend over an angle of $\epsilon<\pi$ parametrized by $\bm \gamma_{\pm}$ and aligned in $z$ direction at $z = \pm L/2$ and sources given by the polarization density $\partial_t\bm P_\mathrm{k}(\bm r') =\bm J_\mathrm{k}(\bm r')$ with current $\bm J_\mathrm{k}(\bm r')$. The field of the open space $\Omega$ and the response of the sources to it is described by the retarded Green's tensor $\mathsf{G}_{\mathrm{k}}(\bm r,\bm r')$. In order to allow for paraxial beams the mirrors radius of curvature is not measured from the origin but is shifted by an amount $d$, such that \mbox{$R = L/2 +d$}. The normal vector $\bm n(\bm s)$ is defined as the mirror surface vector, whereas the vector $\bm t$ is defined parallel to the mirrors edges.}
    \label{FigMirrors}
\end{figure}

\subsection{Electromagnetic Green's tensor and resonances}
\label{Sub:GreenAndRes}

We consider two hemispherical mirrors of curvature radius $R$ and angular extent $\epsilon$ facing each other at distance $L$, cf. Fig.~\ref{FigMirrors}. We seek to determine the electric $\bm E$ and magnetic field $\bm B$ in this free space region denoted by $\Omega$. Given the charge density $\rho$ and current density $\bm J$, Maxwell's equations for $\bm r \in \Omega$ read 
\begin{align}
\begin{split}
    \bm\nabla\cdot\bm E &= \rho/\varepsilon_0, \qquad\qquad\;\;
    \bm\nabla\cdot\bm B = 0,\\
    \bm\nabla\times\bm E &= -\partial_t\bm B, \qquad
    \bm\nabla\times\bm B = \mu_0\left(\varepsilon_0\,\partial_t\bm E + \bm J\right),
\end{split}
\label{eq:Maxwell}
\end{align}
with the vacuum permittivity $\varepsilon_0$ and the vacuum permeability $\mu_0$. For a monochromatic source
$\bm J_\mathrm{k}(\bm r)\,e^{-\ii\omega t}$ with $\omega = c\mathrm{k}$, the electric field obeys
the vector Helmholtz equation
\begin{equation}
    \bm\nabla\times \left[ \bm\nabla\times\bm E_\kk(\bm r) \right] - \mathrm{k}^2\bm E_\kk(\bm r)
    = \ii\mu_0\omega\,\bm J_\kk(\bm r).
\end{equation}
Its solutions follow via the superposition principle,
\begin{equation}
    \bm E_\kk(\bm r) = \ii\mu_0\omega\int_\Omega \mathrm d^3 r'\,
    \mathsf G_{\mathrm{k}}(\bm r,\bm r')\,\bm J_\kk(\bm r').
\end{equation} 
 from the Green's tensor, defined as the solution of the Helmholtz equation 
\begin{subequations}
\label{eq:FullBoundaryValueProblem}
\begin{align}
    &\bm\nabla\times [\bm\nabla\times\mathsf G_{\mathrm{k}}(\bm r,\bm r')]
    - \mathrm{k}^2\,\mathsf G_{\mathrm{k}}(\bm r,\bm r') = \bm 1 \delta(\bm r-\bm r'),
    \label{eq:GreentensorDiffEq}
\end{align}
with a point source at $\bm r'$. The Green's Tensor is subject to the Silver-Müller radiation condition~\cite{Silver,Mueller,SCHOT,Kristensen2}
\begin{align}
        &\lim_{r\to\infty} r
    \left[
        \bm e_r \times \bigl(\bm\nabla \times
        \mathsf{G}_{\mathrm{k}}(\bm r,\bm r')\bigr) 
        +\mathrm{i}\mathrm{k}
        \mathsf{G}_{\mathrm{k}}(\bm r,\bm r')
    \right]
    =0, \label{SilverMüller}
\end{align}
and the boundary condition at the mirror surface $\partial \Omega$ with surface normal $\bm n(\bm r)$,
\begin{align}
    &\bm n(\bm r)\times\mathsf G_{\mathrm{k}}(\bm r, \bm r') = 0 , \quad \bm r \in \partial \Omega. \label{BoundaryOp}
\end{align} 
\end{subequations}

The Green's tensor fulfilling equations \eqref{eq:Maxwell} and \eqref{eq:finEnergy} can be found by starting from the free space Green's tensor $\mathsf{G}^{\mathrm{free}}_{\mathrm{k}}$, i.e. the solution of \eqref{eq:GreentensorDiffEq} with the radiation condition \eqref{SilverMüller} but without the mirror condition \eqref{BoundaryOp}. Since the full Green's tensor has to satisfy the boundary conditions on the mirrors, we add to the free space part a scattering Green's tensor $\mathsf  G^{\mathrm{scatt}}_{\mathrm{k}}$, solving the homogeneous Helmholtz equation~\cite{Tai,Chew}, 
\begin{equation}
    \bm\nabla\times [\bm\nabla\times\mathsf G^{\mathrm{scatt}}_{\mathrm{k}}(\bm r,\bm r')]
    - \mathrm{k}^2\,\mathsf G^{\mathrm{scatt}}_{\mathrm{k}}(\bm r,\bm r') = 0,
    \label{eq:ScattGreentensorDiffEq}
\end{equation}
Thus, the boundary conditions for the scattering part read 
\begin{align}
    \bm n(\bm r)\times\mathsf{G}_{\mathrm{k}}^{\mathrm{scatt}}(\bm r, \bm r')
= -\bm n(\bm r)\times\mathsf{G}_{\mathrm{k}}^{\mathrm{free}}(\bm r, \bm r') 
\end{align}
for $\bm r \in \partial \Omega $. Note that taking the divergence of Equation~\eqref{eq:ScattGreentensorDiffEq} shows that $\nabla \cdot G^{\mathrm{scatt}}_{\mathrm{k}}(\bm r,\bm r') = 0 $ for both $\bm r$ and $\bm r'$ in $\Omega$. 

The scattering part can be obtained by a propagation of the full Green's tensor on the boundary via the boundary integral equation (BIE)~\cite{Stratton,Tai,Chew}, 
\begin{align}
  \mathsf{G}_{\mathrm{k}}^{\mathrm{scatt}}(\bm r, \bm r') \label{eq:TensorBIE} 
  =  - \int_{\partial \Omega}  \! \! \! \! \! \mathrm{d}^2 \bm s \  \mathsf{G}_{\mathrm{k}}^{\mathrm{free}}(\bm r, \bm s) 
  \mathsf{K}(\bm s, \bm r' ),
\end{align}
with the surface current $\mathsf{K}(\bm s, \bm r' ) = \bm n(\bm s) \times  \left[ \nabla \times \mathsf{G}_{\mathrm{k}}(\bm s, \bm r')  \right] $, on the mirrors.
Physically, it follows from the self-consistency condition that $\mathsf{K}(\bm s, \bm r' )$, resembles the sources of the scattered field on the mirrors. Since $\mathsf{G}_\kk^\mathrm{free}$ is known and  $\mathsf{G}_\kk = \mathsf{G}_\kk^\mathrm{free} + \mathsf{G}_\kk^\mathrm{scatt}$, \eqref{eq:TensorBIE} constitutes a closed equation for $\mathsf{G}_\kk^\mathrm{scatt}$.



The problem posed by equations \eqref{eq:Maxwell} is not yet well defined because of the mirror edges, as also encountered in works on diffraction theory~\cite{Sommerfeld,Meixner}. Mathematically, singularities at the edges are possible~\cite{Meixner,Calderon,Mittra}. These are physically admissible as long as the electro magnetic field energy in proximity of the edges does remain finite. Thus for physical fields, we must implement the so-called edge condition~\cite{Meixner} that demands the field energy in any bounded set $V_\mathrm{e}$, which contains the edge, to be finite. In terms of the Green's tensor, this reads,
\begin{equation}
  \int_{V_e} \sum_{n=1}^{3} \Big(
    k^2\,\big|\mathsf{G}_\kk(\mathbf r,\mathbf r')\,\bm e_n\big|^2
    + \big|\nabla \times\mathsf{G}_\kk(\mathbf r,\mathbf r')\,\bm e_n\big|^2
  \Big)\,\mathrm{d}V < \infty, 
  \label{eq:finEnergy}
\end{equation}
with the three cartesian basis vectors $\bm e_n$. In practice, it can be favorable to construct solutions with solely admissible singularities directly instead of constraining the energy as in \eqref{eq:finEnergy}. Along the direction parallel to the edge $\bm t$, cf. Fig.~\ref{FigMirrors}, the surface current from \eqref{eq:TensorBIE} inherits the mentioned singularity from the field. As a known fact~\cite{Meixner,Mittra}, the most singular term that is physically admissible scales like, 
\begin{equation}
    \bm t(\bm s) \cdot \mathsf{K}(\bm s, \bm r') \propto d(\bm s)^{-1/2},
\end{equation}
where $d$ denotes the distance between point $\bm s$ on the mirror and the mirror edge. The knowledge about this degree of divergence at the edges enables our numerical and analytical methods discussed later.

With the Green's tensor at hand, we can derive the system's response to any current density. However, the Green's tensor does encode considerably more information than a mere input output relation. In fact, many source-independent properties are reflected in the analytic structure of $ \kk \mapsto \mathsf{G}_\kk$: As $\mathrm{k}$ is scanned along the real axis, one may encounter narrow regions in which the response of the system becomes large; these are known as resonances~\cite{Unger}. This behavior is most naturally understood by analytically continuing to complex wavenumbers. Each resonance then corresponds to a pole $\kappa$ in the complex $\mathrm{k}$-plane close to the real axis: $\mathrm{Re}\,\kappa$ determines the position of the peak and $\mathrm{Im}\,\kappa$ its width.

The residue of the Green's tensor at a simple pole $\kappa_{\bm j}$ with (multi) index $\bm j$ is
\begin{equation}
    \mathsf{Z}_{\bm j}(\bm r,\bm r') = \lim_{\mathrm{k}\to\kappa_{\bm j}} (\kappa_{\bm j}-\mathrm{k})\,
    \mathsf{G}_{\mathrm{k}}(\bm r,\bm r'),
    \label{eq:residue}
\end{equation}
and, as $\mathsf{G}_{\mathrm{k}}^{\mathrm{free}}$ is analytic everywhere, it coincides with the residue of the scattering Green's tensor $\mathsf{G}^{\mathrm{scatt}}_{\mathrm{k}}$.  
Multiplying the equations \eqref{eq:FullBoundaryValueProblem} of the boundary value problem  by $(\kappa_{\bm j}-\mathrm{k})$ and taking the limit, yields the boundary value problem
\begin{subequations}
    \label{eq:ResBoundaryValueProblem}
    \begin{align}
    &(\Delta + \kappa_{\bm j}^2) \mathsf{Z}_{\bm j}(\bm r, \bm r') = 0, \\ 
    &\lim_{r\to\infty} r
    \left[
        \bm e_r \times \bigl(\bm\nabla \times
        \mathsf{Z}_{\bm j}(\bm r,\bm r')\bigr) 
        +\mathrm{i}\mathrm{\kappa}_{\bm j}
        \mathsf{Z}_{\bm j}(\bm r,\bm r')
    \right]
    =0, \label{eq:ResSilverMueller}  \\ 
    & \bm n(\bm r)\times\mathsf Z_{\bm j}(\bm r, \bm r') = 0 , \quad \bm r \in \partial \Omega,
\end{align}
\end{subequations} 
where we simplified the double curl operator from \eqref{eq:GreentensorDiffEq} since $\mathsf Z_{\bm j}$ is, as a part of $\mathsf{G}_k^\mathrm{scatt}$, divergence free.

For a simple pole at $\kappa_{\bm j}$, reciprocity,
$\mathsf{G}_{\mathrm{k}}(\bm r,\bm r') = \mathsf{G}_{\mathrm{k}}^{\mathsf T}(\bm r',\bm r)$,
further implies that the residue factorizes as
\begin{equation}
    \mathsf{Z}_{\bm j}(\bm r,\bm r') = \sum_p \bm u_{\bm j,p}(\bm r)\otimes\bm u_{\bm j,p}(\bm r'),
    \label{eq:residue_qnm}
\end{equation}
where the sum runs over the modes degenerate at $\kappa_{\bm j}$. The fields
$\bm u_{\bm j,p}$ are known as quasinormal modes (QNMs)~\cite{Ammari,Sauvan} and also fulfill the boundary value problem \eqref{eq:ResBoundaryValueProblem}. The crucial distinction between the QNMs and modes of a (closed) hermitian problem lies in the radiation condition \eqref{eq:ResSilverMueller}: While the outgoing-wave condition at large distances is well-behaved for real wavenumbers $\kk$, it leads to exponentially diverging fields for the complex poles $\kappa_{\bm j}$. As a consequence, the usual definitions of scalar products and norms are no longer applicable. Nevertheless, we can decompose the scattering Green's tensor in the vicinity of a pole $\kappa_{\bm j}$, 
\begin{equation}
    \mathsf{G}^{\mathrm{scatt}}_{\mathrm{k}}(\bm r,\bm r') = 
    \frac{\mathsf{Z}_{\bm j}(\bm r, \bm r')}{\kappa_{\bm j} - \mathrm{k}}
    + \mathsf{R}^{\mathrm{scatt}}_{\mathrm{k}}(\bm r,\bm r'),
    \label{GreensTensorScatt}
\end{equation}
where the non-resonant scattering part $\mathsf{R}^{\mathrm{scatt}}_{\mathrm{k}}$ is analytic in a
neighborhood of $\kappa_{\bm j}$. Here, non-resonant refers to $\kappa_{\bm j}$ only.
Consequently, $\mathsf{R}_{\mathrm{k}}^{\mathrm{scatt}}$ still contains the poles of all other QNMs.
Adding the free space Green's tensor, the full Green's tensor reads
\begin{equation}
    \mathsf{G}_{\mathrm{k}}(\bm r,\bm r') = 
    \frac{\mathsf{Z}_{\bm j}(\bm r, \bm r')}{\kappa_{\bm j} - \mathrm{k}}
    + \mathsf{R}_{\mathrm{k}}(\bm r,\bm r'),
    \label{GreensTensor}
\end{equation}
with the (non-resonant) remainder
\begin{equation}
    \mathsf{R}_{\mathrm{k}} = \mathsf{G}_{\mathrm{k}}^{\mathrm{free}}
    + \mathsf{R}_{\mathrm{k}}^{\mathrm{scatt}} .
    \label{eq:remainder_split}
\end{equation}
Close to the resonance, the pole term dominates the response. 

Since the QNMs satisfy the homogeneous boundary conditions,
$\mathsf{R}_{\mathrm{k}}^{\mathrm{scatt}}$ alone has to cancel the free-space field at the mirrors.
In contrast to the full scattering part, $\mathsf{R}_{\mathrm{k}}^{\mathrm{scatt}}$ does not solve
the homogeneous Helmholtz equation. Instead, applying $(\Delta + k^2)$ to the scattering Green's tensor using \mbox{$(\Delta+\kappa_{\bm j}^2)\,\mathsf{Z}_{\bm j}=0$},
one finds
\begin{equation}
    \left(\Delta + \mathrm{k}^2\right)\mathsf{R}_{\mathrm{k}}^{\mathrm{scatt}}(\bm r,\bm r')
    = (\mathrm{k}+\kappa_{\bm j})\,\mathsf{Z}_{\bm j}(\bm r,\bm r') ,
    \label{eq:remainder_source}
\end{equation}
yielding a source term without a pole at $\kappa_{\bm j}$, which renders $\mathsf{R}_{\mathrm{k}}$
regular there.

Since $\operatorname{Im}\kappa_{\bm j}<0$, the QNMs grow exponentially with
$e^{|\mathrm{Im}\,\kappa_{\bm j}|\rho}$ --where $\rho$ is the path length of the observation point away from the mirrors. This growth reflects retardation: the field at distance $\rho$ was emitted a time $\rho/c$ earlier, when the decaying mode was stronger. It becomes dominant for $\rho\gtrsim|\mathrm{Im}\,\kappa_{\bm j}|^{-1}$, i.e.\ far away from the resonator for high-$Q$ modes, but is already noticeable within a few mirror distances for strongly leaking modes, cf.\ Sec.~\ref{subsec:2DNumerics}.
As $\mathsf{G}_{\mathrm{k}}$ is bounded, $\mathsf{R}_{\mathrm{k}}$ grows
correspondingly, and only the sum in Eq.~\eqref{GreensTensor} is globally well
defined~\cite{Muljarov}. We evaluate both terms only at the proximity of the mirrors, where each is finite. 

In the following, we determine the two terms of Eq.~\eqref{GreensTensor} from the same 
boundary-value problem: the poles $\kappa_{\bm j}$ and the QNMs follow from its homogeneous version in Secs.~\ref{SecScalarPicture} follow from its homogeneous version (Secs. ~\ref{SecScalarPicture} and \ref{subsec:ScBIE}), the remainder from the driven version (Sec.~\ref{subsec:ScBIE}).

\subsection{Scalar quasinormal modes}

\label{SecScalarPicture} 

In the free-space region $\Omega$, every Cartesian component of a transverse field obeys the scalar Helmholtz equation and the outgoing radiation condition; the polarization enters only through the boundary condition~\eqref{BoundaryOp} of perfect electric conductors (PEC)  on the mirrors. Thus, the vector boundary-value problem discussed in the previous subsection can be reduced to a scalar boundary-value problem. For mirrors oriented almost perpendicular to the optical axis, this condition couples the two transverse polarizations only at the order $(\kappa_{\bm j}R)^{-1}$, with $R$ the radius of curvature of the mirrors. Therefore, we construct the QNMs from scalar QNMs $\phi_{\bm j}$. This also enables us to connect our approach directly to the Hermite--Gaussian and Laguerre--Gaussian modes of paraxial resonator theory~\cite{Siegman}. Accordingly, we label the poles and modes by $\bm j=(q,m)$ in 2D and $\bm j=(q,p,\ell)$ in 3D, i.e.\ by the longitudinal index $q$ and the transverse indices of the Hermite--Gaussian or Laguerre--Gaussian mode to which they converge for mirrors large compared with the beam.  For PEC mirrors, the QNMs polarized along a direction $\bm e_{\mathrm p}$ transverse to the optical axis follow from a scalar QNM via
\begin{align}
\begin{split}
    \bm u_{\bm j,\mathrm p}
    =&\kappa_{\bm j}^{-2}\,\bm\nabla\times \left[ \bm\nabla\times\big(\phi_{\bm j}\,\bm e_{\mathrm p}\big) \right] \\
    =&\phi_{\bm j}\,\bm e_{\mathrm p}+\kappa_{\bm j}^{-2}\,\bm\nabla\big(\bm e_{\mathrm p}\cdot\bm\nabla\phi_{\bm j}\big).
    \end{split}
    \label{PertSeries}
\end{align}
For any solution of the Helmholtz equation~\eqref{PhiDir} below, Eq.~\eqref{PertSeries} is divergence free, and far away from the mirrors it satisfies the radiation condition of Eq.~\eqref{SilverMüller}. 
The leading order term of the QNMs is
\begin{align}
    \bm u_{\bm j,\mathrm p}(\bm r)\simeq\phi_{\bm j}(\bm r)\,\bm e_{\mathrm p},
    \label{Eq15}
\end{align}
a scalar QNM times a polarization vector. The second term in Eq.~\eqref{PertSeries} contains the longitudinal component, smaller by  $(\kappa_{\bm j}\mathrm{w}_{\bm j})^{-1}$ with the beam width $\mathrm{w}_{\bm j}$ on the mirrors, cf.\ Eq.~\eqref{BeamWidth2},  and vanishing on the optical axis for the fundamental paraxial modes, and a cross-polarized part of order $(\kappa_{\bm j}\mathrm{w}_{\bm j})^{-2}$ ~\cite{Singh}.

If the sources are infinitely extended and uniform along the z direction, the problem can be effectively mapped onto 2D through minor modifications of the preceding discussion, Specifically, as the $z$-direction, i.e., cylindrical mirrors forming a resonator in the $x$-$y$ plane and driven by line sources, cf.\ Sec.~\ref{FullModel2DSetup}. This corresponds to the component $\mathrm{k}_z=0$ of the wave vector along $z$ of a $z$-invariant 3D problem~\cite{Doost2013,Armitage2014}. A point source in such a geometry excites all $\mathrm{k}_z$ and, as for planar cavities~\cite{DutraKnight}, does not see discrete resonances. In 2D, Eqs.~\eqref{eq:Maxwell}--\eqref{eq:remainder_source} hold with $\bm r$ the position in the $x$-$y$ plane, $\mathrm d^3r\to\mathrm d^2r$, $\delta(\bm r-\bm r')$ the 2D delta distribution, the prefactor $r\to r^{1/2}$ in the radiation conditions~\eqref{SilverMüller} and~\eqref{eq:ResSilverMueller}, and surface integrals over $\partial\Omega$ replaced by line integrals; all quantities are then per unit length along $z$.
Since one spatial direction is homogeneous in the 2D setup, the coupling of the transverse polarizations vanishes. For polarization $\bm e_\mathrm{p}$ along the homogeneous direction, $\bm e_{\mathrm p}\cdot\bm\nabla\phi_{\bm j}=\partial_z\phi_{\bm j}=0$, such that the second term in Eq.~\eqref{PertSeries} vanishes and Eq.~\eqref{Eq15} is exact.

The transverse field modes characterizing the Green's tensor of Eq.~\eqref{GreensTensor} are thus generated by the scalar QNMs $\phi_{\bm j}\equiv\phi_{\kappa_{\bm j}}$, i.e.\ by the nontrivial solutions at the poles $\kk=\kappa_{\bm j}$ of the scalar boundary-value problem
\begin{subequations}
\begin{align}
    (\Delta + \kk^2) \phi_{\kk} (\bm r) &= 0\label{ScalarHemlholtz},\\
    \lim_{r \rightarrow \infty} r^{\mathscr{q}/2} ( \partial_r - \ii \kk) \phi_{\kk} (\bm r)&= 0 \label{Sommerfeld}, 
\end{align}
 where Eq.~\eqref{Sommerfeld} is the Sommerfeld radiation condition, with $\partial_r = \bm e_r\cdot\bm \nabla$ and $\mathscr{q} = \mathrm{D}-1$, where $\mathrm{D} \in \{2,3\}$ for the 2D or 3D setup, respectively, and the Dirichlet condition on the mirrors
\begin{align}
    \phi_{\kk}(\bm r) = 0, \quad \bm r\in \partial \Omega.
    \label{ScalarInnerBoundary}
\end{align}
    \label{PhiDir}%
\end{subequations}
 In the scalar picture, the 2D and the 3D setup are thus described by the boundary-value problem~\eqref{PhiDir} and differ only in the choice of $\mathscr q$, which is determined by the dimension of the space, of the mirror surfaces $\partial\Omega$, and the radiation condition~\eqref{Sommerfeld}. In the following, we therefore keep $\mathscr q$ general and specify the setup only where the geometry enters explicitly, cf.\ Sec.~\ref{FullModel}.

For the 2D setup with polarization $\bm e_\mathrm{p}$ along the homogeneous direction, the PEC condition~\eqref{BoundaryOp} reduces exactly to the Dirichlet condition~\eqref{ScalarInnerBoundary}. For the 3D setup, the Dirichlet condition enforces the PEC condition up to the tangential field of relative order $(\kappa_{\bm j}R)^{-1}$~\footnote{For flat mirrors perpendicular to the optical axis, Eq.~\eqref{PhiDir} satisfies, also for the 3D case, the PEC condition~\eqref{BoundaryOp} exactly. On 3D curved mirrors, this condition only renders $\bm\nabla\phi_{\bm j}$ normal to the mirror, $\bm e_{\mathrm p}\cdot\bm\nabla\phi_{\bm j}=(\bm e_{\mathrm p}\cdot\bm n)\,\partial_n\phi_{\bm j}$ with $\bm e_{\mathrm p}\cdot\bm n\sim r_\perp/R$ and $r_\perp$ the transverse distance from the optical axis to satisfy the PEC condition. Thus, the second term of Eq.~\eqref{PertSeries} leaves a tangential field of relative order $(\kappa_{\bm j}R)^{-1}$. Since $\mathrm{w}_{\bm j}\ll R$  for paraxial beams, this error is smaller than the longitudinal component of order $(\kappa_{\bm j}\mathrm{w}_{\bm j})^{-1}$  neglected in Eq.~\eqref{Eq15} above, and thus negligible to good approximation; for the stability parameter $g=1-L/R=0.3$, cf.\ Sec.~\ref{FullModel},  and $q=17$, $(\kappa_{\bm j}R)^{-1}\approx10^{-2}$}.

In the 3D setup, since the scalar problem~\eqref{PhiDir} does not depend on $\bm e_{\mathrm p}$, both transverse polarizations share the same scalar QNM and pole and are thus degenerate. Polarization splittings arise only at order $(\kappa_{\bm j}R)^{-1}$~\cite{Uphoff}; for axially symmetric modes ($\ell=0$), such as the fundamental modes, the two polarizations are mapped onto each other by a rotation about the optical axis and thus remain degenerate also beyond this order.

Equivalently, the polarization perpendicular to $\bm e_{\mathrm p}$ can be generated by $\kappa_{\bm j}^{-1}\bm\nabla\times(\widetilde\phi_{\bm j}\bm e_{\mathrm p})$, where the scalar Neumann modes $\widetilde\phi_{\bm j}$ obey $\partial_n \widetilde\phi_{\bm j}=0$ on $\partial\Omega$. In 2D, with $\bm e_{\mathrm p}=\bm e_z$, this exactly describes the in-plane polarization. In this representation, the degeneracy appears as the coincidence of the Dirichlet and Neumann poles at leading paraxial order, see App.~\ref{AppEquivY1Y2}; in 2D, where no symmetry connects the two polarizations, it is lifted at order $(\kappa_{\bm j}R)^{-1}$. The behavior at the mirrors' edges of the Dirichlet and Neumann problem differs, so that in 3D the polarization dependence of edge diffraction lies beyond the present treatment. All results below are based on the Dirichlet problem of Eq.~\eqref{ScalarInnerBoundary}, corresponding to PEC mirrors. The complementary Neumann solutions and their edge behavior are derived in App.~\ref{AppNeumannProblem}.

Partially transmitting mirrors introduce an additional polarization dependence through the transmission condition. In 2D, the two polarizations remain decoupled but obey different transmission conditions, whereas in 3D the mirrors can also couple them. However, for weak leakage -- as in high-finesse resonators -- these polarization-dependent mirror effects are at most of the same order as the vectorial corrections discussed above and are therefore neglected here.

With this, the vector problem of Eqs.~\eqref{GreensTensor} is reduced to the scalar boundary-value problem of Eqs.~\eqref{PhiDir}. Once the scalar QNMs $\phi_{\bm j}$ and their poles $\kappa_{\bm j}$ are known, the QNMs follow from Eq.~\eqref{PertSeries} and thus the resonant part of the Green's tensor can be determined. In the following section, we solve this scalar problem without further approximation by means of a boundary integral equation.

\section{Boundary integral equation}
\label{SecBIE}

This section constitutes the core of our method: We employ Green's theorem to express the scalar QNM $\phi_{\mathrm{k}}$ in terms of its values and normal derivative at the mirrors $\partial \Omega$ in Subsection~\ref{subsec:ScBIE}. In Subsection~\ref{Sub:Discretize}, the resonance condition is discretized by introducing basis functions on the mirrors. At this point, we also incorporate the edge condition into the expansion, which accounts for the singular, yet physically admissible, behavior of the fields at the mirror edges. Eventually, we self-consistently choose those values such that the boundary value problem is solved, both for the scalar QNMs and for the scattering part of the Green's tensor at real wavenumbers.

\subsection{Scalar boundary integral equation} 
\label{subsec:ScBIE}

To describe a cavity -- and thus also to preserve the limiting case of an ideal cavity with no leakage, the scattering between the mirrors has to be included to all orders. 
Only then a standing wave can form between the mirrors without an incoming wave, reproducing itself after each round trip.
If leakage applies to the cavity, its modes still reproduce a self-consistent field, which preserves its shape and phase after each round trip, while its amplitude decays in time due to the radiation escaping from the resonator, as described by the imaginary part of the resonance pole $\kappa_{\bm j}$. In fully closed resonators this self-consistency holds without loss and the poles are real. Such a field, and thus the resonance pole, cannot be obtained from any finite number of scattering events. This is in contrast to single-scattering approximations, such as the first Born approximation~\cite{Born1926,BornWolf1999} or, for perfectly reflecting surfaces, the Kirchhoff approximation~\cite{Jackson1999,BeckmannSpizzichino1963}, where only the incoming wave with fixed wavevector $\bm k_0$ enters the scattering integral.

To solve the boundary value problem self-consistently, we use the free space Green's function $G_\kk(\bm r,\bm r')$. It is defined as the retarded solution of
\begin{align}
\begin{split}
    (\Delta + \kk^2)G_\kk(\bm r,\bm r') &= -\delta (\bm r - \bm r'),\\
    \lim_{r \rightarrow \infty} r^{\mathscr{q}/2} ( \partial_r - \ii \kk)G_\kk(\bm r,\bm r')&= 0.
    \end{split}
            \label{HehoGreenScalar}
\end{align}
In a 2D setup the Green's function~\eqref{HehoGreenScalar} takes the form~\cite{MORSE}
\begin{subequations}
\begin{equation}
G_\mathrm{\kk}(\mathbf r,\mathbf r') = 
\frac{\ii}{4}H_0^{(1)}
\left(\kk|\mathbf r-\mathbf r'|\right),
\label{Green2D}
\end{equation}
whereas in a 3D setup we find
\begin{align}
    G_{\kk}(\bm r, \bm r') = \frac{e^{\ii \kk |\bm r - \bm r'|}}{4 \pi|\bm r- \bm r'|}.
    \label{Green3D}
\end{align}
\end{subequations}

By means of the retarded free-space Green's function~\eqref{HehoGreenScalar} one can formulate 
the solution of Eq.~\eqref{PhiDir} in terms of a boundary integral equation~\cite{MORSE} using Green's theorem 
    \begin{align}
    \begin{split}
        \phi_{\kk}(\bm r) = \int_{\partial \Omega} \!\!\!\!\!\! \mathrm{d}^{\mathscr{q}} s'& \left[\partial_{\bm n'} G_\kk (\bm r,\bm s')\, \phi_{\kk} (\bm s')\right.\\ 
        &- \left.G_\kk (\bm r,\bm s')\, \partial_{\bm n'}\phi_{\kk}(\bm s') \right],
        \label{PhiGreenFull}
    \end{split}
    \end{align}
which holds likewise for the Neumann modes $\widetilde\phi_\kk$, with the derivative along the boundary normal \mbox{$\partial_{\bm n'} = \bm n' \cdot \nabla$} in the primed coordinates $\bm s'$ parameterizing the boundary $\partial \Omega$, and the normal pointing radially outward on the mirrors~\footnote{Here the normal excludes the edges~\cite{Calderon} and is only defined on the smooth mirror surfaces. On the edges, the field amplitudes are instead fixed by the edge conditions.}.

For mirrors of vanishing thickness, $\partial\Omega$ comprises both faces of each mirror, and the boundary values in Eq.~\eqref{PhiGreenFull} combine into their jumps  across the mirror, with the sign fixed by the direction of $\bm n'$. We thus define the boundary potentials as these jumps, i.e.\ the single-layer potential
\begin{subequations}
\begin{align}
    \mu_{\kk} (\bm s') =  \partial_{\bm n'} \phi_{\kk}  (\bm s'), \quad 
\end{align}
and, for the Neumann modes, the double-layer potential
\begin{align}
    \qquad\widetilde\mu_{\kk} (\bm s') =  \widetilde\phi_{\kk}  (\bm s'),
\end{align}
\label{BonudaryPot}%
\end{subequations}
where the right-hand sides denote the jumps across the mirror.

In the case of the Dirichlet ($\phi_\kk=0$) or the Neumann ($\partial_{\bm n'}\widetilde\phi_\kk=0$) condition, the boundary conditions on $\partial \Omega$ remove one term of Eq.~\eqref{PhiGreenFull} for each mode, so that the Dirichlet modes are determined by $\mu_{\kk}$ and the Neumann modes by $\rho_{\kk}$ $\widetilde\mu_{\kk}$, cf.\ App.~\ref{AppNeumannProblem}.

Focusing on PEC mirrors, we find when applying the boundary condition~\eqref{ScalarInnerBoundary} to Eq.~\eqref{PhiGreenFull}, that the scalar QNM is given in terms of the single-layer potential 
\begin{align}
    \phi_{\kk}(\bm r) &=\ -\int_{\partial \Omega} \!\!\!\!\! \mathrm{d}^{\mathscr{q}} \bm s'\,G_{\kk} (\bm r,\bm s')\,\mu_{\kk} (\bm s').
    \label{ModeSingleLayer} 
\end{align}
Consequently, the Dirichlet boundary condition yields an integral equation for $\mu_\kk$, 
\begin{equation}
    \label{eq:IntegralEq}
    0 = \int_{\partial \Omega} \!\!\!\!\! \mathrm{d}^{\mathscr{q}} s'\,G_{\kk} (\bm s,\bm s')\,\mu_{\kk} (\bm s'),  
\end{equation}
with the boundary coordinate $\bm s \in  \partial \Omega$.
Its nontrivial solutions determine the resonance poles $\kappa_{\bm j}$ and the scalar QNMs.

\label{sec:Remainder}%
The pole term of the Green's tensor~\eqref{GreensTensor} is fully determined by the poles $\kappa_{\bm j}$ and the scalar QNMs, i.e., by the nontrivial solutions of Eq.~\eqref{eq:IntegralEq}. A full description of the Green's tensor additionally requires the non-resonant scattering part $\mathsf{R}^{\rm scatt}_\kk$ of the remainder~\eqref{eq:remainder_split} at real wavenumbers $\kk$. Away from the resonance, the remainder becomes comparable to or even dominant over the pole term, as it contains the emission into the free-space directions not intercepted by the mirrors as well as the contributions of all other poles. Even on resonance, it sets the background against which the cavity enhancement is measured, and thus enters quantities such as the fraction of the emission into the cavity mode or the cooperativity of several emitters, as shown in Sec.\ref{SecFirst}. Since truncated QNM expansions are in general not complete~\cite{Sauvan,LalaneDivQNM}, few-mode descriptions of open resonators are commonly supplemented by a non-resonant background fitted to numerical data~\cite{FanJoannopoulos2002,Wang2013}. Here, instead, we obtain $\mathsf{R}^{\rm scatt}_\kk$ without relying on fitting routines~\cite{Alpeggiani2017}. As outlined in Sec.~\ref{Sub:GreenAndRes}, we determine the scattering part $\mathsf{G}^{\rm scatt}_\kk$ from an integral equation \eqref{eq:TensorBIE} and obtain $\mathsf{R}^{\rm scatt}_\kk$ by subtracting the pole terms. As for the QNMs in Sec.~\ref{SecScalarPicture}, this tensor-valued problem can be reduced to a scalar one. Once more, we use that the components of the scattered field approximately obey the scalar Helmholtz equation with radiation condition where the polarization only enters through the PEC condition~\eqref{BoundaryOp} on the mirrors. For a source dipole oriented along $\bm e_{\rm p}$ transverse to the optical axis, the mirrors lie in directions close to the optical axis, i.e., almost perpendicular to the dipole, where its free field is predominantly polarized along $\bm e_{\rm p}$. This component is tangential to the mirrors, such that the PEC condition reduces for it to the Dirichlet condition~\eqref{ScalarInnerBoundary}. For source and observation points between the mirrors, we thus obtain, analogous to Eq.~\eqref{PertSeries},
\begin{equation}
    \bm e_{\rm p}\cdot \mathsf{G}^{\rm scatt}_\kk(\bm r,\bm r') \bm e_{\rm p} \simeq G^{\rm scatt}_\kk(\bm r,\bm r'),
    \label{eq:ScalarScatt}
\end{equation}
where the scalar scattering Green's function $G^{\rm scatt}_\kk$ obeys the homogeneous Helmholtz equation~\eqref{ScalarHemlholtz} and the Sommerfeld radiation condition~\eqref{Sommerfeld}, and cancels the free scalar field $G_\kk(\bm s,\bm r')$ on the mirrors. For the 2D setup with $\bm e_{\rm p}=\bm e_z$ along the homogeneous direction, Eq.~\eqref{eq:ScalarScatt} is exact. For the 3D setup, it holds at the same leading order as Eq.~\eqref{PertSeries}. Corrections arise from field components along the mirror normals, which grow with the angle between the direction to the mirror and the optical axis and are therefore largest for radiation hitting the mirrors close to their edges. Correspondingly, the scalar counterpart of $\mathsf{R}^{\rm scatt}_\kk$ obeys the scalar version of Eq.~\eqref{eq:remainder_source}.

A source at $\bm r'$ illuminates the mirrors with its free field $G_\kk(\bm s,\bm r')$. As for the scalar QNMs in Eq.~\eqref{ModeSingleLayer}, we represent the field scattered by the mirrors as a single-layer potential,
\begin{equation}
        G^{\rm scatt}_\kk(\bm r,\bm r') = -\int_{\partial\Omega}\mathrm{d}^\mathscr{q} s'\, G_\kk(\bm r,\bm s')\,\vartheta_\kk(\bm s',\bm r'),
    \label{eq:ScattSingleLayer}
\end{equation}
with the boundary potential $\vartheta_\kk(\bm s',\bm r')$ of the driven problem.
Requiring that the total field \mbox{$G_\kk^{\vphantom{scatt}} + G^{\rm scatt}_\kk$} vanishes on the mirrors yields the integral equation
\begin{equation}
    \int_{\partial\Omega}\mathrm{d}^\mathscr{q} s'\, G_\kk(\bm s,\bm s')\,\vartheta_\kk(\bm s',\bm r') = G_\kk(\bm s,\bm r'),
    \label{eq:DrivenBIE}
\end{equation}
with $\bm s\in\partial\Omega$.
Equation~\eqref{eq:DrivenBIE} is the integral equation~\eqref{eq:IntegralEq} of the scalar QNMs, but with the free field of the source as inhomogeneity. The mirrors, the boundary condition and thus the kernel $G_\kk(\bm s,\bm s')$ are the same in both problems; only the field incident on the mirrors differs. 
For the pole contributions of the Green's tensor given by the scalar QNM, the field on each mirror is generated solely by the other mirror and sustains itself over infinitely many round trips. For the scattering part of the Green's function, described by the driven problem, it consists of the field of the source and of all round trips initiated by it.
Consequently, the driven problem introduces no resonances of its own: Eq.~\eqref{eq:DrivenBIE} has a unique solution whenever Eq.~\eqref{eq:IntegralEq} admits only the trivial solution, i.e., for all $\kk$ apart from the poles $\kappa_{\bm j}$. As the mirrors are open surfaces without an enclosed interior, this holds in particular for all real $\kk$~\cite{Calderon,Stephan1987}, where the remainder is required.

\subsection{Discretization of the boundary integral equations}
\label{Sub:Discretize}

After reformulating the boundary value problem as the integral equations~\eqref{eq:IntegralEq} and~\eqref{eq:DrivenBIE}, we now discretize the problem by expanding the boundary potentials in the basis of Chebyshev polynomials. This also allows the implementation of the so-called edge condition that will be explained in the following paragraph.

Solutions of Maxwell's equations can show non-integer power-law behavior near edges, yielding singular field contributions~\cite{Mittra}. 
The requirement of finite field energy in the vicinity of the edges fixes this behavior, which therefore has to be included in the field modes evaluated on the boundaries, i.e. in the boundary potential. For open surfaces, this gives rise to the characteristic square-root behavior~\cite{Mittra,Hanel,Calderon}, as already encountered in Sommerfeld's exact half-plane solution~\cite{Sommerfeld}. For the Dirichlet problem, the single-layer potential diverges as $1/\sqrt{1-u^2(\bm s)}$, where $u(\bm s)$ denotes the normalized coordinate along the mirror, with $u=0$ at the mirror center, cf.\ the parametrizations~\eqref{Parametrization2D} and~\eqref{Parametrization3D}  of the mirrors and Fig.~\ref{FigMirrors}, such that $u^2(\bm s) \rightarrow 1$ at the two edges of the 2D mirrors or at the circular edge of a 3D mirror.

As motivated at the beginning of Sec.~\ref{SecBIE}, we solve the integral equations~\eqref{eq:IntegralEq} and~\eqref{eq:DrivenBIE} for the boundary potentials directly, both for the homogeneous problem yielding the scalar QNMs and for the driven problem, and expand the boundary potential $\mu_\kk$, together with its edge behavior, in a complete basis set
\begin{align}
    \mu_{\kk} (\bm s) = \sum_l b_{\kk,l}\, \frac{f_l(\bm s)}{\sqrt{1-u^2(\bm s)}},
    \label{EqBasisDirichlet}
\end{align}
with the coefficient vector $\bm b_{\kk} = (b_{\kk,l})_l$ and the basis functions $f_{l}(\bm s)$. Note that the boundary $\partial \Omega$ becomes two-dimensional in the three-dimensional setting. Thus, the index $l$ must be understood as a multi-index $l =(l',\ell)$ , where the azimuthal coordinate is encoded in $\e^{\ii \ell \varphi}$.  

The edge behavior of the scattered field is contained in its boundary potential $\vartheta_\kk$. This potential is fixed locally by the mirror's edges and the Dirichlet condition~\eqref{ScalarInnerBoundary}, independent of the field illuminating the mirrors, as long as the source is not located on the edge. Accordingly, we expand the boundary potential of the driven problem in the same weighted basis as in Eq.~\eqref{EqBasisDirichlet},
\begin{equation}
    \vartheta_\kk(\bm s,\bm r') = \sum_l v_{\kk,l}(\bm r')\,\frac{f_l(\bm s)}{\sqrt{1-u^2(\bm s)}} ,
    \label{eq:DrivenExpansion}
\end{equation}
with the coefficient vector $\bm v_\kk(\bm r')$, which depends on the position of the source.

A natural and fast converging basis is given by functions orthogonal with respect to the edge weight in Eq.~\eqref{EqBasisDirichlet}, i.e. the Chebyshev polynomials of the first kind, $f_l = T_l(u)$. Since $T_l(\pm 1)=(\pm1)^l$, every term in Eq.~\eqref{EqBasisDirichlet} carries the correct edge behavior. The strength of the edge singularity, given by $\sum_l (\pm1)^l\, b_{\kk,l}$ at $u\to\pm1$, is directly related to the strength of diffraction at the edges, while the higher orders $l$ resolve the mode structure further away from the edges. For the Neumann modes of App.~\ref{AppNeumannProblem}, the double-layer potential instead vanishes as $\sqrt{1-u^2(\bm s)}$ at the edges, so that the Chebyshev polynomials of the second kind $U_l(u)$ must be used.

The weighted expansion of the boundary potential $\mu_{\mathrm{k}}$ in Eq.~\eqref{EqBasisDirichlet} reduces the integral equation \eqref{eq:IntegralEq}, after projection onto the same basis functions and truncation, into a matrix equation, 
$Y_{\mathrm{k}} \bm b_\mathrm{k} = 0$, with the matrix elements, 
\begin{align} 
\label{EqSigma}
\left[Y_{\mathrm{k}}\right]_{nl}  =\int_{\partial \Omega \times \partial \Omega } &\frac{\mathrm{d}^{\mathscr{q}} s \  \mathrm{d}^{\mathscr{q}} s' }{\sqrt{1-u^2(\bm s)}\sqrt{1-u^2(\bm s')}} \\
&\times f^*_n(\bm s) G_{\kk} (\bm s,\bm s')  f_l(\bm s') . \nonumber
\end{align} 
The existence of a non-trivial solution of $Y_\kk \bm b_\mathrm{k} = 0$ is equivalent to the matrix $Y_\kk$ becoming singular. Thus, the resonance poles $\kappa_{\bm j}$ are characterized and found by 
\begin{align}
    \lim_{\mathrm{k} \rightarrow \kappa_{\bm j}} \mathrm{det} \left( Y_{\mathrm{k}} \right) = 0
    \label{EqResCond}
\end{align}
where $\mathrm{k}$ is continued into the lower complex half-plane.  The coefficient vectors \mbox{$\bm b_{\bm j} = \lim_{\kk \rightarrow \kappa_{\bm j}} \bm b_\mathrm{k}$} , on the other hand, are then found as the kernel of the singular matrix, up to a global amplitude. 
To fix this amplitude, we choose the normalization
\begin{align}
    \lim_{\kk\rightarrow \kappa_{\bm j}} \bm b_{\bm j}^T\,\partial_\kk Y_{\kk}\,\bm b_{\bm j} = 1.
        \label{YNorms}
\end{align}

The scalar QNM $\phi_{\mathrm{k}}(\bm r)$ is eventually derived by propagating the found boundary potential, 
\begin{subequations}
    \label{eq:GreenMatrixElements}
    \begin{align}
        \label{EqPhiVecs}
        \phi_{\mathrm{k}}(\bm r) = \bm b_\mathrm{k}^T \bm g_\mathrm{k}(\bm r),
    \end{align}
    with the vector $\bm g_\mathrm{k}(\bm r)$, whose elements
    \begin{align}
            \label{Eq:Vecg}
             g_{\kk,l}(\bm r)= - \!\int_{\partial \Omega} \!\!\!  \mathrm{d}^{\mathscr{q}} s' \ G_{\mathrm{k}} (\bm r, \bm s' ) \frac{f_l(\bm s')}{\sqrt{1-u^2(\bm s')}},
    \end{align}
\end{subequations}
are the fields generated at $\bm r$ by the individual weighted basis functions on the mirrors.

For the driven problem, we insert the expansion~\eqref{eq:DrivenExpansion} into the integral equation~\eqref{eq:DrivenBIE} and project onto the same weighted test functions $f_l/\sqrt{1-u^2}$ as in Eq.~\eqref{EqSigma}. On the left-hand side, this yields the same matrix $Y_\kk$, cf.~Eq.~\eqref{EqSigma}, now acting on the coefficient vector $\bm v_\kk(\bm r')$. On the right-hand side, the incident field $G_\kk(\bm s,\bm r')$ is projected onto the test functions. By reciprocity, $G_\kk(\bm s,\bm r') = G_\kk(\bm r',\bm s)$, this projection equals $-g_{\kk,l}(\bm r')$ of Eq.~\eqref{Eq:Vecg}, i.e., up to the sign of the single-layer representation, the field generated at $\bm r'$ by the $l$-th basis function\footnote{Strictly, this holds for real basis functions, $f_n^* = f_n$, as the Chebyshev polynomials of the 2D setup. In the 3D setup, the azimuthal factor $e^{\mathrm{i}\ell\varphi}$  is complex; the problem then decouples into azimuthal blocks, cf.~Eq.~\eqref{eq:BlockDecomposition}, each involving only the real polynomials $T_l(u)$, and the statement holds blockwise. In the same way, reciprocity, $G_\kk(\bm s,\bm s') = G_\kk(\bm s',\bm s)$, renders $Y_\kk$ complex symmetric, $Y_\kk^T = Y_\kk$.}.
The integral equation~\eqref{eq:DrivenBIE} thus reduces to the linear system $Y_\kk\,\bm v_\kk(\bm r') = -\bm g_\kk(\bm r')$. In contrast to the homogeneous system of the resonance condition, it has a unique solution for every real $\kk$, since $Y_\kk$ becomes singular only at the complex poles $\kappa_{\bm j}$ of Eq.~\eqref{EqResCond}.

Solving the linear system for the coefficients, $\bm v_\kk(\bm r') = -Y_\kk^{-1}\bm g_\kk(\bm r')$, determines the boundary potential~\eqref{eq:DrivenExpansion}. Since the propagation of each basis function to $\bm r$ is given by $\bm g_\kk(\bm r)$, cf.~Eq.~\eqref{Eq:Vecg}, Eq.~\eqref{eq:ScattSingleLayer} becomes $G^{\rm scatt}_\kk(\bm r,\bm r') = \bm g_\kk^T(\bm r)\,\bm v_\kk(\bm r')$, which yields the scattering part of the Green's function in closed matrix form,
\begin{equation}
     G^{\rm scatt}_\kk(\bm r,\bm r') = -\,\bm g_\kk^T(\bm r)\,Y_\kk^{-1}\,\bm g_\kk(\bm r') .
   \label{eq:GscattMatrix}
\end{equation}
As $Y_\kk^{-1}$ contains the scattering between the mirrors to all orders, Eq.~\eqref{eq:GscattMatrix} includes all round trips and the diffraction at the mirror edges without further approximation.

The homogeneous and the driven problem are connected through the poles of $Y_\kk^{-1}$. Expansion of the kernel in Eq.~\eqref{eq:GscattMatrix} yields near a simple pole, 
\begin{align}
Y_\kk = Y_{\bm j} + (\kk-\kappa_{\bm j})\,\partial_\kk Y_\kk + \mathcal O\big((\kk-\kappa_{\bm j})^2\big). 
\label{EqYExpand}
\end{align}
Due to reciprocity, $Y_\kk^T=Y_\kk$,  it follows from the resonance condition $Y_{\kappa_{\bm j}}\bm b_{\bm j}=0$ also $\bm b_{\bm j}^T Y_{\kappa_{\bm j}}=0$. Thus, the inverse of $Y_\kk$ admits via Eq.~\eqref{EqYExpand} the Laurent expansion
\begin{equation}
    Y_\kk^{-1} = \frac{\bm b_{\bm j}\bm b_{\bm j}^T}{(\kk-\kappa_{\bm j})\,\bm b_{\bm j}^T\partial_\kk Y_\kk\,\bm b_{\bm j}} + \mathcal O(1)
    = \frac{\bm b_{\bm j}\bm b_{\bm j}^T}{\kk-\kappa_{\bm j}} + \mathcal O(1),
    \label{EqYInvLaurent}
\end{equation}
which requires only a simple zero of $Y_\kk$ with $\bm b_{\bm j}^T\partial_\kk Y_\kk\bm b_{\bm j}\neq0$, as is the case within each azimuthal block in 3D. The normalization~\eqref{YNorms} fixes only the denominator in the second step. Equation~\eqref{EqYInvLaurent} is the Laurent expansion~\eqref{GreensTensorScatt} in the weighted Chebyshev basis: the driven problem has its poles exactly at the zeros of Eq.~\eqref{EqResCond}, and the residues are given by the coefficient vectors $\bm b_{\bm j}$ of the homogeneous problem. With Eq.~\eqref{EqPhiVecs}, the coefficients of the driven problem become near the pole
\begin{equation}
    \bm v_\kk(\bm r') \simeq \bm b_{\bm j}\,\frac{\phi_{\bm j}(\bm r')}{\kappa_{\bm j}-\kk},
    \label{EqVLaurent}
\end{equation}
i.e., the source excites the boundary potential of the scalar QNM with the amplitude $\phi_{\bm j}(\bm r')/(\kappa_{\bm j}-\kk)$.
Inserting Eq.~\eqref{EqYInvLaurent} into Eq.~\eqref{eq:GscattMatrix} and using Eq.~\eqref{EqPhiVecs} yields $G^{\rm scatt}_\kk(\bm r,\bm r')\simeq\phi_{\bm j}(\bm r)\phi_{\bm j}(\bm r')/(\kappa_{\bm j}-\kk)$ near the pole, i.e.\ the residue $\mathsf Z_{\bm j}=\phi_{\bm j}\phi_{\bm j}$ in the convention of Eq.~\eqref{eq:residue}.
Accordingly, we find by means of Eq.~\eqref{PertSeries} at leading order in 3D and exact in 2D, cf. Eq.~\eqref{eq:residue_qnm}, for the residue
\begin{align}
    \mathsf{Z}_{\bm j} (\bm r, \bm r') = \phi_{\bm j}(\bm r)  \bm e_\mathrm{p} \otimes \phi_{\bm j}(\bm r') \bm e_\mathrm{p}
    \label{EqResidueScalar}
\end{align}
with the scalar QNMs $\phi_{\bm j}$, obtained when inserting $\kappa_{\bm j}$ and $\bm b_{\bm j}$ of Eq.~\eqref{EqSigma} into Eq.~\eqref{eq:GreenMatrixElements}.

By definition, the non-resonant scattering part follows by subtracting the pole term from the scattering part of the Green's tensor, cf.~Eqs.~\eqref{GreensTensor} and~\eqref{eq:remainder_split}. With Eq.~\eqref{eq:ScalarScatt} and the residue~\eqref{EqResidueScalar}, its component along the dipole reads
\begin{equation}
    \bm e_{\rm p}\cdot\mathsf{R}^{\rm scatt}_\kk(\bm r,\bm r')\cdot\bm e_{\rm p} \simeq G^{\rm scatt}_\kk(\bm r,\bm r') - \frac{\phi_{\bm j}(\bm r)\,\phi_{\bm j}(\bm r')}{\kappa_{\bm j}-\kk} .
    \label{eq:RemainderBIE}
\end{equation}
Since $G^{\rm scatt}_\kk$ diverges at the poles of the resonance condition~\eqref{EqResCond}, the subtraction cancels this divergence only if $\kappa_{\bm j}$ and $\phi_{\bm j}$ are obtained from the same discretization of $Y_\kk$ that determines $G^{\rm scatt}_\kk$.\footnote{If several poles are treated explicitly, as in Sec.~\ref{Sec:EffModelRemainder}, the pole terms of all of them are subtracted in Eq.~\eqref{eq:RemainderBIE}, and the remainder contains only the poles not treated explicitly.} Together with the free-space part, Eq.~\eqref{eq:remainder_split} then yields the full remainder $\mathsf{R}_\kk$.

The resonant and the non-resonant parts of the Green's tensor~\eqref{GreensTensor} are thus governed by the same matrix $Y_\kk$. It is evaluated at the complex poles $\kappa_{\bm j}$ for the scalar QNMs and at real wavenumbers $\kk$ for the remainder, and the two problems differ only in their right-hand side. Hence, only the matrix $Y_\kk$ of Eq.~\eqref{EqSigma} and the vectors $\bm g_\kk(\bm r)$ of Eq.~\eqref{Eq:Vecg} have to be discretized; the remainder itself, cf.\ Eq.~\eqref{eq:remainder_source}, is not solved as a separate problem. As $Y_\kk$ does not depend on the position of the source, several emitters require only additional source vectors $\bm g_\kk(\bm r_i)$. The weighted Chebyshev expansion therefore needs to be converged only once for a given geometry. 

In the next section, we specify the 2D and 3D mirror geometries, write down the explicit matrix elements of $Y_\kk$ and scalar QNMs $\phi_{\bm j }$, and show that a few basis functions already suffice to converge the poles and scalar QNMs.

\section{Efficient numerical solution}

To quantify our results, we consider two opposing and symmetric aligned mirrors, placed in free space, such that paraxial beams are supported. Aiming for a wide range of applications, we evaluate two different setups, a 2D paraxial setup and a 3D paraxial setup.   
The 2D setup is modeled with homogeneous boundaries along the $z$-direction with two curved mirrors making a 2D resonator in the cartesian $x$-$y$ plane, as shown in Fig.~\ref{FigFullModel}. 
For the 3D setup we choose instead spherically-curved mirrors with the optical axis aligned in the $z$-direction, as shown in Fig.~\ref{FigMirrors}. In both setups,  the mirrors are characterized, as in Fig.~\ref{FigMirrors}, by their radius of curvature  \(R\), the shift \(d\), the mirror distance \(L\) and the angular extent  \(\epsilon\), and the resonator by the stability parameter \(g = 1 - L/R\), which for \(|g|<1\) defines the regime of resonator geometries in which paraxial solutions exist~\mbox{%
\cite{Kogelnik}}\hskip0pt%
.
To isolate the finite-aperture effects, we consider the mirrors to be non-leaky with negligible mirror thickness~\footnote{Non-leaky mirrors are not a restriction of the presented approach, as mirror transmission enters only through modified boundary conditions. {For partially transmitting mirrors, both terms in Eq.~\eqref{PhiGreenFull} remain, but the boundary values $\phi_\kk$ and $\partial_{\bm n'}\phi_\kk$ on $\partial\Omega$ are related by the transmission condition. Equation~\eqref{PhiGreenFull} can then be expressed in terms of a single effective boundary potential, provided that the mirror media are reciprocal and do not radiate by themselves.} Strong transmission couples the single- and double-layer potentials, cf.\ Sec.~\ref{SecBIE}, and thus requires further derivations within the same framework. Weak transmission, as in most high-finesse resonators studied in the literature, simply adds to the finite-aperture loss, $\operatorname{Im}(\kappa_{\bm j}L)\to\operatorname{Im}(\kappa_{\bm j}L)-T/2$ for a power transmission $T$ per reflection~\cite{Benedikter,Hunger,Kleckner2010}, so that the description remains unchanged.}.

In this section we explicitly write down the resonance conditions and the scalar QNMs in the case of a 2D and 3D setup with finite Dirichlet mirrors elaborated in the previous section, based on Eqs.~\eqref{ModeSingleLayer} and~\eqref{EqSigma}. 
Note that the length of the mirror half-arc  enters the derived expressions through the Jacobian \mbox{$a =  R \epsilon/2$} of the mirror parametrization 
cf. Fig.~\ref{FigMirrors}.

We give these expressions explicitly only for the poles and scalar QNMs. The scattering part of the Green's function, and with it the remainder, follows from the same quantities without further derivation: the vectors $\bm g_\kk(\bm r)$ are given by Eqs.~\eqref{ScalarModeFull2D} and~\eqref{DirichletPhi3D} with $\bm b_\kk$ replaced by the unit vector of the respective basis function, cf.\ Eq.~\eqref{EqPhiVecs}. Together with $Y_\kk$ evaluated at real $\kk$, in 3D blockwise, cf.\ Eq.~\eqref{eq:BlockDecomposition}, they yield $G^{\rm scatt}_\kk$ via Eq.~\eqref{eq:GscattMatrix} and the remainder via Eq.~\eqref{eq:RemainderBIE}. This full solution also serves as the starting point of the effective remainder model in Sec.~\ref{Sec:EffModelRemainder}.

\label{FullModel}

\subsection{2D setup}
\label{FullModel2DSetup}

We parametrize the two mirrors $\partial\Omega_\sigma$, labeled by $\sigma=\pm$ for the mirror centered at $\pm L/2$ on the optical axis, by the normalized mirror coordinate $u\in[-1,1]$,
\begin{equation}
    \bm \gamma_\sigma(u)
    = \left(\sigma R \cos \left( \epsilon u/2 \right) - \sigma d  \right) \bm e_x + \left( R \sin\left( \epsilon u/2\right) \right) \bm e_y ,
    \label{Parametrization2D}
\end{equation}
Splitting the coefficient vector of Eq.~\eqref{EqBasisDirichlet} into the parts $\bm b_\sigma$ on the mirrors $\partial\Omega_\sigma$, and labeling the rows of $Y_\kk$ analogously by  $\tau = \pm$,  Eq.~\eqref{EqSigma}  yields the matrix elements in the case of the 2D setup
\begin{subequations}
\begin{align}
    \left[ Y_{\kk} \right]_{(\tau,l),(\sigma,h)}
    = &\ii \frac{a^2}{4}
    \int_{-1}^{1}
    \int_{-1}^{1}\!\!\!\,\mathrm{d}v\,\mathrm{d}u
    \frac{
        T_l(u)\,
        T_h(v)
    }{
        \sqrt{1-u^2}\sqrt{1-v^2}
    }\nonumber\\
       &\times H_0^{(1)}
        \left(\kk D_{\tau\sigma}(u,v)\right)
        \end{align}
    \label{GalerkinY2D}%
\end{subequations}
with the distance function
    \begin{equation}
        D_{\tau\sigma}(u,v)
        =
        \left|\bm \gamma_\tau(u)-\bm \gamma_\sigma(v)\right|.
        \label{DistanceOperator}
    \end{equation}
The mirror indices $\tau,\sigma$ render $Y_\mathrm k$ a $2\times2$ block matrix; owing to the reflection symmetry through the midplane, the resonance condition~\eqref{EqResCond} thus separates into two conditions for the even and the odd modes, corresponding to symmetric and antisymmetric boundary potentials on the two mirrors~\footnote{This separation becomes explicit in Sec.~\ref{EffModel}, where the self-interaction $A_\mathrm k$ and the mirror-to-mirror propagation $B_\mathrm k$ correspond to the diagonal and off-diagonal blocks of $Y_\mathrm k$. Their pairing with the parity sign $(-1)^q$ yields the two resonance conditions $\big(A_{\bm j}\mp B_{\bm j}\big)[\mu_{\bm j}]=0$ for even and odd $q$, cf.\ Eq.~\eqref{eq:ResEigVal}.}.
This is as for Dirichlet mirrors, the surface normals of the mirrors are assumed with $\pm \bm e_x$  and thus do not enter Eqs.~\eqref{GalerkinY2D} and~\eqref{ScalarModeFull2D}; their direction fixes only the sign of the boundary potential, cf.\ Sec.~\ref{SecBIE}. Furthermore, the mirror symmetry relates the coefficients on both mirrors by $b_{-,l}=-(-1)^q\,b_{+,l}$, cf.\ Eq.~\eqref{eq:ResEigVal}.
The resonance poles $\kappa_{\bm j}$ of Eq.~\eqref{GalerkinY2D} are then found by means of Eq.~\eqref{EqResCond}.
For the scalar QNMs of Eq.~\eqref{ModeSingleLayer}, this yields
\begin{align}
    \phi_{\kk}(\mathbf r)
    =&-\ii
    \frac{a}{4}
    \sum_{l,\sigma}
    b_{\sigma,l}
    \int_{-1}^{1}\!\!\!\! \mathrm{d}v\,
    H_0^{(1)}
    \left(\kk|\mathbf r- \bm \gamma_{\sigma}(v)|\right)\nonumber\\
    &\times \frac{T_l(v)}{\sqrt{1-v^2}}.\label{ScalarModeFull2D}
\end{align}
Recall that the translation invariance along the $z$-direction in 2D, results in an exact construction of the vectorized QNMs in Eq.~\eqref{PertSeries} for PEC boundary conditions. In the following subsection we give a brief numerical example of the scalar modes in Eq.~\eqref{ScalarModeFull2D}.

\subsection{Numerical example: Modes of the 2D resonator}
\label{subsec:2DNumerics}

 \begin{figure*}[t]
    \centering
    \includegraphics[width=1\linewidth]{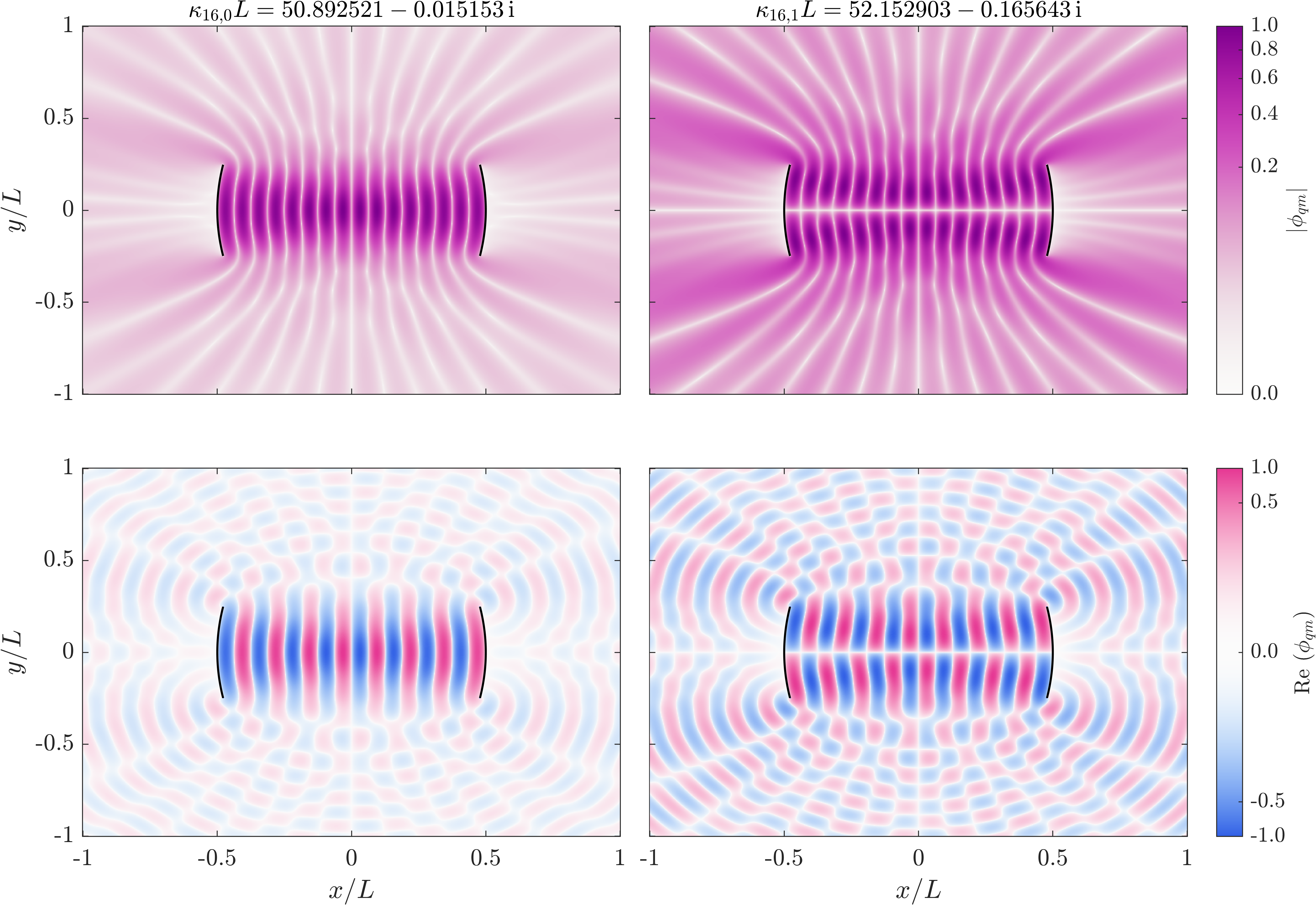}
    \caption{Normalized modes of a field polarized in $z$-direction in terms of the scalar modes of the full 2D description for $(q,m) =(16,0)$ (left),  $(q,m) =(16,1)$ (right). The parameters of the system are chosen such that $g =0.3$ and $\epsilon = 20^\circ$. For each mode number we plot the absolute value of the mode functions and their corresponding real part. Due to the phase information still contained in the real part, diffraction on the mirror edges can be observed. For the absolute value instead, radiation leaving the resonator on the open parts is more prominent. Outside the resonator, the plotted mode functions grow as $e^{|\mathrm{Im}\,\kappa_{\bm j}|\rho}$; relative to the field radiated at $\mathrm{Re}\,\kappa_{\bm j}$, their amplitude is thus enhanced by up to about $3\,\%$ for $(16,0)$ and $20\,\%$ for $(16,1)$ within the plotted region. The mirrors are added additionally to the plots by the black lines. To highlight the amplitude leakage which is especially for the $(16,0)$ mode shadowed by the amplitude of the QNM between the mirrors, we choose a color scale with $|\phi_{qm}|^\alpha$, where $0 < \alpha <1$ and $\phi_{qm}$ the normalized scalar QNM of Eq.~\eqref{ScalarModeFull2D}. This is applied similarly to the plots of $\mathrm{Re}(\phi_{qm})$.} 
    \label{FigFullModel}
\end{figure*}

In the full description given by the numerical solutions of Eqs.~\eqref{GalerkinY2D} and~\eqref{ScalarModeFull2D} the obtained modes and resonances emerge from the full free space Green's function of Eq.~\eqref{Green2D} and the full boundary potential of Eq.~\eqref{EqBasisDirichlet}. Consequently, the solutions $\phi_{\bm j}$ contain not only the mode structure of paraxial modes, but also leakage into free space, higher order paraxial components and diffraction effects on the mirror edges.
This is highlighted in the following example of a 2D paraxial setup, homogeneous in $z$-direction. Below we choose the angular extent $\epsilon = 20^\circ$ of the mirrors  and  the stability parameter $g =1-R/L =  0.3$.

Especially the contour plots of the modes absolute amplitude in the first row of Fig.~\ref{FigFullModel} show, that, besides the QNM preserving the standing wave characteristics between the mirrors, it simultaneously describes the continuation of radiation into free space. 

When additionally considering the phase information of the QNMs by plotting only the real part of the mode amplitude in the second row of Fig.~\ref{FigFullModel}, we find the modes forming outgoing wave fronts. 
Both of these effects increase strongly when comparing the approximately tenfold increase between the imaginary parts of $\kappa_{16,0}$, shown in the left column of Fig.~\ref{FigFullModel}, and $\kappa_{16,1}$, shown in the right column. 
On the mirrors, highlighted with black lines in Fig.~\ref{FigFullModel}, the mode amplitude reduces to zero as given by the boundary condition~\eqref{ScalarInnerBoundary} on the inner boundaries. 

Note that outside the resonator, the QNM amplitude exceeds the field radiated by the QNM's boundary potential at the real wavenumber $\mathrm{Re}\,\kappa_{\bm j}$ by the factor $e^{|\mathrm{Im}\,\kappa_{\bm j}|\rho}$, with $\rho$ the path length from the mirrors, cf.\ Sec.~\ref{Sub:GreenAndRes}. Within the plotted region, this amounts to at most about $3\,\%$ for the $(16,0)$ mode, but to about $20\,\%$ for the $(16,1)$ mode, whose imaginary part is about ten times larger. The wavefronts and the diffraction pattern are not affected, as they are determined by $\mathrm{Re}\,\kappa_{\bm j}$. 
This growth is a consequence of causality, and it is compensated by the non-resonant remainder of Eq.~\eqref{GreensTensor}, such that pole term and remainder together describe the field further away from the resonator; equivalently, far-field quantities are obtained by propagating the boundary potential at the real wavenumber~\cite{Kristensen2,LalaneDivQNM}. The observables considered in this work require the Green's tensor at emitter positions inside the resonator, where both terms are included and the growth is of relative order $|\mathrm{Im}\,\kappa_{\bm j}|L=\pi/(2\mathcal{F})\ll1$  for experimentally relevant values of the finesse $\mathcal{F}$, i.e.\ of the free spectral range $\pi/L$ divided by the linewidth $2|\mathrm{Im}\,\kappa_{\bm j}|$ . The $(16,1)$ mode, with $\mathcal{F} \approx 13$, serves here only as an illustration of strong leakage.

\subsection{3D setup}
\label{FullModel3DSetup}

For the spherical mirrors of the 3D problem, cf. Fig.~\ref{FigMirrors}, we find the parametrization of the mirrors
\begin{align}
\bm{\gamma}_\sigma(u,\varphi)
=& R \sin\left(\epsilon u/2\right) \left[ \cos(\varphi) \bm e_x + \sin(\varphi) \bm e_y  \right] \nonumber \\ &+ \left( \sigma R \cos\left(\epsilon u/2\right)-\sigma d \right) \bm e_z
\label{Parametrization3D}
\end{align}
with the normalized radial mirror coordinate  $u\in[0,1]$, the azimuthal angle  $\varphi\in[0, 2\pi)$ and the mirror label $\sigma=\pm$ as in Eq.~\eqref{Parametrization2D}.

In the three-dimensional setting, we use for the boundary potential the function basis,  up to normalization,
\begin{equation}
    f_{l\ell}(u,\varphi) \propto T_l(u) \e^{\ii \ell \varphi}.
\end{equation} Due to the azimuthal symmetry of the setup, the distance function is only a function of $\delta = \varphi-\varphi'$, i.e. $|\bm\gamma_\tau(u,\varphi) - \bm\gamma_{\sigma}(v,\varphi') | = D_{\tau \sigma}(u,v,\varphi-\varphi')$ . This is directly inherited by the free space Green's tensor evaluated at the mirrors. Consequently, we find for the matrix elements of Eq.~\eqref{EqSigma}, $\left[ Y_\kk \right]_{(\tau,l,\ell')(\sigma,h,\ell)} = \delta_{\ell,\ell'} [y_\kk^{(\ell)}]_{(\tau,l)(\sigma,h)}$ . This block diagonal structure implies a  separation of the resonance condition Eq.~\eqref{EqResCond}, 
\begin{equation}
    \label{eq:BlockDecomposition}
    \mathrm{det} \left( Y_\kk \right) = \prod_\ell \mathrm{det} \left( y^{(\ell)}_\kk \right), 
\end{equation}
 with the elements of the reduced matrix,
\begin{widetext}
\begin{align}
     \left[ y_\kk^{(\ell)} \right]_{(\tau,l),(\sigma,h)}
    &=
    \frac{R^2a^2}{2}
    \int_{0}^{1}\!\!\dd u
    \int_{0}^{1}\!\!\dd v
    \int_{0}^{2\pi}\!\!\mathrm{d}\delta
    \sin\left(\epsilon u/2\right)
    \sin\left(\epsilon v/2\right)
    \frac{
        T_n(v)\,
        \exp\left[
            \ii \kk
            D_{\tau\sigma}
            \left(
                u,
                v,\delta
            \right)
        \right]\,
        T_h(u)
    }{
        \sqrt{1-v^2}\sqrt{1-u^2}\,
            D_{\tau\sigma}
            \left(
                u,
                v,\delta
            \right)
    }e^{\ii \ell\delta}.
    \label{DirichletY3D}
\end{align}

For the scalar QNMs of Eq.~\eqref{ModeSingleLayer}, we find
\begin{align}
    \phi_{\kk}(\mathbf r) &= -\frac{R a}{4\pi}\sum_{l,\sigma}b_{\sigma,l,\ell}\int_{0}^{1}\!\!\mathrm{d}v\int_{0}^{2\pi}\!\!\mathrm{d}\varphi'\,\sin\left(\frac{\epsilon v}{2}\right)\frac{\exp\left[\ii\kk\left|\mathbf r-\bm\gamma_\sigma(v,\varphi')\right|\right]}{\left|\mathbf r-\bm\gamma_\sigma(v,\varphi')\right|}\frac{T_l(v)}{\sqrt{1-v^2}}e^{\ii \ell \varphi'}.\label{DirichletPhi3D}
\end{align}
\end{widetext}

Here the integration domain follows from the parametrization of Eq.~\eqref{Parametrization3D}.
In the numeric evaluation it can be suitable to scale the basis functions by $v^{|\ell|}$, which avoids the non-analytic behavior of $e^{\ii \ell\varphi}$  at the beam center for $\ell\neq0$ . This scaling does not alter the resonance condition presented.

\section{Analytic treatment for finite mirror extension}
\label{EffModel}

The full description of Secs.~\ref{THEORY} and~\ref{FullModel} derives poles, QNMs and remainder from the matrix $Y_\kk$, but the poles -- still require a root search in the lower complex half plane --, and their dependence on the mirror geometry remains implicit.
We now derive a refined resonance condition~\eqref{eq:ResEigVal} and use this to semi-analytically construct an aperture-corrected Gaussian approach. With paraxial kernels, the resonance condition with infinite mirrors is exactly solved by the Gaussian modes, which serve as a leading order description. The finite aperture then enters as a correction, controlled by the ratio $X_{\bm j}$ of mirror size and beam width on the mirror. This explicitly illustrates how the system parameters affect the poles and residues of the Green's tensor~\eqref{GreensTensor} and thus the resonances, linewidths and coupling constants.

We introduce the finite aperture by projecting the infinite-mirror boundary potentials onto the physical mirror surfaces. The commonly used clipping model~\cite{Clip2,Clip3,Wissenberg} keeps the Gaussian mode of infinite mirrors unchanged and identifies the fraction of its power falling outside the mirror aperture at each reflection with the diffraction loss. It thus adds a loss rate to the Gaussian pole, while the mode itself remains the infinite-mirror solution. 
In our approach, the truncated boundary potentials enter the representation of the field and the resonance condition, cf.\ Eqs.~\eqref{eq:IntegralEq} and~\eqref{EWProblemFull}. The resulting poles thus also include the loss due to the mismatch between the truncated field and the cavity mode~\cite{Benedikter}, and the QNMs acquire the correction $\Delta\chi_{\bm j}(\bm r)$ of Sec.~\ref{SecModeCorr}, which extends the clipping model. The mirror edges, which the projection alone cannot describe, require a further correction of the boundary potentials.

Section~\ref{SecZeroPoint} introduces the projection onto the finite mirrors and rewrites the resonance condition as an eigenvalue problem given by the so called one-pass operator, which at leading order yields the resonance condition of the paraxial problem projected onto the finite mirrors. Section~\ref{SecParaxialKernels} derives the paraxial integral kernels and shows that, for infinite mirrors, the eigenfunctions of the paraxial one-pass operator are the Gaussian boundary potentials, which serve as leading order description. Sections~\ref{SecWavenumberCorr} and~\ref{SecModeCorr} derive the corrections to the poles and to the QNMs, including the edge correction, and Secs.~\ref{SecNormalization} and~\ref{Sec:EffModelRemainder} provide the normalization and the non-resonant remainder. Section~\ref{Sec:PurcellCoeff} validates the approach and discusses its range of validity.

\subsection{Leading order description and projection onto finite mirrors}
\label{SecZeroPoint}

To relate the finite-mirror problem to the familiar paraxial solutions, we introduce the width $\mathrm{w}_{\bm j}$ of the paraxial beam on the mirror, i.e.\ the radius at which the intensity of the fundamental Gaussian mode drops to $1/e$, cf.\ App.~\ref{AppWaveNumberCorr1},
\begin{align}
    \mathrm{w}_{\bm j}^2 =
    \frac{L}{\Re(\kappa_{\bm j}) \sqrt{1 - g^2}},
    \label{BeamWidth2}
\end{align}
and compare it with the half-arc $a=R\epsilon/2$ of the mirror, cf.\ Sec.~\ref{FullModel}. Their ratio $X_{\bm j}=a/\mathrm{w}_{\bm j}$ quantifies how strongly the finite aperture affects the $\bm j$-th mode. The paraxial solutions describe the resonator in the limit of mirrors much larger than the beam,
\begin{align}
    X_{\bm j} = \frac{R \epsilon}{2\mathrm{w}_{\bm j}} \gg 1.
    \label{LargeMirrorLimit}
\end{align}
In this limit, the field at the mirror edges is exponentially small, such that edge effects, i.e.\ the edge weights of the boundary potentials and the broken translation invariance near the edges, drop out. For beams whose spot size on the mirror is comparable to the aperture, we reintroduce the finite aperture as corrections: first by projecting the boundary potentials onto the finite mirrors, and, where the field at the edges is no longer negligible, by an additional edge correction, cf.\ Sec.~\ref{BeyondCorr}.

\begin{figure}[tb]
    \centering
    \includegraphics[width=0.65\linewidth]{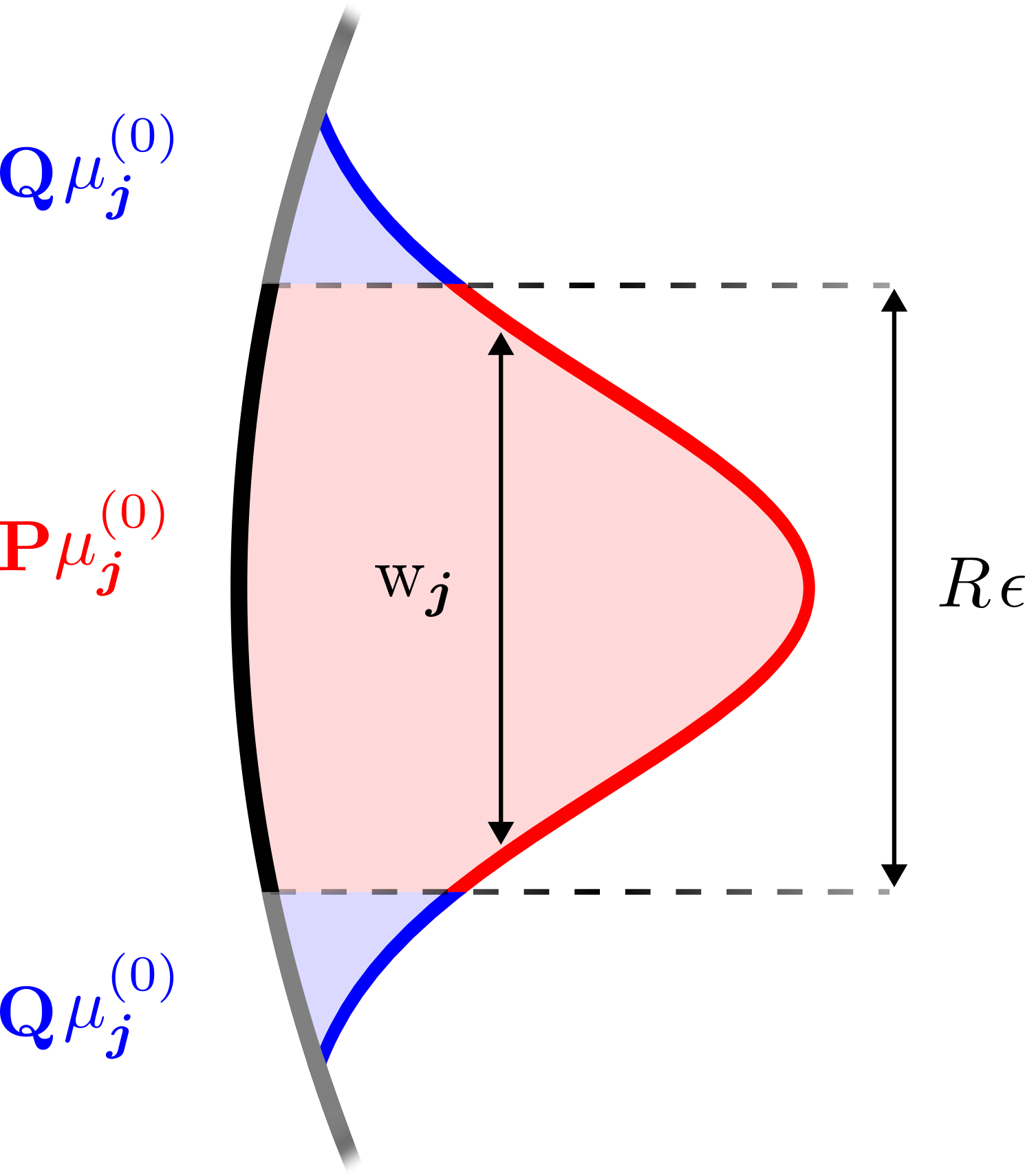}
    \caption{Demonstration of the continuation of the finite mirrors (black) to the infinite mirror case (black and gray) by means of projecting the boundary potentials. While for the infinite mirror case wavenumbers and mode functions are given by the standard Gaussian solutions (red and blue), finite mirrors clip (blue) and thus change the mode profile on the mirrors. This yields an inevitable change in wavenumbers and mode functions.}
    \label{FigClipping}
\end{figure}

In order to describe the finite aperture in terms of these solutions, we extend the mirror coordinate $\bm s$ beyond the mirror edges to $\tilde{\bm s}\in\mathbb R^{\mathscr q}$, as shown in Fig.~\ref{FigClipping}, and define the projection 
\begin{subequations}
\begin{align}
    \mathbf{P} = \begin{cases}
        \mathbf{1}, \quad \tilde {\bm s}' \in \partial \Omega\\
        \bm 0, \quad \tilde {\bm s}' \notin \partial \Omega
    \end{cases}.
    \label{PCases}
\end{align}
onto the physical mirror surface $\partial \Omega$.
With the complementary projection $\mathbf Q$, we find
\begin{align}
    \mathbf{P} + \mathbf{Q}&= \mathbf{1}, \quad\mathbf{P} = \mathbf{P}^\dagger, \quad\mathbf{Q} = \mathbf{Q}^\dagger.
    \label{AFGedenkFormel}
\end{align}
\label{ProjectionOperators}
\end{subequations}
For $\mathbf{P} = \mathbf{1}$ and $\mathbf{Q} = \mathbf{0}$, we obtain what we refer to as the infinite-mirror case: the mirror is extended beyond its physical edge, keeping the paraxial, quadratic profile of the spherical mirror near the optical axis, up to a size at which condition~\eqref{LargeMirrorLimit} is met. The extended mirrors nevertheless remain small compared with the distance $|\tilde{\bm s}|\sim\sqrt{LR}$ from the optical axis at which the quadratic profiles of the two mirrors would intersect, since $\mathrm{w}_{\bm j}^2/(LR)\ll1$, cf.\ Eq.~\eqref{BeamWidth2}. As the boundary potentials decay on the scale $\mathrm{w}_{\bm j}$, the integration over the extended mirror may then be carried out over $\mathbb R^{\mathscr q}$ with an exponentially small error, as discussed in Sec.~\ref{SecParaxialKernels}.

In order to derive analytic solutions from the full description of Sec.~\ref{FullModel}, we decompose the resonance condition, $0 = \int_{\partial \Omega} \mathrm{d}^{\mathscr{q}} s'\,G_{\kk} (\bm s,\bm s')\,\mu_{\kk} (\bm s')$, for $\bm s \in \partial \Omega$, cf.~Eq.~\eqref{eq:IntegralEq}, into two integral operators acting on the boundary potential, denoted by square brackets: the mirror-self-interaction kernel ($\tau=\sigma$),
 \begin{subequations}
\begin{align}
    A_{\kk}[\mu_{\kk}](\bm s)=  \int_{\partial \Omega_+} \!\!\ddd^\mathscr{q} s'\, G_{\kk}\big(\bm \gamma_+(\bm s), \bm \gamma_+(\bm s') \big)\, \mu_{\kk}(\bm s'),
    \label{OperatorA}
\end{align}
and the mirror-mirror kernel ($\tau\neq\sigma$),
\begin{align}
    B_{\kk}[\mu_{\kk}](\bm s)=  \int_{\partial \Omega_+} \!\!\ddd^\mathscr{q} s'\, G_{\kk}\big(\bm \gamma_-(\bm s), \bm \gamma_+(\bm s') \big)\, \mu_{\kk}(\bm s').
    \label{OperatorB}
\end{align}
\label{OperatorsAB}%
\end{subequations}
Here, $\sigma,\tau=\pm$ denote the mirror labels, with $\partial\Omega_+$ and $\partial\Omega_-$ representing the surfaces of the right and left mirrors, respectively, as parametrized in Eqs.~\eqref{Parametrization2D} and~\eqref{Parametrization3D}.
Whereas $B_\kk$ propagates the field from one mirror to the other, $A_\kk$ contains the self-interaction of the boundary potential on each mirror. Evaluated at the poles $\kappa_{\bm j}$, they yield the operators $A_{\bm j}$ and $B_{\bm j}$ acting on the boundary potentials $\mu_{\bm j}$.

Furthermore, we exploit the symmetry of the setup under reflection across the midplane between the mirrors, corresponding to $\sigma\to-\sigma$ in Eqs.~\eqref{Parametrization2D} and~\eqref{Parametrization3D}. Thus, the eigenfunctions have distinct parity $(-1)^{q+1}$, fixed by the longitudinal index $q$,i.e.\ they are even for odd $q$ and odd for even $q$ with respect to the center plane of the resonator. With this, the resonance condition~\eqref{eq:IntegralEq} reduces to
\begin{align}
    \left(A_{\bm j} - (-1)^q B_{\bm j}\right)\left[\mu_{\bm j}\right](\bm s)  = 0.
    \label{eq:ResEigVal}
\end{align}
Inverting the self-interaction
\footnote{The derivation of the eigenvalue equation for the boundary potential requires inverting one of the two kernels. We invert $A_{\bm j}$ rather than $B_{\bm j}$, since the propagation to the opposite mirror washes out any fine structure of the boundary potential. Undoing it, i.e.\ inverting $B_{\bm j}$, would have to recreate this structure and diverges. In contrast, $A_{\bm j}$ is local at leading order, cf.\ Eq.~\eqref{AApprox}, and $A_{\bm j}^{-1}B_{\bm j}$ then reduces to the Huygens--Fresnel propagator underlying the classical resonator eigenvalue problem~\cite{FoxLi,Siegman}.}, 
this can be read as an eigenvalue problem 
\begin{equation}
    U_{\bm j}[\mu_{\bm j}](\bm s) = A_{\bm j}^{-1} \left[ B_{\bm j} [\mu_{\bm j}] \right] (\bm s)= (-1)^q \mu_{\bm j}(\bm s).
    \label{EqOnePassOpFull}
\end{equation}
The so-defined one-pass operator $U_{\bm j}$ maps the boundary potential of one mirror onto that of the opposite mirror: $B_{\bm j}$ propagates the field radiated by the boundary potential to the opposite mirror, and $A_{\bm j}^{-1}$ returns the boundary potential this mirror must carry to cancel the incident field on its surface, i.e.\ the reflection.
Intuitively, a resonance requires the boundary potential to remain invariant under a full round trip, $U_{\bm j}^2 \left[ \mu_{\bm j} \right] = \mu_{\bm j}$. Owing to the midplane symmetry, the boundary potentials on the two mirrors coincide in mirrored coordinates up to the parity sign $(-1)^{q+1}$, which selects one of the two signs. A single pass therefore suffices, and the resonance condition~\eqref{eq:ResEigVal} requires the boundary potential to be mapped onto itself up to the sign $(-1)^q$. Consequently, scanning through the complex wavenumbers, a resonance pole is found where the one-pass operator has the eigenvalue $(-1)^q$.

In the following, we decompose $A_{\bm j}$ and $B_{\bm j}$ into their paraxial forms $A_{\bm j}^{(0)}$ and $B_{\bm j}^{(0)}$ and the higher-order contributions $\Delta A_{\bm j}$ and $\Delta B_{\bm j}$. Correspondingly, we write $\mu_{\bm j} = \mu^{(0)}_{\bm j} + \Delta \mu_{\bm j}$, where $\mu^{(0)}_{\bm j}$ denotes the eigenfunctions of the paraxial one-pass operator for infinite mirrors introduced below, and $\Delta \mu_{\bm j}$ their deviation from $\mu_{\bm j}$. With paraxial kernels, the one-pass operator is exactly solvable for infinite mirrors and yields the Gaussian modes. The finite aperture then enters through the projection $\mathbf P$ as a perturbation of these solutions, from which the corrections to the wavenumbers follow via the resonance condition~\eqref{eq:ResEigVal}.

The paraxial kernels are derived for infinite mirrors and thus act on the extended mirror coordinate $\tilde{\bm s}$, whereas $A_{\bm j}$ and $B_{\bm j}$ are defined on the physical, finite mirrors. To compare both on the same domain, we write the resonance condition~\eqref{eq:ResEigVal} in terms of $\tilde{\bm s}$. Since $A_{\bm j}$ and $B_{\bm j}$ involve only the physical mirrors, inserting the projections leaves the resonance condition unchanged,
\begin{align}
    \mathbf{P}\left(A_{\bm j} - (-1)^q B_{\bm j}\right)\mathbf{P}\left[\mu_{\bm j}\right](\tilde{\bm s}) = 0.
    \label{FirstEqAB}
\end{align}
After the decomposition into paraxial contributions and corrections, Eq.~\eqref{FirstEqAB} becomes
\begin{align}
\begin{split}
   &\mathbf{P}\left(A^{(0)}_{\bm j} - (-1)^q B^{(0)}_{\bm j}\right) \mathbf P\left[\mu_{\bm j}^{(0)}\right] (\tilde {\bm s})\\ 
   = &-\mathbf{P}\left(A^{(0)}_{\bm j} - (-1)^q B^{(0)}_{\bm j}\right) \mathbf P\left[\Delta \mu_{\bm j}^{\vphantom{(0)}}\right] (\tilde {\bm s})\\
   &-\mathbf{P}\left(\Delta A_{\bm j} - (-1)^q\Delta B_{\bm j}\right) \mathbf P\left[\mu_{\bm j}^{(0)} +\Delta \mu_{\bm j}^{\vphantom{(0)}} \right] (\tilde {\bm s}),
   \end{split}
   \label{EWProblemFull}
\end{align}
where the projections are no longer trivial, since the paraxial kernels and $\mu^{(0)}_{\bm j}$ extend beyond the mirror edges. Neglecting the higher orders $\Delta A_{\bm j}$, $\Delta B_{\bm j}$ and $\Delta\mu_{\bm j}$ thus yields the resonance condition of the paraxial problem projected onto the finite mirrors,
\begin{align}
\mathbf{P}\left(A^{(0)}_{\bm j} - (-1)^q B^{(0)}_{\bm j}\right)\mathbf{P}\left[\mu_{\bm j}^{(0)} \right] (\tilde {\bm s}) \simeq 0.
\label{ZerothOrderStart}
\end{align}
At leading order, the self-interaction $A^{(0)}_{\bm j}$ acts as a multiplication by a constant, as shown in Sec.~\ref{SecParaxialKernels}, and thus commutes with $\mathbf P$. With the paraxial one-pass operator $U^{(0)}_{\bm j}={A^{(0)}_{\bm j}}^{-1}B^{(0)}_{\bm j}$, Eq.~\eqref{ZerothOrderStart} then reads
\begin{align}
    \begin{split}
    \mathbf P\, U_{\bm j}^{(0)}\mathbf P\left[\mu_{\bm j}^{(0)}\right](\tilde{\bm s})&= {A_{\bm j}^{(0)}}^{-1}\,\mathbf P B_{\bm j}^{(0)} \mathbf P\left[\mu_{\bm j}^{(0)}\right](\tilde {\bm s})\\
    &\simeq  (-1)^{q}\, \mathbf P\left[\mu_{\bm j}^{(0)}\right] (\tilde{\bm s}).
    \end{split}
    \label{RoundTripOp2}
\end{align}
For $\mathbf P = \mathbf 1$, i.e.\ for infinite mirrors, where $\tilde{\bm s}$ covers the whole mirror, Eq.~\eqref{RoundTripOp2} reduces to $U^{(0)}_{\bm j}[\mu^{(0)}_{\bm j}](\tilde{\bm s})=(-1)^q\mu^{(0)}_{\bm j}(\tilde{\bm s})$. Its eigenfunctions $\mu^{(0)}_{\bm j}$ are the Gaussian boundary potentials of the paraxial resonator. These are discussed in Sec.~\ref{SecParaxialKernels}, together with the paraxial forms of the kernels $A_{\bm j}$ and $B_{\bm j}$ and the conditions under which the boundary potentials reduce to $\mu^{(0)}_{\bm j}$. Otherwise, i.e.\ for finite mirrors, Eq.~\eqref{RoundTripOp2} describes the paraxial kernels restricted to the physical mirrors. It is the starting point for the derivation of the corrections $\Delta k_{\bm j}$ to the Gaussian wavenumbers in Sec.~\ref{SecWavenumberCorr}.

\subsection{Paraxial kernels and Gaussian boundary potentials}
\label{SecParaxialKernels}

In this subsection, we specify the paraxial kernels $B^{(0)}_{\bm j}$ and $A^{(0)}_{\bm j}$, and the conditions under which the boundary potentials reduce to the eigenfunctions $\mu^{(0)}_{\bm j}$ of Eq.~\eqref{RoundTripOp2} for $\mathbf P=\mathbf 1$.

The mirror-mirror kernel $B_{\bm j}$ of Eq.~\eqref{OperatorB} determines the propagation of the beam between the mirrors. For the paraxial setup at hand, it is already well described by the paraxial or Fresnel mirror-mirror kernel $B_{\bm j}^{(0)}$~\cite{FoxLi,Siegman}. Its derivation from the retarded free-space Green's function follows from an expansion of $|\bm r-\bm s'|$, shown in App.~\ref{AppWaveNumberCorr1}, with corrections to the distance scaling as $\mathcal{O}(R \epsilon^{\mathscr{q}+2})$. A systematic expansion beyond the paraxial approximation is given in Ref.~\cite{Lax}.

In contrast to $B_{\bm j}$, the kernel $A_{\bm j}$ describes the field a mirror generates on its own surface. It couples all points of the same mirror and is singular at $\bm s=\bm s'$. Unlike $B_{\bm j}$, it therefore cannot be approximated by expanding the distance alone. Moreover, $A_{\bm j}$ integrates over the same mirror on which it is evaluated, and thus depends directly on the mirror domain, cf.\ Eq.~\eqref{OperatorA}. The mirror edges therefore enter the resonance condition in two ways. The boundary potential carries them most strongly, through the edge weights of Eq.~\eqref{EqBasisDirichlet}. In addition, the edges break the translation invariance of the self-interaction kernel along the mirror. To obtain a leading order $A_{\bm j}^{(0)}$ free of edge effects, we split $A_{\bm j}$ into two parts with distinct roles,
\begin{align}
    A_{\bm j} [\mu_{\bm j}](\bm s)= A_{\bm j}^{(\mathrm{bulk})}[\mu_{\bm j}](\bm s) + A_{\bm j}^{(\mathrm{curv})}[\mu_{\bm j}](\bm s).
    \label{ABulkACurv}
\end{align}
The curvature part $A_{\bm j}^{(\mathrm{curv})}$ contains the geometric effects of the mirror curvature and is negligible on the scale of the beam on the mirror. This does not mean that the mirror curvature is neglected altogether. For the setups considered here, the distances between two points on the same mirror within the beam radius $\mathrm{w}_{\bm j}$ are much smaller than the distances to the opposite mirror and than the radius of curvature $R$. The curvature therefore enters only through the mirror-mirror kernel $B_{\bm j}^{(0)}$, where the distance~\eqref{DistanceOperator} imprints it onto the phase of the kernel, cf.\ App.~\ref{AppWaveNumberCorr1}.
The bulk part $A_{\bm j}^{(\mathrm{bulk})}$ is the self-interaction of a flat mirror of the same extent, i.e.\ of the tangent plane restricted to the region $\tilde{\bm s}\in\partial\Omega$ that corresponds to the physical mirror. In the paraxial regime~\eqref{LargeMirrorLimit}, the boundary potentials decay on the scale $\mathrm{w}_{\bm j}$, such that only the vicinity of the optical axis contributes. Continued to the infinite plane, the bulk part yields to leading order
\begin{align}
     A_{\bm j}^{(0)}[\mu_{\bm j}^{\vphantom{(0)}}](\tilde {\bm s}) \simeq \frac{\ii}{2\kappa_{\bm j}}\mu_{\bm j}(\tilde{\bm s}),
     \label{AApprox}
\end{align}
with a detailed derivation shown in App.~\ref{AppMirrorSelfInteraction}. Thus, $A^{(0)}_{\bm j}$ acts as a multiplication by a constant and commutes with the projections, as used in Eq.~\eqref{RoundTripOp2}.

With both paraxial kernels at hand, Eq.~\eqref{RoundTripOp2} for $\mathbf P=\mathbf 1$ is the eigenvalue problem of the paraxial one-pass operator on infinite mirrors. Its eigenfunctions follow from the boundary potentials of the full description in the paraxial regime~\eqref{LargeMirrorLimit}. There, the boundary potentials are exponentially small near the mirror edges. The integration over the mirror in Eq.~\eqref{EqSigma} may thus be extended to $\mathbb R^{\mathscr q}$, with an exponentially small error that corresponds to the radiation escaping past the finite mirrors. Moreover, in the region contributing appreciably to the integral, $|u|,|u'|=\mathcal O(X_{\bm j}^{-1})$, the edge weights of Eq.~\eqref{EqBasisDirichlet} may be expanded locally as
\begin{align}
\frac{1}{\sqrt{1-u^2}}
=
1+\mathcal O\left(X_{\bm j}^{-2}\right).
\label{BoundaryWeightReduce}
\end{align}
The edge weights thus drop out, and the boundary potentials are no longer tied to the basis~\eqref{EqBasisDirichlet} adapted to the finite mirror, but can be represented by smooth functions on the extended mirror, such as the Gaussian beam profiles. Consequently, the correction $\Delta \mu_{\bm j}$ in Eq.~\eqref{EWProblemFull} can be neglected, and the boundary potentials reduce to the eigenfunctions $\mu^{(0)}_{\bm j}$ of the paraxial one-pass operator.

For $\mathbf P=\mathbf 1$, Eq.~\eqref{RoundTripOp2} is the self-consistency condition of the paraxial resonator with infinite mirrors~\cite{Kogelnik,Siegman}. Its solutions are the Hermite--Gaussian modes in 2D and the Laguerre--Gaussian modes in 3D. Their real wavenumbers $k_{\bm j}$ are fixed by the longitudinal index $q$ and the Gouy phase, and their boundary potentials $\mu^{(0)}_{\bm j}$ are given by the respective Gaussian beam on the mirror. Inserted into Eqs.~\eqref{ScalarModeFull2D} and~\eqref{DirichletPhi3D}, these boundary potentials yield the Hermite--Gaussian and Laguerre--Gaussian modes between the mirrors, as shown in App.~\ref{AppWaveNumberCorr1} for the wavenumbers and in App.~\ref{AppParlimitPhi} for the modes. This is the sense in which resonators with infinite mirrors are understood in the literature.

For non-negligible $1/X_{\bm j}$, where the field at the edges increases, neither simplification holds. The full bulk part $A_{\bm j}^{(\mathrm{bulk})}$ on the finite mirror then has to be kept, and together with the edge weights of the boundary potential it determines the edge correction of Sec.~\ref{BeyondCorr}.

\section{Explicit calculation and validation of leading order corrections}

\label{SecCorrections}

With the leading-order description and the projection onto the finite mirrors of Sec.~\ref{EffModel}, we now derive explicit expressions for the poles and residues of the Green's tensor~\eqref{GreensTensor} and validate them against the full description of Sec.~\ref{FullModel}. In Sec.~\ref{SecWavenumberCorr}, the poles are obtained as corrections $\Delta k_{\bm j}$ to the familiar Gaussian wavenumbers $k_{\bm j}$~\cite{Kogelnik,Siegman}, $\kappa_{\bm j}\simeq k_{\bm j}+\Delta k_{\bm j}$, cf.\ Eq.~\eqref{EqDK}, and compared with the poles of the full description and of an independent PML solver. Section~\ref{SecModeCorr} derives the scalar QNMs in the form $\phi_{\bm j}\simeq\chi_{\bm j}+\Delta\chi_{\bm j}+\Xi_{\bm j}$, cf.\ Eq.~\eqref{EqDPhi}. Their leading order $\chi_{\bm j}$ is given by the Hermite--Gaussian modes in the 2D and the Laguerre--Gaussian modes in the 3D setup, evaluated at the complex poles $\kappa_{\bm j}$. The finite-mirror correction $\Delta\chi_{\bm j}$ follows analytically from the projection onto the finite mirrors, Sec.~\ref{SecFiniteMirrorCorr}, whereas the edge correction $\Xi_{\bm j}$ is given by a semi-analytical approach, Sec.~\ref{BeyondCorr}. Together with their normalization, Sec.~\ref{SecNormalization}, these QNMs fix the residues $\mathsf{Z}_{\bm j}$, cf. Eq.~\eqref{EqResidueScalar}. In Sec.~\ref{Sec:EffModelRemainder}, we derive from the closed matrix form~\eqref{eq:GscattMatrix} an effective scattering Green's function $\bar G^{\rm scatt}_\kk$, which expresses the non-resonant remainder $\mathsf R^{\rm scatt}_\kk$ in terms of the same poles and QNMs, cf.\ Eq.~\eqref{EqEffRemainder}. Finally, Sec.~\ref{Sec:PurcellCoeff} validates the residues and the effective remainder by the Purcell coefficient for both the 2D and the 3D setup.

\subsection{Wavenumber corrections}
\label{SecWavenumberCorr}

\begin{figure}[t]
\centering
\includegraphics[width=\linewidth]{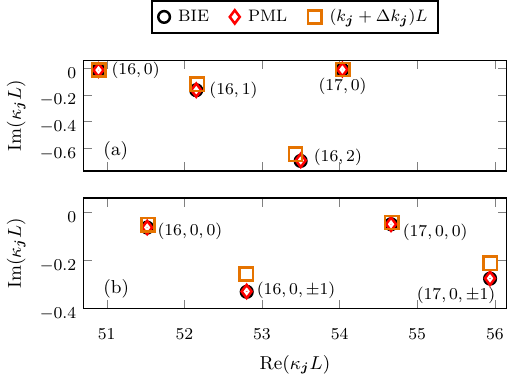}
\caption{Resonant poles of the full description (BIE) and of an independent PML solver compared with the leading-order poles $k_{\bm j}+\Delta k_{\bm j}$ of the aperture-corrected Gaussian approach, Eqs.~\eqref{EqDeltaKLog} and~\eqref{EqGammaLoss}, for the 2D (Hermite--Gaussian) setup in (a) and the 3D (Laguerre--Gaussian) setup in (b). The parameters are $\epsilon = 20^\circ$ and $g = 0.3$.}
\label{fig:clipping-corrections}
\end{figure}

For infinite mirrors, Eq.~\eqref{RoundTripOp2} yields the real wavenumbers $k_{\bm j}$ of the Gaussian modes. The finite mirrors turn them into the complex resonant poles $\kappa_{\bm j}$ of the full description, i.e. the roots of Eq.~\eqref{eq:ResEigVal}. Within the aperture-corrected Gaussian approach, we approximate these poles by
\begin{align}
    \kappa_{\bm j} \simeq k_{\bm j} + \Delta k_{\bm j},
     \label{EqDK}
\end{align}
where the pole shift $\Delta k_{\bm j}$ follows from the leading-order condition~\eqref{ZerothOrderStart}, i.e. from the projection alone. The remaining difference $\kappa_{\bm j}-k_{\bm j}-\Delta k_{\bm j}$ comprises the higher-order contributions $\Delta A_{\bm j}$, $\Delta B_{\bm j}$ and $\Delta\mu_{\bm j}$ of Eq.~\eqref{EWProblemFull}, as well as the terms neglected in the derivation below. We quantify it by comparison with the poles of the full description in Fig.~\ref{fig:clipping-corrections}.

To determine $\Delta k_{\bm j}$, we use that $A^{(0)}_{\bm j}$ is constant in $\bm s$, cf. Eq.~\eqref{AApprox}. The leading-order condition~\eqref{ZerothOrderStart} is thus equivalent to $\mathbf{P}U^{(0)}_{\bm j}\mathbf{P}[\mu^{(0)}_{\bm j}]\simeq(-1)^q\mathbf{P}[\mu^{(0)}_{\bm j}]$, with the paraxial one-pass operator~\eqref{RoundTripOp2} evaluated at the pole $\kappa_{\bm j}$. If we evaluate instead at the Gaussian wavenumbers $k_{\bm j}$, i.e. the (real) poles of the paraxial problem, the projections~\eqref{ProjectionOperators} and the eigenvalue equation~\eqref{RoundTripOp2} of $\mu_{\bm j}^{(0)}$ yield
\begin{align}
\begin{split}
    &\quad\,\,\mathbf{P}  U_{\bm j}^{(0)} \mathbf{P}\left[\mu_{\bm j}^{(0)}\right] (\tilde{\bm s})\\
    &= (-1)^q \mathbf{P}\left[\mu_{\bm j}^{(0)}\right] (\tilde{\bm s}) - \mathbf{P}  U_{\bm j}^{(0)} \mathbf{Q}\left[\mu_{\bm j}^{(0)}\right] (\tilde{\bm s}).
    \end{split}
    \label{OpExpansionU2}
\end{align}
The last term is the contribution that the part $\mathbf{Q}[\mu^{(0)}_{\bm j}]$ of the Gaussian boundary potential beyond the mirror edges would provide after one pass, and which is missing for finite mirrors. It causes the deviation of the pole from $k_{\bm j}$.
If this missing contribution is small, the pole stays close to the Gaussian wavenumber, $|\Delta k_{\bm j}|\ll k_{\bm j}$. The one-pass operator depends on the wavenumber mainly through the phase $e^{\ii\kappa_{\bm j}L}$ accumulated along the optical axis, as shown in the calculation of App.~\ref{AppWaveNumberCorr1}. Its transverse structure changes only by relative corrections of the order $|\Delta k_{\bm j}|/k_{\bm j}$, since $\mathrm{w}_{\bm j}^2\propto L/k_{\bm j}$, cf.\ Eq.~\eqref{BeamWidth2}. We therefore factor out this phase,
\begin{align}
     U_{\bm j}^{(0)} \Big|_{k_{\bm j} + \Delta k_{\bm j}}  \simeq e^{\ii \Delta k_{\bm j} L}  U_{\bm j}^{(0)}\Big|_{k_{\bm j}}.
    \label{EqPhaseFactor}
\end{align}
Note that $\Delta k_{\bm j}L$ itself need not be small compared to $k_{\bm j}L$. The real part of $\Delta k_{\bm j}L$ then shifts the resonance, and its imaginary part describes the loss per pass.
With Eqs.~\eqref{OpExpansionU2} and~\eqref{EqPhaseFactor}, the condition at the pole thus reads
\begin{align}
    e^{\ii \Delta k_{\bm j} L}\mathbf{P}  U_{\bm j}^{(0)} \mathbf{P}\left[\mu_{\bm j}^{(0)}\right] (\tilde{\bm s})
    \simeq (-1)^q \mathbf{P}\left[\mu_{\bm j}^{(0)}\right] (\tilde{\bm s}),
    \label{OpExpansionU3}
\end{align}
with $U_{\bm j}^{(0)}$ evaluated at $k_{\bm j}$.

Projecting with the boundary potential of the finite mirror arcs $\mathbf{P}[\mu^{(0)}_{\bm j}](\bm s)$ from the left  gives correction
\begin{align}
       \Delta k_{\bm j} =  \frac{\ii}{L} \log W_{\bm j},
       \label{EqDeltaKLog}
\end{align}
with the eigenvalue 
\begin{align}
    W_{\bm j}
    &= 
    (-1)^q
    \frac{
    \Big\langle \mu_{\bm j}^{(0)},\mathbf{P}U^{(0)}_{\bm j} \mathbf P \left[ \mu_{\bm j}^{(0)}\right]\Big\rangle
    }{
    \left\langle \mu_{\bm j}^{(0)},\mathbf{P}\left[\mu_{\bm j}^{(0)} \right]\right\rangle
    } ,
\label{DelK}
\end{align}
of the projected one-pass operator $\mathbf P U^{(0)}_{\bm j}\mathbf P$ at first order relative to $(-1)^q$, which reduces to unity for infinite mirrors.
Here we introduced the bilinear form $\langle f,g\rangle=\int_{\mathbb R^{\mathscr q}}\mathrm d^{\mathscr q}\tilde s\,f(\tilde{\bm s})\,g(\tilde{\bm s})$ over the extended mirror, which the projections restrict to the finite mirror.
Decomposing the projection operator defined in Eq.~\eqref{PCases} we find for the left hand side of Eq.~\eqref{OpExpansionU2},
\begin{align}
\begin{split}
    &\mathbf P U^{(0)}_{\bm j} \mathbf P \left[\mu_{\bm j}^{(0)}\right](\tilde{\bm s}')\\ = &\left(U^{(0)}_{\bm j} +\mathbf{Q}  U^{(0)}_{\bm j} \mathbf{Q} - \mathbf{Q}  U^{(0)}_{\bm j} -  U^{(0)}_{\bm j} \mathbf{Q}\right) \left[\mu_{\bm j}^{(0)}\right](\tilde{\bm s}') 
    \end{split}.
    \label{OpExpansionDUMain}
\end{align}
The term $\mathbf Q U_{\bm j}^{(0)} \mathbf Q$ describes the propagation of the Gaussian boundary potential from beyond the edge of one mirror to beyond the edge of the other, i.e. along a path entirely outside the cavity. It compensates for this contribution being subtracted twice by $\mathbf Q U_{\bm j}^{(0)}$ and $U_{\bm j}^{(0)}\mathbf Q$. Since it involves the Gaussian field only beyond the mirror edges, we neglect it at leading order.
For the lower orders, i.e. neglecting \mbox{$\left\langle \mu_{\bm j}^{(0)} , \mathbf{Q}  U^{(0)}_{\bm j} \mathbf{Q} \left[ \mu_{\bm j}^{(0)} \right] \right\rangle$}, we thus define the fraction \begin{align}
    I_{\bm j} &= 
    \frac{(-1)^q}{2}\left\langle \mu_{\bm j}^{(0)}, \left( \mathbf{Q}  U^{(0)}_{\bm j} +  U^{(0)}_{\bm j} \mathbf{Q} \right)\left[\mu_{\bm j}^{(0)}\right]\right\rangle \nonumber\\
    &=  \left\langle \mu_{\bm j}^{(0)}, \mathbf{Q} \, \left[\mu_{\bm j}^{(0)}\right]\right\rangle,
    \label{EqQIJ}
\end{align}
of the infinite-aperture boundary potential outside the mirror, where we used reciprocity of the boundary potentials and the eigenvalue equation, $U_{\bm j}^{(0)} [\mu_{\bm j}^{(0)}] = (-1)^q \mu_{\bm j}^{(0)} $, compare Eq.~\eqref{EqOnePassOpFull}. 
With the normalization $\langle\mu^{(0)}_{\bm j},\mu^{(0)}_{\bm j}\rangle=1$ of the Gaussian boundary potentials, Eq.~\eqref{DelK} yields 
\begin{align}
    W_{\bm j}
    &=\frac{1 - 2I_{\bm j}}{1 - I_{\bm j}}.
    \label{EqGammaLoss}
\end{align}

For the 2D case these fractions can be given in the closed form
\begin{subequations}
\begin{align}
    I_{qm} &= \mathrm{erfc}(X_{qm}) + \frac{e^{- X_{qm}^2}}{\sqrt{\pi}} \sum_{\nu = 1}^m \frac{H_\nu (X_{qm})H_{\nu-1} (X_{qm})}{2^{\nu-1}\nu!},
    \label{IMain2D}
\end{align}
with the Hermite polynomials $H_\nu$ and where $X_{qm}$ is given by \eqref{LargeMirrorLimit}.
In the case of the fundamental Gaussian modes the sum in Eq.~\eqref{IMain2D} vanishes and we obtain
\begin{align}
        I_{q0}&= \mathrm{erfc}(X_{q0}).
\end{align}
\label{2DCorrectionsMain}%
\end{subequations}
 For the 3D case Eq.~\eqref{EqQIJ} yields instead 
\begin{subequations}
\begin{align}
\begin{split}
    I_{qp\ell}
    =
    \frac{p!}{(p+|\ell|)!}
    &\sum_{\nu=0}^{p}
    \sum_{\nu'=0}^{p}
    \frac{(-1)^{\nu+\nu'}}{\nu!\nu'!}
    \binom{p+|\ell|}{p-\nu}
    \binom{p+|\ell|}{p-\nu'}\\
    &\times\Gamma_\mathrm{inc}(|\ell|+\nu+\nu'+1,X^2_{qp\ell}),
    \label{IMain3D}
    \end{split}
\end{align}
i.e. a finite sum over the upper incomplete Gamma function $\Gamma_\mathrm{inc}(\cdot,\cdot)$.
For the fundamental Gaussian mode, this expression reduces to the more compact form
\begin{align}
    I_{q00} &= e^{-X_{q00}^2}.
\end{align}
\label{3DCorrectionsMain}%
\end{subequations}
The detailed derivation of Eqs.~\eqref{2DCorrectionsMain} and~\eqref{3DCorrectionsMain} is presented in App.~\ref{AppWaveNumberCorrections}.

Equations~\eqref{EqDeltaKLog} and~\eqref{EqGammaLoss}, together with the closed forms~\eqref{2DCorrectionsMain} and~\eqref{3DCorrectionsMain}, determine the leading-order poles $k_{\bm j}+\Delta k_{\bm j}$. In Fig.~\ref{fig:clipping-corrections}, we validate these poles against the full description of Sec.~\ref{FullModel} and against an independent PML solver for a mirror arc of $\epsilon=20^\circ$ and stability parameter $g=0.3$. With decreasing $X_{\bm j}$, the Gaussian profile projected onto the mirror is increasingly distorted. Nevertheless, for the fundamental Gaussian modes, e.g.\ $(16,0)$ and $(17,0)$ in Fig.~\ref{fig:clipping-corrections}(a) or $(16,0,0)$ and $(17,0,0)$ in Fig.~\ref{fig:clipping-corrections}(b), the leading-order projection reproduces the numerical benchmark down to $X_{\bm j}\approx1.7$ within a few percent of the linewidth, although the Gaussian boundary potentials contain no edge asymptotics.

Non-fundamental Gaussian modes extend further along the mirrors, which increases the imaginary part of $\Delta k_{\bm j}$. This is highlighted for example by the $(16,2)$ pole in Fig.~\ref{fig:clipping-corrections}(a) or the $(16,0,\pm 1)$ and $(17,0,\pm 1)$ poles in Fig.~\ref{fig:clipping-corrections}(b), for which the leading-order poles become less reliable with decreasing $X_{\bm j}$. This deterioration cannot be attributed to a single neglected term. Owing to their larger extent in the mirror plane, these modes overlap more with the mirror edges and contain larger transverse wavevector components. Higher orders of the aperture correction thus become relevant, while at the same time the paraxial approximation becomes less controlled.

Both effects reflect the assumptions of this section. The factorization~\eqref{EqPhaseFactor} assumes that the finite mirrors mainly change the eigenvalue of $U^{(0)}_{\bm j}$, and not the Gaussian boundary potential itself. For smaller $X_{\bm j}$, however, the finite mirrors also modify the spatial structure of the boundary potentials. A consistent higher-order treatment must then include, besides $\langle \mathbf Q U_{\bm j}^{(0)} \mathbf Q\rangle$, the corrections $\Delta\mu_{\bm j}$ to the boundary potentials and $\Delta A_{\bm j}$ to the self-interaction, together with higher orders of the phase expansion. These corrections are in general of the same order as $\langle \mathbf Q U_{\bm j}^{(0)} \mathbf Q\rangle$, whereas corrections $\Delta B_{\bm j}$ mark the breakdown of the paraxial approximation. Together, these contributions make up the difference between $\kappa_{\bm j}$ and $k_{\bm j}+\Delta k_{\bm j}$.

Where \mbox{$\langle \mathbf Q U_{\bm j}^{(0)} \mathbf Q\rangle$} dominates, i.e. for strong scattering past the mirrors with small deformation of the boundary potentials and negligible edge contributions, it improves the poles. This can for example be found in our setup for poles corresponding to higher transverse indices, i.e. $p>0$. For \mbox{$\langle \mathbf Q U_{\bm j}^{(0)} \mathbf Q\rangle$}, we give analytic and semi-analytic expressions in App.~\ref{AppFiniteMirrorCorr}. For the other cases, the poles are to be determined with the full description of Sec.~\ref{FullModel}. As it includes the edge diffraction it allows a description of strongly leaking modes within numerical accuracy, and agrees with the PML solver, cf.\ Fig.~\ref{fig:clipping-corrections}.

The QNMs are more sensitive to the finite aperture than the poles, since the finite mirrors not only shift the resonance condition but also redistribute the field across the mirror surface. The deformation of the boundary potentials, a higher-order effect for the poles, therefore has to be included for the QNMs. This gives rise to the additional corrections of Sec.~\ref{SecModeCorr}, including the edge correction of Sec.~\ref{BeyondCorr}, whose impact on the Purcell factor is shown in Sec.~\ref{Sec:PurcellCoeff}.

\subsection{Mode corrections}
\label{SecModeCorr}

The boundary-integral representation of the scalar QNMs, Eqs.~\eqref{ScalarModeFull2D} and~\eqref{DirichletPhi3D}, already describes standing waves, composed of the fields $\phi_{\bm j}^{(\pm)}$ sourced by the same boundary potential $\mu_{\bm j}$ radiated from either the left $(-)$ or the right $(+)$ mirror,
\begin{align}
    \phi_{\bm j}(\bm r) =\phi_{\bm j}^{(-)} (\bm r) -(-1)^q \phi_{\bm j}^{(+)} (\bm r),
    \label{PhiSuperposition}
\end{align}
as highlighted by Fig.~\ref{FigMirrors}. On each mirror, the two contributions cancel, as required by the boundary condition~\eqref{ScalarInnerBoundary}. We keep both contributions separate, since their finite-mirror corrections differ in amplitude and phase at a given point $\bm r$. To this end, let $B_{\bm j}=B_{\bm j}^{(0)}+\Delta B_{\bm j}$ denote the kernel~\eqref{OperatorB} with its target point extended from the opposite mirror to an arbitrary point $\bm r$, and let $\mathbf{S}^{(\pm)}$ restrict its source integration to the left or the right mirror. With the boundary potential decomposed as in Eq.~\eqref{EWProblemFull}, the two contributions read
\begin{align}
    \phi_{\bm j}^{(\pm)}(\bm r) = \mathbf{S}^{(\pm)} \left( B_{\bm j}^{(0)} + \Delta B_{\bm j}\right) \mathbf P\left[\mu_{\bm j}^{(0)} +\Delta \mu_{\bm j}^{\vphantom{(0)}} \right](\bm r),
    \label{PhiPMDecomp}
\end{align}
which so far involves no approximation.

For the QNM corrections we proceed as for the poles. We keep the paraxial propagator, \mbox{$\Delta B_{\bm j}=0$}, and start from the Gaussian boundary potential $\mu_{\bm j}^{(0)}$, which follows with the leading-order self-interaction~\eqref{AApprox}. Its projection onto the finite mirrors, $\mathbf P[\mu_{\bm j}^{(0)}]=\mu_{\bm j}^{(0)}-\mathbf Q[\mu_{\bm j}^{(0)}]$, yields the finite-mirror correction of the QNMs, the counterpart of the pole shift $\Delta k_{\bm j}$. The correction $\Delta\mu_{\bm j}$ of the boundary potential requires the self-interaction beyond its leading order, in particular the full bulk part on the finite mirror, cf. App.~\ref{AppInfMirroApproxForA}, and yields the edge correction derived in Sec.~\ref{BeyondCorr}. With \mbox{$\Delta B_{\bm j}=0$}, Eq.~\eqref{PhiPMDecomp} becomes
\begin{align}
     \phi_{\bm j}^{(\pm)}(\bm r) \simeq &\,\mathbf{S}^{(\pm)}B_{\bm j}^{(0)} \left[\mu_{\bm j}^{(0)}  \right](\bm r) - \mathbf{S}^{(\pm)}B_{\bm j}^{(0)} \mathbf Q\left[\mu_{\bm j}^{(0)}  \right](\bm r)\nonumber\\
     &+ \mathbf{S}^{(\pm)}B_{\bm j}^{(0)} \mathbf P\left[\Delta \mu_{\bm j}^{\vphantom{(0)}} \right](\bm r).
     \label{ScalarModeDecomp3Parts}
\end{align}
For the leading order, we define the Gaussian scalar modes
\begin{subequations}
\begin{align}
     \chi_{\bm j}^{(\pm)}  (\bm r) = \textbf{S}^{(\pm)}B_{\bm j}^{(0)} \left[\mu_{\bm j}^{(0)}  \right](\bm r),
     \label{ChiMainText}
\end{align}
which reduce to the known Hermite--Gaussian and Laguerre--Gaussian scalar mode functions, as shown in App.~\ref{AppParlimitPhi}. 
On top of that, we define the finite-mirror corrections 
\begin{align}
    \Delta \chi_{\bm j}^{(\pm)} (\bm r) = - \textbf{S}^{(\pm)}B_{\bm j}^{(0)} \mathbf Q\left[\mu_{\bm j}^{(0)}  \right](\bm r),
    \label{DeltaChiMainText}
\end{align}
and, finally, the edge corrections under paraxial propagation,
\begin{align}
    \Xi_{\bm j}^{(\pm)}  (\bm r) = \textbf{S}^{(\pm)}B_{\bm j}^{(0)} \mathbf P\left[\Delta \mu_{\bm j}^{\vphantom{(0)}} \right](\bm r).
    \label{ModeFuncXi}
\end{align}
\label{ModeFuncCorrections}%
\end{subequations}
Under Eqs.~\eqref{ModeFuncCorrections} the scalar QNMs of Eq.~\eqref{ScalarModeDecomp3Parts} splits in the Gaussian solution and two corrections
\begin{align}
    \phi_{\bm j}^{(\pm)} (\bm r) \simeq \chi_{\bm j}^{(\pm)}  (\bm r) + \Delta  \chi_{\bm j}^{(\pm)}  (\bm r) + \Xi_{\bm j}^{(\pm)}  (\bm r), 
    \label{EqDPhi}
\end{align}
including edge effects and thereby corrections to the mirror-self interaction in paraxial approximation of Eq.~\eqref{AApprox}.

Since these expressions approximate the scalar QNMs of the full description, Eqs.~\eqref{ScalarModeFull2D} and~\eqref{DirichletPhi3D}, the wavenumbers $k_{\bm j}$ in $\chi_{\bm j}(\bm r)$ and $\Delta\chi_{\bm j}(\bm r)$, which correspond to real poles for infinite mirrors, have to be replaced by the complex resonant poles $\kappa_{\bm j}$ of the Green's tensor~\eqref{GreensTensor}. Only the beam width~\eqref{BeamWidth2} remains defined with $\Re(\kappa_{\bm j})$. With $\Im\kappa_{\bm j}<0$, we obtain the characteristic growth of the scalar QNM away from the resonator, cf.\ Sec.~\ref{Sub:GreenAndRes}. Within the cavity region, where we evaluate them, this growth is of the order of $|\Im\kappa_{\bm j}|L$ and thus small.

In the following we derive the finite mirror corrections $\Delta \chi_{\bm j}^{(\pm)} (\bm r)$ which is the first correction to the leading order Gaussian mode $\chi_{\bm j}^{(\pm)} (\bm r)$. 

\subsubsection{Finite mirror corrections}
\label{SecFiniteMirrorCorr}

Especially for fundamental Gaussian beams, i.e. for \mbox{$\bm j = (q,0)$} in the 2D case and for \mbox{$\bm j = (q,0,0)$} in the 3D case, the finite mirror corrections
\begin{align}
    \Delta \chi_{\bm j}^{(\pm)} (\bm r) = \Upsilon_{\bm j}^{(\pm)}(\bm r) \chi_{\bm j}^{(\pm)}(\bm r) ,
\end{align}
of Eq.~\eqref{DeltaChiMainText} are given by the leading order (infinite-mirror) paraxial solution multiplied with the position-dependent amplitude $\Upsilon_{\bm j}^{(\pm)}(\bm r)$. 
By means of the distance $d_\pm(x) = L/2 \mp x$ of the observation point from the mirror $\partial\Omega_\pm$ along the optical axis and the functions 
\begin{align}
    \mathcal{V}_{\bm j}^{(\pm)}(x) &= \frac{1}{2} \left[1 - \ii \kappa_{\bm j}\mathrm{w}_{\bm j}^2 \left(\frac{1}{d_\pm(x)} - \frac{1}{R} \right) \right],\nonumber\\
    \mathcal{W}_{\bm j}^{(\pm)}(r_\perp,x) &= \frac{\kappa_{\bm j} \mathrm{w}_{\bm j} r_\perp}{d_\pm(x)},
    \label{VWHelperEqs}
\end{align}
we find for the 2D case, i.e. for \mbox{$\chi_{\bm j}^{(\pm)}(\bm r) = \chi_{q0}^{(\pm)}(\bm r)$}, the amplitude
\begin{align}
\begin{split}
    \Upsilon_{q0}^{(\pm)}(\bm r) = &-\frac{1}{2}\left[ \mathrm{erfc} \left(  \frac{R \epsilon\sqrt{\mathcal{V}^{(\pm)}_{q0} (x)}}{2 \mathrm{w}_{\bm j}} - \ii \frac{\mathcal{W}_{q0}^{(\pm)}(r_\perp,x)}{2 \sqrt{\mathcal{V}_{q0}^{(\pm)}(x)}}\right)\right.\\ &+ \left.\mathrm{erfc} \left( \frac{R \epsilon \sqrt{\mathcal{V}^{(\pm)}_{q0} (x)}}{2 \mathrm{w}_{\bm j}} + \ii \frac{\mathcal{W}^{(\pm)}_{q0}(r_\perp,x)}{2 \sqrt{\mathcal{V}_{q0}^{(\pm)}(x)}}\right)  \right],
    \end{split}
        \label{VW2}
\end{align}
with $r_\perp = |y|$. Furthermore, 
the fundamental Laguerre-Gaussian scalar modes in the 3D setting, i.e. for \mbox{$\chi_{\bm j}^{(\pm)}(\bm r)=\chi_{q00}^{(\pm)}(\bm r)$}, with the optical axis aligned along $z$, yield
\begin{subequations}
\begin{align}
    \begin{split}
    \Upsilon_{q00}^{(\pm)} (\bm r) = &- 2 \mathcal{V}^{(\pm)}_{q00}(z)  \exp\left(\frac{\left[\mathcal{W}_{q00}^{(\pm)}(r_\perp,z)\right]^2}{4 \mathcal{V}^{(\pm)}_{q00}(z) } \right)\\ 
    &\times   \int_{X_{q00}}^\infty \ddd
    \eta \,\eta \, \exp \left( -\mathcal{V}^{(\pm)}_{q00}(z) \eta^2\right)\\ 
    &\quad \quad\quad\quad\,\,\,\times J_0 \left(\mathcal{W}_{q00}^{(\pm)}(r_\perp,z) \eta \right),
    \end{split}
    \label{IntegralLaguerreGaussCorr}
\end{align}
with $r_\perp = \sqrt{x^2+y^2}$ and the Bessel function $J_0$ of the first kind.
Near the optical axis, the numerical integral in Eq.~\eqref{IntegralLaguerreGaussCorr} can be expanded reducing the correction to
\begin{align}
\begin{split}
    \Upsilon_{q00}^{(\pm)}(\bm r) \simeq &- \exp \left( -\mathcal{V}^{(\pm)}_{q00}(z) X_{q00}^2\right)
    \\
    &\times \left(1 - \frac{X_{q00}^2}{4} \left[\mathcal{W}_{q00}^{(\pm)}(r_\perp,z)\right]^2\right),
    \end{split}
    \label{ExprQ00}
\end{align}
\label{VW3}%
\end{subequations}
with the next term in the expansion being of the order \mbox{$ \mathcal{O}[(\kappa_{\bm j} R \epsilon r_\perp/(2 d_\pm(z)))^4]$}.
Consistent with the theory, in the limit of infinite mirrors, both corrections of Eqs.~\eqref{VW2} and~\eqref{VW3}, reduce to zero, whereas in the limit of $\epsilon \rightarrow 0$ they yield the leading order contribution $- \chi_{\bm j}(\bm r)$ with negative prefactor. This is consistent with the definition of the corrections as these account for the radiation lost due to finite mirrors.
For non-fundamental Gaussian modes analytic expressions for $\Upsilon_{\bm j}^{(\pm)} (\bm r)$ are only found in the 2D case. 
These expressions are given in terms of moments of a generator and are presented in App.~\ref{AppCorrParaxialScalarComp}, along with the derivations of the corrections $\Upsilon_{\bm j}^{(\pm)}$ discussed in this section

The finite mirror corrections in general assume translation invariant mirrors and thus cannot resemble edge effects. Nevertheless, these effects can become relevant under some circumstances -- depending on radiation coupling to the modes and the extent of edges, as discussed among several examples in Sec.~\ref{Sec:PurcellCoeff} -- and thus require closer investigation presented in the following.

\subsubsection{Beyond the finite mirror correction}
\label{BeyondCorr}

To find the correction of the boundary potential $\Delta \mu_{\bm j}$ and thus the additional corrections $\Xi_{\bm j}^{(\pm)}(\bm r)$, several points have to be considered, which are obscured by just projecting the paraxial kernels $A_{\bm j}^{(0)}$ and $B_{\bm j}^{(0)}$ and the boundary potential $\mu_{\bm j}^{(0)}$ onto finite mirrors.

Most critical among these points is that finite mirrors violate translation invariance and introduce edge effects, which are omitted by the assumptions of Eqs.~\eqref{AApprox} and~\eqref{BoundaryWeightReduce}, where the mirror-self-interaction is approximated to first order and the edge weight is approximated to unity.
We therefore proceed in three steps. 
First, we use the full bulk part $A_{\bm j}^{(\mathrm{bulk})}$ of $A_{\bm j}$ instead of its paraxial expansion, since higher orders of this expansion are not uniquely defined on a finite mirror, and only neglect mirror curvature in the mirror-self interaction, cf. App.~\ref{AppInfMirroApproxForA}.
Second, we expand the correction of the boundary potential in the weighted Chebyshev basis of Sec.~\ref{FullModel}, which contains the edge asymptotics, since edge singularities impede a perturbation series in $\mathrm{w}_{\bm j}/(R\epsilon)$.
Third, we determine its coefficients from the resonance condition with $A_{\bm j}^{(\mathrm{bulk})}$ and $B_{\bm j}^{(0)}$, projected onto the finite mirrors to obtain $\Xi_{\bm j}^{(\pm)}(\bm r)$ by propagating this correction with $B_{\bm j}^{(0)}$. 
We present the construction explicitly for three-dimensional Dirichlet mirrors and fundamental Gaussian modes with odd $q$, since the 3D setup is more sensitive to edge effects, cf.\ Sec.~\ref{Sec:PurcellCoeff}.
An equivalent derivation holds for the 2D setup, with the optical axis along $x$ instead of $z$, a constant Jacobian on the symmetric interval $u\in[-1,1]$, and the Green's function~\eqref{Green2D}.
It applies likewise to modes with even $q$, with the respective parity condition.
While these choices lead to different explicit forms of $\Xi_{\bm j}(\bm r)$, they do not introduce additional conceptual steps and are therefore not treated separately.

Away from the mirrors, the corrections act predominantly through the boundary potentials in Eqs.~\eqref{ScalarModeFull2D} and~\eqref{DirichletPhi3D}, such that we account for them by the correction $\mathbf P[\Delta \mu_{\bm j}]$  of the boundary potential on the physical mirrors, cf.\ Eq.~\eqref{ModeFuncXi}. In the following, $\Delta\mu_{\bm j}$ denotes this correction on the physical mirrors.
Since the boundary potential $\mu_{\bm j}(\bm s)$ is defined up to a complex amplitude, the decomposition in Eq.~\eqref{ModeFuncXi} is not unique. 
To remove this ambiguity, we require
\begin{align}
    \int_{\partial \Omega_+} \!\!\ddd^\mathscr{q} s \, \Delta\mu_{\bm j} (\bm s) \, \mu^{(0)}_{\bm j}(\bm s) = 0.
    \label{OrthogXiChi}
\end{align}
Thus, $\Delta\mu_{\bm j} (\bm s)$ solely corrects the mode shape. It contains the effects orthogonal to the Gaussian boundary potential $\mu^{(0)}_{\bm j}(\bm s)$, which cannot be described by projecting the respective Hermite--Gaussian or Laguerre--Gaussian mode onto the finite mirrors and thus are not contained in $\chi_{\bm j}(\bm r) + \Delta \chi_{\bm j}(\bm r)$.
Note that in contrast to the scalar mode corrections $\Delta \chi_{\bm j}^{(\pm)}(\bm r)$ and $\Xi_{\bm j}^{(\pm)}(\bm r)$, the boundary potentials $\mu^{(0)}_{\bm j}(\bm s)$ and $\Delta\mu_{\bm j}(\bm s)$ are only evaluated on the coordinate $\bm s$, and thus do not depend on the index $(\pm)$, as both mirrors are mirror symmetric with respect to the optical axis.

For the expansion of $\Delta\mu_{\bm j}(\bm s)$, we use the weighted Chebyshev basis of Eq.~\eqref{EqBasisDirichlet} and its fast convergence when edges are present. For the setup at hand, especially for fundamental Gaussian modes, the boundary potentials of Eqs.~\eqref{BonudaryPot} converge rapidly already with the first three Chebyshev polynomials, while the remaining polynomials yield only negligible corrections. Owing to the transverse symmetry $u\to-u$ of the mirrors, the boundary potentials of transversally even modes, such as the fundamental Gaussian modes, contain only even Chebyshev polynomials, and those of transversally odd modes only odd ones.

For fundamental Gaussian beams with polar symmetry, the boundary potential becomes a single-parameter function depending only on the mirror parametrization $u$. Thus, we choose by means of Eq.~\eqref{BonudaryPot} the Ansatz~\footnote{The truncation to three Chebyshev polynomials is no restriction of the method. Including further basis functions, the correction converges to the solution of Eq.~\eqref{a1a2Cond}, which differs from the full description only by the neglected curvature part $A_{\bm j}^{(\mathrm{curv})}$ of the self-interaction and the paraxial corrections $\Delta B_{\bm j}$. For the setups considered here, three polynomials suffice, cf.\ Sec.~\ref{Sec:PurcellCoeff}.}
\begin{align}
    \Delta\mu_{\bm j}(u) = \frac{\Delta b_{\bm j,0}T_0(u)+ \Delta b_{\bm j,2}T_{2}(u)+ \Delta b_{\bm j,4}T_{4}(u)}{\sqrt{1 - u^2}},
    \label{3ChebExpXiEq1}
\end{align}
with the coefficients $\Delta b_{\bm j,l}$ of the Chebyshev polynomials $T_l$, cf.\ Eq.~\eqref{EqBasisDirichlet}.
By means of Eq.~\eqref{OrthogXiChi} we can eliminate the coefficient $\Delta b_{\bm j,0}$, such that the correction $\Delta\mu_{\bm j}$ reduces to
\begin{align}
    \Delta\mu_{\bm j}(u) = \Delta b_{\bm j,2}\,\psi_{\bm j,2}(u) + \Delta b_{\bm j,4}\,\psi_{\bm j,4}(u),
    \label{3ChebExpXi}
\end{align}
with the weighted Chebyshev polynomials orthogonalized to the Gaussian boundary potential,
\begin{subequations}
\begin{align}
\psi_{\bm j,l}(u) &= \frac{T_l(u) - h_{\bm j,l}}{\sqrt{1 - u^2}}, \quad l\in\{2,4\},
\label{FuncPsi}
\end{align}
and the overlap of the Chebyshev basis element $T_l$ with the Gaussian boundary potential of the polar symmetric fundamental modes, relative to that of $T_0$,
\begin{align}
    h_{\bm j,l} &\simeq \frac{\int_{0}^1 \ddd u \, u\,T_l(u)\,\mu^{(0)}_{\bm j}(u)/\sqrt{1 - u^2}}{\int_{0}^1 \ddd u \, u\,\mu^{(0)}_{\bm j}(u)/\sqrt{1 - u^2}}.
    \label{CoeffR}
\end{align}
\label{FuncPsiCoeffR}%
\end{subequations}
Note that in the integrals of $h_{\bm j,l}$ the transverse radius $R\sin(\epsilon u/2)$ in the Jacobian \mbox{$aR\sin(\epsilon u/2)$} of the mirror surface is approximated with \mbox{$R\sin(\epsilon u/2) \simeq R\epsilon u/2 = au$}, valid for small angular extensions $\epsilon$ of the mirrors~\footnote{If this assumption is not valid, the mirrors are in general large enough that the correction $\Xi^{(\pm)}_{\bm j}$ is not required.}.
In this case Eq.~\eqref{CoeffR} can be calculated analytically yielding
\begin{align}
    h_{\bm j,2}
    &\simeq
    1
    +
    \frac{2}{X_{\bm j}^2}
    -
    \frac{
        2\sqrt{2}\,
        \exp\left(X_{\bm j}^2/2\right)
    }{
        \sqrt{\pi}\,
        X_{\bm j}\,
        \operatorname{erfi}\left(
            X_{\bm j}/\sqrt{2}
        \right)
    },
    \\
    h_{\bm j,4}
    &\simeq
    1
    +
    \frac{8}{X_{\bm j}^2}
    +
    \frac{24}{X_{\bm j}^4}
    -
    \frac{
        24\sqrt{2}\,
        \exp\left(X_{\bm j}^2/2\right)
    }{
        \sqrt{\pi}\,
        X_{\bm j}^3\,
        \operatorname{erfi}\left(
            X_{\bm j}/\sqrt{2}
        \right)
    } .
\end{align}

The correction to the boundary potential is then obtained
from Eqs.~\eqref{OperatorsAB} which yields under the given assumptions for the kernels the condition
\begin{align}
\begin{split}
    \int_{\partial \Omega_+} \!\!\ddd^\mathscr{q} s\, &\psi_{\bm j,l} \left[A_{\bm j}^{(\mathrm{bulk})} (\bm s) - (-1)^q B^{(0)}_{\bm j} (\bm s)\right]\\
    &\left[\mu^{(0)}_{\bm j} (\bm s)+  \Delta\mu_{\bm j} (\bm s)\right] = 0,
\end{split}
\label{a1a2Cond}
\end{align}
with $\Xi_{\bm j}^{(\pm)}(\bm r)$ obtained by Eq.~\eqref{EqDPhi} if the correction $\Delta\mu_{\bm j}(\bm s)$ to the boundary potential is known.
In paraxial approximation of the propagator $B_{\bm j}$, the integral of Eq.~\eqref{ModeFuncXi} can then be given by the semi-analytical expression
\begin{widetext}
\begin{align}
\begin{split}
    \Xi_{\bm j}^{(\pm)}
    \left(
        r_\perp,z
    \right)
    =&-
    \frac{
        \kappa_{\bm j}a^2
    }{
        \ii d_\pm(z)
    }
    \exp\left[
        \ii\kappa_{\bm j}d_\pm(z)
        +
        \frac{
            \ii\kappa_{\bm j}r_\perp^2
        }{
            2d_\pm(z)
        }
    \right]
    \Big\{
        \Delta b_{\bm j,2}
        \left[
            2M_{\bm j,1}^{(\pm)}(r_\perp,z)
            -
            (1+h_{\bm j,2})
            M_{\bm j,0}^{(\pm)}(r_\perp,z)
        \right]\\
    &\qquad+
        \Delta b_{\bm j,4}
        \left[
            8M_{\bm j,2}^{(\pm)}(r_\perp,z)
            -
            8M_{\bm j,1}^{(\pm)}(r_\perp,z)
            +
            (1-h_{\bm j,4})
            M_{\bm j,0}^{(\pm)}(r_\perp,z)
        \right]
    \Big\},
    \end{split}
    \label{CorrXi}
\end{align}
with the moments
\begin{align}
\begin{split}
    M_{\bm j,l}^{(\pm)}(r_\perp,z)
    =
    &\int_0^1 \!\ddd u\,
    \frac{
        u^{2l+1}
    }{
        \sqrt{1-u^2}
    }
    \exp\left\{
        X_{\bm j}^2\left[\tfrac12-\mathcal V_{\bm j}^{(\pm)}(z)\right]u^2
    \right\} J_0\left[
        X_{\bm j}\,\mathcal W_{\bm j}^{(\pm)}(r_\perp,z)\,u
    \right],
    \end{split}
    \label{MomentsXi}
\end{align}
which contain the functions $\mathcal V^{(\pm)}_{\bm j}$ and $\mathcal W^{(\pm)}_{\bm j}$ of Eq.~\eqref{VWHelperEqs}, here scaled with the mirror size instead of the beam width.
When on the optical axis, i.e. when $r_\perp = 0$, we can simplify Eq.~\eqref{MomentsXi} for $l = 0$ to the analytic expression
\begin{align}
    M_{\bm j,0}^{(\pm)}(0,z)
    &=
    \frac{\sqrt{\pi}  \exp \left\{X_{\bm j}^2\left[\tfrac12-\mathcal V_{\bm j}^{(\pm)}(z)\right]\right\}}{
        2X_{\bm j}\sqrt{\tfrac12-\mathcal V_{\bm j}^{(\pm)}(z)}
    }
    \operatorname{erf}
    \left(
        X_{\bm j}\sqrt{\tfrac12-\mathcal V_{\bm j}^{(\pm)}(z)}
    \right),
\end{align}
with the $M_{\bm j,1}^{(\pm)}$ and $M_{\bm j,2}^{(\pm)}$ determined via the recurrence relation
\begin{align}
    M_{\bm j,l+1}^{(\pm)} = - \left[X_{\bm j}^2\,\partial_z \mathcal V_{\bm j}^{(\pm)}(z)  \right]^{-1} \partial_z M_{\bm j,l}^{(\pm)} .
\end{align}
Consequently, on the optical axis Eq.~\eqref{CorrXi} reduces to the expression
\begin{align}
\begin{split}
    \Xi_{\bm j}^{(\pm)}
    \left(0,z
    \right)
    &=-
    \frac{
        \kappa_{\bm j}a^2
    }{
        \ii d_\pm(z)
    }
    e^{\ii\kappa_{\bm j}d_\pm(z)}
    \left\{
        \Delta b_{\bm j,2}
        \left[(1 - h_{\bm j,2})M_{\bm j,0}^{(\pm)}(0,z) +\frac{1 - M_{\bm j,0}^{(\pm)}(0,z)}{ X_{\bm j}^2\left[\frac{1}2-\mathcal V_{\bm j}^{(\pm)}(z)\right]}\right]
        \right.\\
           &\hspace{4cm}\left.
        +\Delta b_{\bm j,4}\left[
            (1+h_{\bm j,4})M_{\bm j,0}^{(\pm)}(0,z) - \frac{6 + \left\{ 4X_{\bm j}^2\left[\frac{1}2-\mathcal V_{\bm j}^{(\pm)}(z)\right] - 6\right\}M_{\bm j,0}^{(\pm)}(0,z)}{X_{\bm j}^4\left[\frac{1}2-\mathcal V_{\bm j}^{(\pm)}(z)\right]^2}
        \right]\right\}.
        \end{split}
\end{align}
\end{widetext}
The remaining two coefficients $\Delta b_{\bm j,2}$ and $\Delta b_{\bm j,4}$ are then determined via Eq.~\eqref{a1a2Cond}. This yields semi-analytical expressions presented along the derivation of Eq.~\eqref{CorrXi} in App.~\ref{AppBeyondClipping}.

Two alternatives to this procedure suggest themselves. First, one could add higher orders of the gradient expansion of the self-interaction, derived in App.~\ref{AppInfMirroApproxForA}, to the paraxial zeroth order $A_{\bm j}^{(0)}$. This expansion, however, is an expansion in small transverse momentum and is not uniform for the finite open-mirror density, whose edge singularity generates high transverse momenta. Differential terms involving powers of the tangential Laplacian therefore require a choice of operator domain and edge realization on the finite mirror, which is not provided by this expansion. Thus, the higher-order differential approximation is not uniquely defined until this additional prescription is specified~\cite{Calderon}. Keeping instead the full operator structure of the bulk part $A_{\bm j}^{(\mathrm{bulk})}$ in Eq.~\eqref{ABulkACurv}, the Gaussian boundary potential $\mu^{(0)}_{\bm j}$, an eigenfunction of the paraxial one-pass operator for infinite mirrors, no longer solves the resonance condition on the finite mirror, which makes the additional correction $\Delta \mu_{\bm j}(\bm s)$ of the boundary potential inevitable.\\

Second, one could calculate $\Delta\mu_{\bm j}$ via a perturbation series in small $\mathrm{w}_{\bm j}/(R \epsilon)$. Edge singularities, however, make such a series in general challenging~\cite{Calderon}. For setups where the edge region and the core region, i.e. the region where the boundary potential is concentrated on the mirror, are separated by a sufficient distance, core and edge contributions can be expanded separately~\cite{Nagel}. These expansions cease to be uniformly valid, however, when the core region approaches the edge region~\cite{Horwitz}, which in our setup occurs for $X_{\bm j}=\mathcal O(1)$, where the Gaussian core is no longer sufficiently separated from the mirror edge. We therefore expand $\Delta\mu_{\bm j}$ in the weighted Chebyshev basis, which contains the edge asymptotics by construction and remains valid in this regime.

Before demonstrating the reliability of these corrections in Sec.~\ref{Sec:PurcellCoeff}, a few remarks on the normalization of the scalar QNMs have to be made.

\subsubsection{Normalization of the scalar QNMs}
\label{SecNormalization}

The residues of the Green's tensor~\eqref{GreensTensor} require normalized QNMs. In the full description, the normalization fixes the global amplitude of the coefficient vectors $\bm b_{\bm j}$ by Eq.~\eqref{YNorms}, i.e. by the derivative of $Y_\kk$ at the pole.
The aperture-corrected Gaussian approach contains no coefficient vectors. We therefore evaluate the same condition with its boundary potentials, i.e.\ we divide the scalar QNMs of Eq.~\eqref{EqDPhi} by the normalization $D_{\bm j}^{1/2}$, with 
\begin{align}
    D_{\bm j}=2\Big\langle\mu_{\bm j},\partial_\kk\big(A_\kk-(-1)^qB_\kk\big)\big[\mu_{\bm j}\big]\Big\rangle\Big|_{\kk=\kappa_{\bm j}}.
    \label{EqDNormMain}
\end{align}
This constant is
the counterpart of Eq.~\eqref{YNorms} for the resonance condition~\eqref{eq:ResEigVal}, where the factor of two accounts for the contributions of both mirrors. For the finite-mirror correction, the projected Gaussian boundary potential $\mathbf P[\mu^{(0)}_{\bm j}]$ in place of $\mu_{\bm j}$ yields the normalization $D^{(\Delta\chi)}_{\bm j}$. The edge correction adds the contribution of $\Delta\mu_{\bm j}$ to it.
Both normalizations reduce in the limit of infinite mirrors to $D_{\bm j}\simeq L/\kappa_{\bm j}$, consistent with the literature~\cite{Doost,LalaneDivQNM}. Their derivation, including the semi-analytic expressions for the edge correction, is given in App.~\ref{AppNormalization}.

\subsection{Effective description of the non-resonant remainder}
\label{Sec:EffModelRemainder}

    In the following we derive an effective description for the scattering part of the remainder, cf.\ Eq.~\eqref{eq:remainder_split}. Its starting point is the closed matrix form~\eqref{eq:GscattMatrix},
    \begin{equation}
         G^{\rm scatt}_\kk(\bm r,\bm r') = -\,\bm g_\kk^T(\bm r)\,Y_\kk^{-1}\,\bm g_\kk(\bm r'),
         \label{FullModelGreenScalarScatt}
    \end{equation}
    in which $Y_\kk^{-1}$ contains all reflections between the mirrors. Expanding $Y_\kk^{-1}$ in the number of reflections, i.e., in powers of the one-pass operator, and decomposing the latter into its eigenvectors yields a geometric series for each transverse index and parity class of the boundary potentials. This is the multiple-beam summation for Fabry--P\'erot resonators~\cite{Siegman,Ismail2016}, applied separately to each eigenmode of the one-pass operator~\cite{FoxLi}. Two approximations then lead to the form used below. First, the eigenvalues of the one-pass operator depend on the wavenumber mainly through the axial phase, cf.\ Eq.~\eqref{EqPhaseFactor}, such that each pass multiplies the contribution of the boundary potential $\mu_{\bm j}$ by $e^{\ii(\kk-\kappa_{\bm j})L}$. Second, the coupling of source and observation point to the mirrors is evaluated at the pole. This is exact at the cavity center, where both propagation paths have the length $L/2$. Off center, it introduces a relative error of order $|\kk-\mathrm{Re}\,\kappa_{\bm j}|\,|z|$. 

    Under these approximations, we model $G_{\kk}^{\rm scatt}$, the scalar counterpart to the scattering Green's tensor~\eqref{GreensTensorScatt}, cf.\ Eq.~\eqref{eq:ScalarScatt}, by an effective scalar scattering Green's function $\bar G_{\kk}^{\rm scatt}$. Summing over the number $n\geq1$ of reflections after which the source field reaches the observation point yields
    \begin{align}
        \bar G_{\kk}^{\rm scatt}(\bm r, \bm r') = \ii L\sum_{n\geq1,\,\bm j}\mathscr Z_{\bm j}(\bm r, \bm r')\, e^{\ii n (\mathrm{k} - \kappa_{\bm j})L},
        \label{EqEffRemainderReflection1}
    \end{align}
    with the position-dependent amplitude $\mathscr Z_{\bm j}(\bm r, \bm r')$ of the pole $\kappa_{\bm j}$, where the modulus $e^{\mathrm{Im}\,\kappa_{\bm j}L}<1$ of each factor describes the loss per pass.
    A detailed discussion and derivation of Eq.~\eqref{EqEffRemainderReflection1}, based on the full description, cf. Eq.~\eqref{FullModelGreenScalarScatt} can be found in App.~\ref{AppRemainderExactReformulation}.
    
    By means of the geometric series and the cotangent identity
    \begin{align}
        \ii \cot\left( \frac{\mathrm{k} - \kappa_{\bm j}}{2}L\right) - 1 = 2 \frac{e^{\ii  (\mathrm{k} - \kappa_{\bm j})L}}{1 - e^{\ii  (\mathrm{k} - \kappa_{\bm j})L}},
    \end{align}
    Eq.~\eqref{EqEffRemainderReflection1} reduces to
    \begin{align}
        \bar G_{\kk}^{\rm scatt}(\bm r, \bm r') = \frac{\ii L}{2}\sum_{\bm j}\mathscr Z_{\bm j}(\bm r, \bm r') \left[ \ii \cot\left( \frac{\mathrm{k} - \kappa_{\bm j}}{2}L\right) - 1 \right].
        \label{EqEffRemainderReflection2}
    \end{align}

    To express the amplitude $\mathscr Z_{\bm j}$ in terms of the scalar QNMs, consider the Mittag-Leffler expansion of the cotangent~\cite{Ismail2016,Abramowitz}
    \begin{align}
        \cot(\beta) =  \sum_{n = -\infty}^\infty \frac{1}{\beta - n \pi }.
    \end{align}
    Under symmetric summation only, this yields for Eq.~\eqref{EqEffRemainderReflection2},
    \begin{align}
        \label{EqEffRemainderReflection3}
        \bar G_{\kk}^{\rm scatt}(\bm r, \bm r')= &-\sum_{\bm j}\left[\vphantom{\frac{k}{L}}\frac{\ii L}{2}\mathscr Z_{\bm j}(\bm r, \bm r')\right.\\
        &\left.-\mathscr Z_{\bm j}(\bm r, \bm r')\sum_{n = -\infty}^\infty \frac{1}{\kappa_{\bm j} - \mathrm{k} + 2 \pi n/L}\right].\nonumber
    \end{align}
    Here, the sum over $\bm j$ runs over all transverse indices and both parities of $q$, each represented by the pole $\kappa_{\bm j}$ closest to $\kk$, and the sum over $n$ contains all longitudinal orders of each parity class, separated by $2\pi/L$.

    Near a resonance $\kappa_{\bm j}$ we find
    \begin{align}
        \lim_{\mathrm{k}\rightarrow\kappa_{\bm j}} (\kappa_{\bm j}-\mathrm{k})\,\bar G_{\kk}^{\rm scatt}(\bm r, \bm r') =  \mathscr Z_{\bm j}(\bm r, \bm r').
        \label{EqLimGreenBar}
    \end{align}

    Since the free-space part is an entire function of $\kk$, the residue of the scattering part of the full Green's tensor $G_{\kk}^{\rm scatt}$ coincides with the residue $\bm e_{\rm p}\cdot\mathsf Z_{\bm j}\cdot\bm e_{\rm p}$ of Eq.~\eqref{eq:residue}, i.e.
    \begin{align}
        \lim_{\mathrm{k}\rightarrow\kappa_{\bm j}} (\kappa_{\bm j}-\mathrm{k})\,G_{\kk}^{\rm scatt}(\bm r, \bm r') = \phi_{\bm j}(\bm r)\phi_{\bm j}(\bm r').
        \label{EqLimGreenNoBar}
    \end{align}
    Under the given approximations where $G_{\kk}^{\rm scatt}(\bm r, \bm r') \simeq \bar G_{\kk}^{\rm scatt}(\bm r, \bm r')$, we find by equating Eqs.~\eqref{EqLimGreenBar} and~\eqref{EqLimGreenNoBar} that the amplitude reduces to the residue,
    \begin{align}
        \mathscr Z_{\bm j}(\bm r,\bm r') \simeq \phi_{\bm j}(\bm r)\,\phi_{\bm j}(\bm r'),
    \end{align}
    which is the scalar formulation of Eq.~\eqref{eq:residue_qnm}.
    Subtracting the pole term of the resonant pole $\kappa_{\bm j_0}$, i.e.\ the pole term of Eq.~\eqref{GreensTensor}, cf.\ Eqs.~\eqref{GreensTensor} and~\eqref{eq:remainder_split}, the scattering part of the non-resonant remainder yields in terms of the scalar QNMs
    \begin{align}
    \begin{split}
       \mathsf{R}_\mathrm{k}^{\rm scatt} (\bm r, \bm r')
       \simeq &-\sum_{\bm j} \left[ \vphantom{\sum'}\ii \frac{L}{2} \phi_{\bm j}(\bm r)\,\phi_{\bm j}(\bm r')\right. \\
       &\quad\quad\left.- {\sum_n}' \frac{\phi_{\bm j}(\bm r)\,\phi_{\bm j}(\bm r')}{\kappa_{\bm j} - \mathrm{k} + 2 \pi n/L} \right] \bm e_{\rm p} \otimes \bm e_{\rm p},
       \end{split}
        \label{EqEffRemainder}
    \end{align}
    where the prime excludes the term $n=0$ for $\bm j=\bm j_0$ only, i.e.\ the subtracted pole term, with symmetric summation.

\begin{figure*}[t]
    \centering
    \includegraphics[
        width=\textwidth
    ]{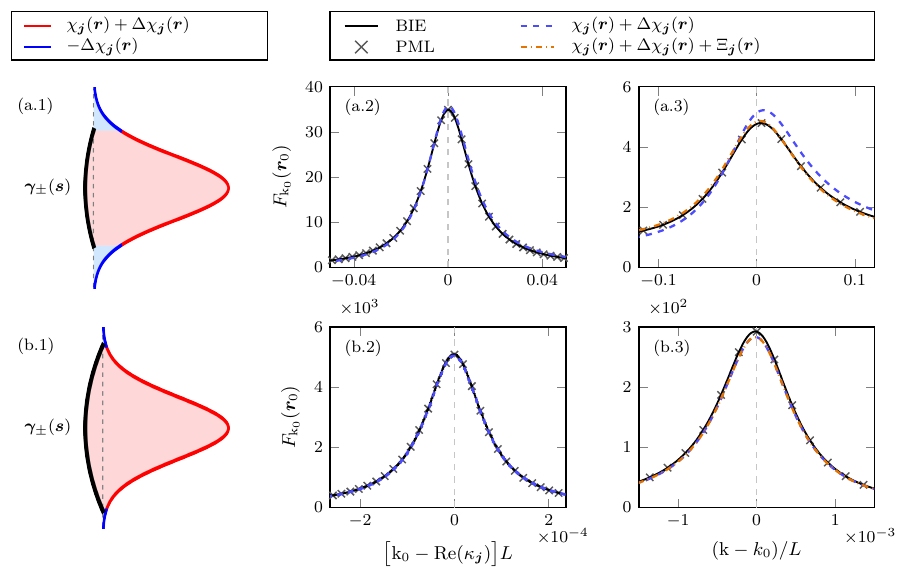}
    \caption{Comparison of the full description (BIE), the aperture-corrected Gaussian approach without ($\chi_{\bm j}+\Delta\chi_{\bm j}$), and with edge correction ($\chi_{\bm j}+\Delta\chi_{\bm j}+\Xi_{\bm j}$) and an independent PML solver for $\epsilon=20^\circ$ in (a) and $\epsilon=30^\circ$ in (b). The first row (a.1, b.1) sketches the amplitude of the infinite-mirror mode and its overlap with the finite mirrors. The second row (a.2, b.2) shows the Purcell coefficient of a dipole transverse to the optical axis at the cavity center for the 2D setup, which probes the mode amplitude $\phi_{\bm j}(\bm r_0)$. The third row (a.3, b.3) shows the equivalent setup but for the 3D spherical mirror case. For the poles, marked by the gray vertical lines at ${\rm Re}(\kappa_{\bm j})$, we use the $\kappa_{\bm j}$ of the full description, verified by the PML.  
    }
    \label{fig:PurcellCorrections}%
\end{figure*}

        Finally, we truncate the sum over $\bm j$ and include the contributions with $p=0,1$ of both parity classes explicitly. On the optical axis, only modes with $\ell=0$ contribute, cf.\ App.~\ref{AppRemainderExactReformulation}. For infinite mirrors, all radial modes $p$ then couple to an on-axis emitter with equal amplitudes, since $L_p(0)=1$. The weight of a transverse index in Eq.~\eqref{EqEffRemainderReflection1} is therefore determined by the number of passes over which its field remains significant, governed by the attenuation factor $e^{\mathrm{Im},\kappa_{\bm j}L}$ per pass. As the intensity of a Laguerre--Gaussian boundary potential extends to radii of about $\mathrm w_{\bm j}\sqrt{2p+|\ell|+1}$, the finite mirrors confine only contributions with $2p+|\ell|+1\lesssim X_{\bm j}^2$. Contributions with larger $p$ lose most of their field already in the first pass, cf.\ Eq.~\eqref{EqGammaLoss}, and do not build up resonantly.
        The boundary potentials with $p=0,1$ remain close to the Laguerre-Gaussian ones and almost orthogonal, such that their residues are well defined, as for the resonant mode, cf.\ Sec.~\ref{SecModeCorr}. With increasing $p$, the QNM profiles are stronger cut off on the mirrors and thus mixed by the finite aperture, becoming strongly non-orthogonal, such that their individual residues are ill-conditioned.
        Since the full description solves the driven problem directly and thus contains all transverse indices, its agreement with the effective description for the emitter at the cavity center, cf. Sec.\ref{SecFirst}, quantifies the error of this truncation, in particular for the larger mirrors, where contributions with $p\geq2$ are still partially confined. 
        Similar results are obtained for the effective remainder coupling to the bright state of multiple dipoles.

\subsection{Validation via the Purcell coefficient}
\label{Sec:PurcellCoeff}

We validate the aperture-corrected Gaussian description by the Purcell coefficient of a dipole $\bm d$ with resonance frequency $\omega_0 = c\,\kk_0$ at position $\bm r_0$. Its spontaneous emission rate is determined by the Green's tensor~\eqref{GreensTensor}~\cite{Scheel,Dung} 
and reads \mbox{$
2 \mu_0 \omega_0^2 \bm d^* \cdot \, \mathrm{Im}\left[\mathsf{G}_{\kk_0} (\bm r_0, \bm r_0) \right] \bm d/\hbar$}.
The Purcell coefficient is its ratio to the emission rate in free space,
\begin{align}
    F_{\kk_0}(\bm r_0) = \frac{\bm d^* \cdot  \mathrm{Im}\left[\mathsf{G}_{\kk_0} (\bm r_0, \bm r_0) \right] \bm d}{\bm d^* \cdot \, \mathrm{Im}\left[\mathsf{G}^{\mathrm{free}}_{\kk_0} (\bm r_0, \bm r_0) \right] \bm d},
    \label{PurcellDef}
\end{align}
with $\mathrm{Im}\,\mathsf{G}^{\mathrm{free}}_{\kk_0}(\bm r_0,\bm r_0)=\mathbf 1/4$ in 2D for the polarization along the homogeneous direction, and $\kk_0\mathbf 1/(6\pi)$ in 3D. Near a resonance, $F_{\kk_0}$ is governed by the residue $\phi_{\bm j}^2(\bm r_0)$ of the normalized scalar QNM at the emitter position. Since we take the poles from the full description, see below, the comparison tests the QNM corrections of Sec.~\ref{SecModeCorr} and their normalization, Sec.~\ref{SecNormalization}, while the poles are validated separately in Fig.~\ref{fig:clipping-corrections}.

We place the dipole at the cavity center, $z=0$, transverse to the optical axis, such that it couples to the leading transverse field component of the paraxial mode, and tune it to $\mathrm{Re}(\kappa_{17,0})$ in 2D and $\mathrm{Re}(\kappa_{17,0,0})$ in 3D. The angular extent $\epsilon$ of the mirrors controls both the confinement of the field and the leakage of the mode, so we consider $\epsilon = 20^\circ$ in Fig.~\ref{fig:PurcellCorrections}(a) and $\epsilon = 30^\circ$ in (b). Panels (a.1) and (b.1) sketch the amplitude of the infinite-mirror mode $\chi_{\bm j}(\bm r)$ on the plane connecting the mirror edges: red marks the part confined by the mirrors, blue the part not confined by them.

We compare the aperture-corrected Gaussian approach without, $\chi_{\bm j}+\Delta\chi_{\bm j}$, and with edge correction, $\chi_{\bm j}+\Delta\chi_{\bm j}+\Xi_{\bm j}$, with the full description and an independent PML solver, which solves the driven scalar Helmholtz equation directly. For the PML, we converge the absorbing layer and solve for about 60 grid sizes down to the order of $10^{-4}L$, followed by a quadratic Richardson extrapolation to zero grid size. 

For the poles, we use the $\kappa_{\bm j}$ of the full description in all approaches. Near resonance, the Purcell coefficient varies on the scale of the linewidth $|\mathrm{Im}\,\kappa_{\bm j}|$, such that already small deviations between $\mathrm{Re}(\kappa_{\bm j})$ and $\mathrm{Re}(k_{\bm j}+\Delta k_{\bm j})$, cf.\ Sec.~\ref{SecWavenumberCorr}, would shift the maximum of the resonance curves noticeably. Using the same poles thus isolates the QNMs and their normalization in the comparison.

The model curves include the effective non-resonant remainder of Sec.~\ref{Sec:EffModelRemainder}. Near resonance, it changes the Purcell coefficient only marginally, since the pole term dominates within a few linewidths, cf.\ Sec.~\ref{sec:Remainder}. The agreement of the single-pole description with the PML confirms this within a few linewidths $|\mathrm{Im}\,\kappa_{\bm j}|$ around $\mathrm{Re}(\kappa_{\bm j})$. The remainder becomes essential for the cooperativity of several emitters, where the emission into the solid angle subtended by the mirrors must not be counted twice, cf.\ ~Sec.\ref{SecFirst}.

In 2D, Figs.~\ref{fig:PurcellCorrections}(a.2) and (b.2), the approach without edge correction already agrees with the full description and the PML, and the edge correction yields only a negligible improvement. We therefore omit it there. This is consistent with Sec.~\ref{BeyondCorr}: the arc length of the 2D mirrors weights the region close to the edges less than the area element of the 3D mirrors.

In 3D, Figs.~\ref{fig:PurcellCorrections}(a.3) and (b.3), the larger finite-aperture loss reduces the maximum of the Purcell coefficient to about $5$ for $\epsilon=20^\circ$.
Here, the edge correction $\Xi_{\bm j}$ is required to reproduce the full description and the PML.
It accounts for the change of the mode shape that cannot be obtained by projecting the Laguerre--Gaussian mode onto the finite mirrors, and is determined semi-analytically from the finite Chebyshev expansion of Sec.~\ref{BeyondCorr}. 
This is in contrast to the $\epsilon = 30^\circ$ case in Fig.~\ref{fig:PurcellCorrections}(b.3) where the influence of edges plays a minor role for the chosen resonance and the two analytic approaches only differ by less than $0.1\%$. 
Deviations from a symmetric Lorentzian arise in general when the residue $\phi_{\bm j}(\bm r_0)^2$ acquires a phase, as known for dissipative resonances~\cite{Sauvan}.

Mirror transmission can always be included in the BIE approach. To isolate finite-aperture effects, we consider perfectly reflecting mirrors. For weak transmission $T$ per reflection, its contribution adds to the finite-aperture loss, ${\rm Im}(\kappa_{\bm j}L)\to{\rm Im}(\kappa_{\bm j}L)-T/2$~\cite{Benedikter}. For $\epsilon=20^\circ$, the finite-aperture power loss per reflection, $2|{\rm Im}(\kappa_{\bm j}L)|\approx3\cdot10^{-2}$ (2D) and $\approx10^{-1}$ (3D), exceeds typical transmissions $T\sim10^{-6}$--$10^{-3}$~\cite{Hunger} by more than an order of magnitude. For $\epsilon=30^\circ$, where $2|{\rm Im}(\kappa_{\bm j}L)|\approx10^{-3}$ in 3D and a few $10^{-4}$ in 2D, the results apply to mirrors with $T$ well below these values.

\section{Conclusion and Outlook}
\label{Summary}

We have presented a description of open optical resonators with finite mirrors. Starting from Maxwell's equations for perfect electric conductors, we decomposed the Green's tensor into a sum over QNMs and a non-resonant remainder and expressed both, in a scalar description, by single-layer potentials on the mirror surfaces. Since the free-space Green's function satisfies the radiation condition by construction, no artificial absorbing layers are required. Expanding the boundary potentials in a Chebyshev basis that contains the edge asymptotics yields a fast converging full description for 2D and 3D resonators. We validated this description against an independent PML solver. Building on this framework, we derived an aperture-corrected Gaussian approach. It combines an analytic finite-mirror correction, obtained by projecting the Gaussian modes onto the finite mirrors, with a semi-analytic edge correction. It reproduces the Gaussian modes for large mirrors and remains reliable for mirrors only slightly larger than the beam on the mirror, while requiring only a few quadratures over the mirror surface.
The non-resonant remainder replaces the free-space continuum that is usually added to the cavity mode in additive descriptions and thereby resolves the overcounting of modes. For a collective excitation of dipoles distributed along the optical axis, which emits predominantly into the solid angle subtended by the mirrors, the additive description predicts twice the loss of the excitation, whereas the aperture-corrected Gaussian approach stays within a few percent of the full description. This deviation does not decrease for larger mirrors: although the loss per reflection drops by two orders of magnitude, larger mirrors also intercept a larger part of the emission. An accurate treatment of the remainder is therefore required whenever the mirrors subtend a sizable solid angle, as in fiber and micro-cavities, irrespective of the cavity finesse.

Several extensions follow naturally from the presented framework. 
A vectorial formulation within the same boundary-integral approach, which resolves the polarization of the QNMs and the nonparaxial fine structure of short cavities~\cite{Zeppenfeld2010,VanExter2022,Hissink2022}, is a possible next step.
While weak mirror transmission merely adds to the finite-aperture loss~\cite{Benedikter}, strongly transmitting mirrors couple single- and double-layer potentials, as known from boundary integral formulations of transmission problems~\cite{Wiersig,Misawa}. Since the boundary integral equation is not restricted to spherical mirrors, the full description can also be applied to the aspheric and misaligned mirrors common in microcavities~\cite{Benedikter,Clip3} and to cavities with one plane and one concave mirror~\cite{Najer,Tomm2021}.

The explicit dependence of poles and QNMs on the mirror geometry allows the aperture-corrected Gaussian approach to determine for example the minimal mirror size for a required finesse or cooperativity, as needed for fiber and on-chip resonators~\cite{Hunger,FFPC,Bitarafan2017,Mahrous2025}. 

As the scattering Green's tensor is available for arbitrary emitter positions, the model extends from the cooperativity to the collective decay rates and dipole--dipole couplings of multiple emitters inside the resonator~\cite{Plankensteiner2017,TC4,Mok2026,Rusconi2026}. This is realized or proposed with ion strings~\cite{Begley2016}, atoms in intracavity lattices~\cite{Ritsch}, atom tweezer arrays~\cite{Deist2022,Cosimo1}, and arrays of levitated nanoparticles~\cite{Vijayan2024,Rudolph2020}, whose optical dipole--dipole coupling has so far been studied in free space~\cite{Rieser2022,Reisenbauer2024}.

In particular, the remainder replaces the free-space coupling of additive descriptions and thereby sets the decay of subradiant states, which are dark with respect to the cavity mode~\cite{Plankensteiner2017}. Likewise, since recoil heating in levitated optomechanics depends on the scattering into the non-cavity modes~\cite{RomeroIsart2011,Gonzalez,Rudolph2020,Schaefer2021,Lednev2026}, the remainder provides this contribution without double counting.

Finally, the QNMs together with the remainder provide the input for a quantized description~\cite{Franke}. The collective excitation studied here, which emits predominantly into the solid angle subtended by the mirrors, is a natural test case for the regime in which the cavity strongly modifies the free-space emission and the Jaynes--Cummings model ceases to be applicable~\cite{Blaha2024}.

\section*{Acknowledgments}
J.S., M.G. and B.S. would like to especially thank W. P. Schleich, L. Happ, E. Sierra, S. M. Barnett and A. Wolf for stimulating and helpful discussions.
The CAL III project is supported by the German Space Agency at the German Aerospace Center (Deutsche Raumfahrtagentur im Deutschen Zentrum für Luft- und Raumfahrt, DLR) with funds provided by the Federal Ministry for Economic Affairs and Climate Action (Bundesministerium
für Wirtschaft und Klimaschutz, BMWK) due to an enactment of the German Bundestag under Grant No. 50WM2545B (CAL III). B.A.S. and M.G. acknowledge funding by the Carl-Zeiss-Foundation through the Carl-Zeiss-Foundation Center QPhoton. M.G. is supported by Science Sphere. B.A.S. is supported by the DFG No. 510794108.
\\
\\
\textbf{Software and use of AI:}

Numerical computations (pole search for $\kappa_{\bm j}$, boundary integral
equations) were performed in MATLAB R2026b~\cite{MATLAB}, symbolic
calculations (finite-mirror corrections) in Mathematica 14.3~\cite{Mathematica}.

Claude (Opus 5.5, Anthropic) and GPT-6.2 (OpenAI) were used to assist with coding, checking calculations, literature search, and language editing. All results, code, and citations were verified by the authors, who take full responsibility for the article.

\section*{Appendix}

\appendix

\section{Emission rates}
\label{AppEmissionRates}

The excitation decays at the rate~\cite{Dung2002,AsenjoGarcia2017}
\begin{equation}
    \Gamma (\omega)=\sum_{i,l}\Gamma_{il}(\omega)\,\langle\psi|\hat\sigma_i^+\hat\sigma_l^-|\psi\rangle=\sum_{i,l}c_i c_l\,\Gamma_{il}(\omega),
    \label{EqRateResults}
\end{equation}
with $ \Gamma_{il} (\omega)  =2\mu_0\omega^2/\hbar \,\,[\bm d^*\cdot\mathrm{Im}\,\mathsf G_{\omega/c}(\bm r_i,\bm r_l) \bm d]$
The diagonal elements $\Gamma_{ii}$ are the single-emitter rates of Sec.~\ref{Sec:PurcellCoeff}, and in free space the $\Gamma_{il}$ reduce to the collective decay rates of Ref.~\cite{Lehmberg1}.
The decomposition~\eqref{GreensTensorResults} splits this rate into the emission
\begin{subequations}
\begin{align}
\Gamma_{\bm j} (\omega) = \mathrm{Im}\left\{\frac{\big[\sum_i c_i\,\phi_{\bm j}(\bm r_i)\big]^2}{\kappa_{\bm j}-\mathrm \omega/c}\right\}
\end{align}
into the cavity and the emission 
\begin{align}
   \Gamma_0 (\omega) = \sum_{i,l} c_i c_l\,\bm e_{\mathrm p}\cdot\mathrm{Im}\,\mathsf R_{\omega/c}(\bm r_i,\bm r_l)\cdot\bm e_{\mathrm p} 
\end{align}
\end{subequations}
into all other channels, given by the remainder.
The ratio of these two decay rates yields the cooperativity $C$ of Eq.~\eqref{EqCoopResults}.

For a single emitter, $C$ is the ratio of the Purcell coefficients~\eqref{PurcellDef} of pole term and remainder. The fraction $C/(1+C)$ of the excitation is emitted into the cavity mode, which sets, and yields for example the retrieval efficiency of cavity-based ensemble memories~\cite{Gorshkov2007}.

\section{Wavenumbers in the infinite mirror limit}
\label{AppWaveNumberCorr1}

Since the poles of PEC (Dirichlet) mirrors and of perfect magnetic conductor (PMC, Neumann) mirrors coincide in the paraxial regime, as shown in App.~\ref{AppEquivY1Y2}, only the eigenvalues of the matrix $Y_\kk$ of Eqs.~\eqref{GalerkinY2D} and~\eqref{DirichletY3D} are considered here.

\subsection{Infinite mirror Limit in 2D}

In the paraxial limit of the 2D setup where $\bm j =(q,m)$, we find by means of the Green's function~\eqref{Green2D} in the case of the mirror-mirror-interaction contribution, i.e. $\tau \neq \sigma$, the expansion
\begin{align}
 \begin{split}
    &\quad\frac{\ii}{4} H_0^{(1)}(\kappa_{\bm j} D_{\tau \sigma})\\ 
    &= \frac{e^{\ii(\kappa_{\bm j} D_{\tau \sigma} + \pi/4)}}{\sqrt{8 \pi \kappa_{\bm j} D_{\tau \sigma}}} \left(1 - \frac{\ii}{8 \kappa_{\bm j} D_{\tau \sigma}} - \frac{9}{128(\kappa_{\bm j} D_{\tau \sigma})^2}  \right)
    \\ &\quad+ \mathcal{O}\left((\kappa_{\bm j} D_{\tau \sigma})^{-7/2}\right).
    \end{split}
\end{align}
For the case of the mirror-self-interaction we find by means of a small argument expansion of Eq.~\eqref{DistanceOperator},
\begin{align}
    D_{\sigma\sigma} \sim a |u - u'|
\end{align}
and by means of a small argument expansion of the Hankel function
\begin{align}
\begin{split}
    &\quad\frac{\ii}{4} H_0^{(1)}(\kappa_{\bm j} D_{\sigma\sigma} )\\ &= - \frac{1}{2 \pi} \log( |u-u'|)\\ 
    &\quad+ \left( \frac{\ii}{4} - \frac{1}{2 \pi} \left[ \gamma_\mathrm{E}+ \log \left(\frac{\kappa_{\bm j} a}{2} \right) \right] \right)\\
    &\quad+ \mathcal{O} \left[ (\kappa_{\bm j} a  |u-u'|)^2 \log(\kappa_{\bm j} a |u-u'|) \right], 
    \end{split}
\end{align}
where we defined $\gamma_\mathrm{E}$ as Euler's constant.
By approximating sine and cosine in the mirror parametrization of Eq.~\eqref{Parametrization2D} up to second  order with $s = au$, the distance element~\eqref{DistanceOperator} yields for the 2D case
\begin{align}
    D(s,s') = \sqrt{\left(L - \frac{s^2 + s'^2}{2R} \right)^2 + (s - s')^2} + \mathcal{O} \left(R \epsilon^3 \right),
    \label{DistanceExpansion}
\end{align}
with the mirror-to-mirror distance $D = D_{\tau\sigma}$ for $\tau \neq \sigma$.
Expanding the square root for the paraxial regime, this expression reduces to the known result in paraxial beam literature~\cite{Kogelnik}: 
\begin{align}
    D(s,s') = L + \frac{g}{2L}(s^2+s'^2) -  \frac{s s'}{L}.
    \label{DistanceParaxial}
\end{align}

In this case, the self-interaction part acts at leading order as a multiplication with a constant, cf.\ Eq.~\eqref{AApprox}, since its factor in Fourier space, Eq.~\eqref{ABulkFourier}, is approximately constant for slowly varying boundary potentials.
The boundary weights in $\mu_{\bm j}(\bm s)$ reduce to unity, as shown in Eq.~\eqref{BoundaryWeightReduce}, and the integration in the operator~\eqref{EqOnePassOpFull} can be extended to infinity. Accordingly, radiative loss of the system due to finite mirror aperture disappears and the poles of the Green's function become real, i.e. $\kappa_{\bm j} = k_{\bm j} $.
Therefore, we find for the one-pass operator cf. Eq.~\eqref{RoundTripOp2}, in the paraxial limit and infinite mirrors
\begin{align}
\begin{split}
     &\,\,\quad U^{(0)}_{\bm j}\left[\mu_{\bm j}^{(0)}\right](\tilde s)\\ 
     &= \sqrt{\frac{\kappa_{\bm j}}{2 \pi \ii L}} e^{\ii \kappa_{\bm j} L} \int_\mathbb{R} \ddd \tilde s' \exp\left(\ii\frac{  \kappa_{\bm j} g}{2L}(\tilde s^2+\tilde s'^2)\right)\\
     &\,\,\quad \times\exp\left(- \ii \kappa_{\bm j}  \frac{\tilde s \tilde s'}{L} \right) \mu_{\bm j}^{(0)}(\tilde s'),
     \end{split}
     \label{OnePassOParaxaial}
\end{align}
Note that besides the expansion for small $\tilde s$ and $\tilde s'$ in Eq.~\eqref{DistanceParaxial} the integral limits in Eq.~\eqref{OnePassOParaxaial} can be extended to infinity as it is in accordance with the paraxial wave approximation and the infinite-mirror aperture approximation. This is, because the boundary potentials are localized
on the transverse scale $\mathrm{w}_{\bm j}$, so that the dominant
contribution to the integral arises from
$\{|\tilde s|,|\tilde s'|\}
=
\mathcal O(\mathrm{w}_{\bm j})$.
The paraxial approximation therefore requires $\mathrm{w}_{\bm j} \ll \{R,L\}$. Independently, the infinite aperture approximation requires $a \gg \mathrm{w}_{\bm j}$,
so that the mode is exponentially suppressed before reaching the
mirror edge. One may then extend the integration range to the whole
real axis without requiring the local expansion of the physical
mirror surface to hold at arbitrarily large transverse coordinates.

In the paraxial regime, the stability parameter in Eq.~\eqref{OnePassOParaxaial} satisfies $|g| < 1$.
Therefore, we can introduce an angle $\theta$ by
\begin{align}
    \cos\theta &= g
    = 1-\frac{L}{R} .
    \label{ThetaDef}
\end{align}
Then the beam radius on the mirrors, becomes
\begin{align}
    \mathrm{w}_{\bm j}^2 &= \frac{L}{\kk\sin\theta} .
    \label{MirrorWidth}
\end{align}
Note that the mirror beam radius $\mathrm{w}_{\bm j}$ in general depends on the wave number $k_{\bm j}$ and thus on the set of numbers $\bm j =(q,m)$, characterizing the beams shape.
For showing that the boundary potential and thus the scalar QNMs and wave numbers reduce to the known Hermite-Gaussian and Laguerre Gaussian value it is convenient to introduce the dimensionless coordinates
\begin{align}
    \xi &= \frac{\tilde s}{\mathrm{w}_{\bm j}},
    &
    \eta &= \frac{\tilde s'}{\mathrm{w}_{\bm j}}.
    \label{XiNuParametrization}
\end{align}
With this scaling, the phase of the paraxial one-pass operator~\eqref{OnePassOParaxaial} becomes
\begin{align}
\ii k_{\bm j} \left[\frac{g}{2L}(\tilde s^2+ \tilde s'^2) -  \frac{\tilde s \tilde  s'}{L}  \right] 
    &=
    \frac{\ii}{2\sin\theta}
    \left[
    (\xi^2+\eta^2)\cos\theta
    -
    2\xi\eta
    \right] .
    \label{Phase}
\end{align}
Since $\mathrm{d}\tilde s' = \mathrm{w}_{\bm j}\,\mathrm{d}\eta$, the prefactor of the paraxial one-pass operator transforms by means of Eq.~\eqref{MirrorWidth} as
\begin{align}
    \sqrt{\frac{k_{\bm j}}{2\pi \ii L}}\,\mathrm{w}_{\bm j}
    &=
    \frac{1}{\sqrt{2\pi \ii \sin\theta}} .
\end{align}
With the distance element in scaled variables, as given in Eq.~\eqref{Phase}, Eq.~\eqref{OnePassOParaxaial} is of the form of a fractional Fourier transform
\begin{align}
\begin{split}
    U^{(0)}_{\bm j} \left[\mu_{\bm j}^{(0)}\right](\xi)
    = &
    \frac{1}{\sqrt{2\pi \ii\sin\theta}} e^{\ii k_{\bm j} L}
    \\
    &\times\int_\mathbb{R} \!\!\!\!\ \ddd \eta \,
    \exp \! \left[
    \frac{\ii}{2\tan\theta}
    (\xi^2+\eta^2)\right]\\
    &\quad \times \exp\left[-
    \frac{\ii}{\sin\theta}\xi\eta
    \right]
    \mu_{\bm j}^{(0)}(\eta)
    \end{split}
    \label{FourierOnePass}
\end{align}

The eigenfunctions of this operator, i.e. the single-layer potentials, are given by the normalized Hermite functions
\begin{align}
    \mu_{qm}^{(0)}(\tilde s) = \frac{1}{(2^m m! \sqrt{\pi}\,\mathrm{w}_{\bm j})^{1/2}}
    H_m(\xi)\exp\left(-\frac{\xi^2}{2}\right),
    \label{Hermite}
\end{align}
with the Hermite polynomials $H_m$, the dimensionless coordinate $\xi=\tilde s/\mathrm{w}_{\bm j}$ of Eq.~\eqref{XiNuParametrization} and the normalization $\langle\mu^{(0)}_{qm},\mu^{(0)}_{qm}\rangle=1$.

In these basis elements the one pass operator is diagonal
\begin{align}
    U^{(0)}_{qm} \left[\mu_{qm}^{(0)}\right](\xi)
    &= 
    \lambda_{qm} \mu_{qm}^{(0)}(\xi),
    \label{EigenValueEq}
\end{align}
With the phase convention used above, the eigenvalues are
\begin{align}
    \lambda_{qm}
    &=
    \exp\left[\ii k_{qm} L-\ii\left(m+\frac{1}{2}\right)\theta\right] ,
    \label{FracFourierEigv}
\end{align}
up to a global phase that depends on the chosen branch of the square root in the Fresnel prefactor. A detailed calculation showing that the eigenbasis of Eq.~\eqref{FourierOnePass} is given by the Hermite functions of Eq.~\eqref{Hermite} and the wavenumbers are given by Eq.~\eqref{FracFourierEigv} is given in Refs.~\cite{Mustard,Ozzi,Ozzie2}. 
Here, $\theta$ is the rotation angle of the fractional Fourier transform. Equation~\eqref{ThetaDef} yields $\theta=\arccos(g)$, which in the present symmetric resonator is the Gouy phase picked up by the beam during the propagation from one mirror to the other~\cite{Kogelnik}, i.e.
\begin{align}
    \theta
    &=
    \psi(L/2)-\psi(-L/2)
    =
    2\psi(L/2),
\end{align}
where \(\psi(\pm L/2)\) is the Gouy phase measured from the beam waist and evaluated on the respective mirrors.

Inserting Eq.~\eqref{EigenValueEq} into the eigenvalue Eq.~\eqref{RoundTripOp2}, yields by means of Eq.~\eqref{FracFourierEigv} the condition for the wave number
\begin{align}
    \lambda_{qm} = \exp\left[\ii q \pi \right] = (-1)^{q},
    \label{EigvEqSigma2D}
\end{align}
which are the wave numbers of the Hermite-Gaussian beam, 
\begin{align}
     k_{qm} L = \left(m+\frac{1}{2}\right) \theta + q \pi.
\end{align}

\subsection{Infinite mirror Limit in 3D}

\label{AppInfMirrorModel3D}

Expanding the square, under the same assumptions applied in the paraxial regime in the 2D case, yields for the 3D case the distance element
\begin{align}
\begin{split}
    D
    (s,\varphi;s',\varphi')
    &=
    L
    +
    \frac{g}{2L}
    \left(s^2+s'^2\right)
    -
    \frac{ss'}{L}
    \cos(\varphi-\varphi')
    \\
    &\quad+
    \mathcal O\left(
        R\epsilon^4
        +
        \frac{R^2\epsilon^4}{L}
        +
        \frac{R^4\epsilon^4}{L^3}
    \right),
\end{split}
\label{Distance3DParaxial}
\end{align}
With this distance element, the retarded 3D Green's function~\eqref{Green3D}, reduces to 
\begin{align}
\begin{split}
    \frac{
        \exp\left(\ii \kappa_{\bm j}|\bm r-\bm r'|\right)
    }{
        4\pi|\bm r-\bm r'|}
    &\simeq
    \frac{
        e^{\ii \kappa_{\bm j}L}
    }{
        4\pi L
    }
    \exp\left[
        \ii\frac{\kappa_{\bm j}g}{2L}
        \left(s^2+s'^2\right)
    \right]
    \\
    &\quad\times
    \exp\left[
        -\ii\frac{\kappa_{\bm j}ss'}{L}
        \cos(\varphi-\varphi')
    \right],
\end{split}
\label{Green3DParaxial}
\end{align}
where $\bm j = (q,p,\ell)$.
While for the mirror-self-interaction part $A_{\bm j}^{(0)}$ the leading order contribution is given, equivalently as in the 2D case, by Eq.~\eqref{AApprox}.
Thus, in the paraxial and infinite-aperture approximations, the
one-pass operator becomes
\begin{align}
\begin{split}
    U^{(0)}_{\bm j}\left[\mu_{\bm j}^{(0)}\right](\tilde s,\varphi)
    &=
    \frac{\kappa_{\bm j}}{2\pi\ii L}
    e^{\ii \kappa_{\bm j}L}
    \int_\mathbb{R}
    |\tilde s'|\,\ddd \tilde s'
    \int_0^\pi
    \ddd\varphi'\,
    \\
    &\quad\times
    \exp\left[
        \ii\frac{\kappa_{\bm j}g}{2L}
        \left(\tilde s^2+ \tilde s'^2\right)
    \right]\\
    &\quad\times
    \exp\left[
        -\ii\frac{\kappa_{\bm j}\tilde s \tilde s'}{L}
        \cos(\varphi-\varphi')
    \right]\\
    &\quad\times
    \mu_{\bm j}^{(0)}(\tilde s',\varphi').
\end{split}
\label{OnePass3DParaxialSigned}
\end{align}
With the parametrization chosen in Eq.~\eqref{XiNuParametrization} we obtain the two dimensional fractional Fourier transform for the 3D case
\begin{align}
\begin{split}
    U^{(0)}_{\bm j}\left[\mu_{\bm j}^{(0)}\right](\xi,\varphi)
    &=
    \frac{
        1
    }{
        2\pi\ii\sin\theta
    }e^{\ii \kappa_{\bm j}L}
    \int_\mathbb{R}
    |\eta|\,\ddd\eta
    \int_0^\pi
    \ddd\varphi'\,
    \\
    &\quad\times\exp \! \left[
    \frac{\ii}{2\tan\theta}
    (\xi^2+\eta^2)\right]\\
    &\quad \times \exp\left[-
    \frac{\ii}{\sin\theta}\xi\eta\cos(\varphi - \varphi')
    \right]\\
    &\quad\times \mu_{\bm j}^{(0)}(\eta,\varphi')
\end{split}
\label{FractionalFourier3DSigned}
\end{align}
Owing to the rotational
symmetry of the kernel, its natural eigenfunctions are the
Laguerre--Gaussian functions~\cite{Yu,Kogelnik},
\begin{align}
    \Lambda_{p\ell}(\xi,\varphi)
    &=
    \sqrt{
        \frac{p!}{
            \pi(p+|\ell|)!
        }
    }
    \xi^{|\ell|}
    L_p^{|\ell|}(\xi^2)
    e^{-\xi^2/2}
    e^{\ii\ell\varphi},
    \label{LaguerreGaussianDimensionless}
\end{align}
with the associated Laguerre polynomials $L_p^{|\ell|}$, yielding for the corresponding boundary potential in the 3D case
\begin{align}
    \mu_{q p\ell}^{(0)}(\tilde s,\varphi)
    &=
    \frac{1}{\mathrm{w}_{\bm j}}
    \Lambda_{p\ell}
    \left(
        \frac{\tilde s}{\mathrm{w}_{\bm j}},
        \varphi
    \right),
    \label{Mu3D}
\end{align}
with the orthonormality condition
\begin{align}
    \int_0^{2\pi}\!\ddd\varphi
    \int_0^\infty\!\ddd\xi\,\xi\,
    \Lambda_{p,\ell}(\xi,\varphi)
    \Lambda_{p',-\ell'}(\xi,\varphi)
    &=
    \delta_{pp'}\delta_{\ell\ell'}.
\end{align}
The poles of the Green's function are then real and depend on three mode numbers $\kappa_{\bm j} = k_{qp \ell}$.
Equivalent to Eq.~\eqref{EigenValueEq}, the one-pass operator acts according to
\begin{subequations}
\begin{align}
    U^{(0)}_{qp\ell}\left[\mu_{q p\ell}^{(0)}\right] (\tilde {\bm  s})
    &=
    \lambda_{q p\ell}
    \mu_{q p\ell}^{(0)} (\tilde {\bm s}),
    \label{EigvU0Laguerre}
\end{align}
with
\begin{align}
    \lambda_{q p\ell}
    &=
    \exp\left[
        \ii k_{q p\ell}L
        -
        \ii
        \left(
            2p+|\ell|+1
        \right)\theta
    \right].
    \label{Eigenvalue3DLaguerre}
\end{align}
Similarly to Eq.~\eqref{EigvEqSigma2D}, the resonance condition
therefore becomes
\begin{align}
    \lambda_{q p\ell} = (-1)^q,
\end{align}
reducing the discrete resonance poles $\kappa_{\bm j}$ to the known wave numbers of Laguerre-Gaussian beams~\cite{Kogelnik}
\begin{align}
    k_{q p\ell}L
    &=
    q\pi
    +
    \left(
        2p+|\ell|+1
    \right)\theta.
\end{align}
\label{IchWillNichtMehr}%
\end{subequations}
For axisymmetric modes, \(\ell=0\), the mirror potentials reduce to
\begin{align}
    \mu_{q p0}^{(0)}(\tilde s)
    &\propto
    L_p\left(
        \frac{\tilde s^2}{\mathrm{w}_{\bm j}^2}
    \right)
    \exp\left(
        -\frac{\tilde s^2}{2\mathrm{w}_{\bm j}^2}
    \right).
\end{align}

\section{The Neumann problem}
\label{AppNeumannProblem}

To distinguish the quantities associated with the Neumann boundary value problem from their Dirichlet counterparts, we denote them by a tilde.
In the case of Neumann boundary conditions on the mirrors, Eq.~\eqref{PhiDir} becomes
    \begin{subequations}
    \begin{align}
                (\Delta + \kk^2) \widetilde \phi_{\kk} (\bm r) &= 0\label{ScalarHemlholtzNeumann},\\
                \lim_{r \rightarrow \infty} r^{\mathscr{q}/2} ( \partial_r - \ii \kk) \widetilde \phi_{\kk} (\bm r)&= 0 \label{SommerfeldNeumann},\\ 
                \partial_{\bm n}\widetilde\phi_{\kk}(\bm r) &= 0, \quad \bm r\in \partial \Omega.\label{ScalarInnerBoundaryNeumann}
    \end{align}
          \label{PhiDirNeumann}%
    \end{subequations}
Analogously to Eq.~\eqref{ModeSingleLayer}, the scalar QNMs are given in the case of the Neumann problem by the double-layer potential $\widetilde\mu_\kk$ of Eq.~\eqref{BonudaryPot}, i.e.\ the jump of $\widetilde\phi_\kk$ across the mirrors, cf.\ Sec.~\ref{SecBIE},
\begin{align}
    \widetilde \phi_{\kk}(\bm r) &= \int_{\partial \Omega} \!\!\!\!\! \mathrm{d}^{\mathscr{q}} s'  \widetilde\mu_{\kk}  (\bm s') \partial_{\bm n'} G_{\kk} (\bm r,\bm s')\label{ModeDoubleLayer}.
\end{align}
Accordingly, the Neumann condition~\eqref{ScalarInnerBoundaryNeumann} yields the integral equation for the boundary potential, whose nontrivial solutions determine the resonant poles $\widetilde\kappa_{\bm j}$ of the Neumann problem
\begin{align}
        0&= \int_{\partial \Omega} \!\!\!\!\!  \mathrm{d}^{\mathscr{q}} s' \left[\partial_{\bm n} \partial_{\bm n'} G_{\kk} (\bm s,\bm s') \right] \widetilde\mu_{\kk}  (\bm s'),
        \label{EqRho}
\end{align}
with $\qquad \bm s\in\partial\Omega$.
For PMC mirrors, the fields have to obey the asymptotic condition $\sim \sqrt{\bm s}$ when approaching an edge at $|\bm s|\rightarrow 0$~\cite{Mittra}. Therefore, we find when expanding the double-layer potential in the weighted basis of Chebyshev polynomials of the second kind
\begin{align}
             \widetilde\mu_{\kk}(u)  &= \sum_l c_{\kk,l} \sqrt{1-u^2}\,U_l(u). 
         \label{EqBasisNeumann}
\end{align}
Projecting Eq.~\eqref{EqRho} onto the same basis functions yields the matrix $\widetilde Y_\kk$ and the resonance condition $\lim_{\kk\to\widetilde\kappa_{\bm j}}\det\widetilde Y_\kk=0$, analogously to Eqs.~\eqref{EqSigma} and~\eqref{EqResCond}. To fix the amplitude of the boundary potential $\widetilde\mu_\mathrm{k}$, we choose analogously to Eq.~\eqref{YNorms} the normalization
\begin{align}
    \lim_{\mathrm{k}\rightarrow \widetilde\kappa_{\bm j}} \bm c_{\bm j}^\mathrm{T} \partial_\kk \widetilde Y_{\mathrm{k}}\bm c_{\bm j}^{\vphantom{T}} = 1,
    \label{YNormsNeumann}
\end{align}
which, by the same argument as for Eq.~\eqref{EqYInvLaurent}, yields the residue $\widetilde\phi_{\bm j}\widetilde\phi_{\bm j}$.
For the matrix elements yielding the resonance condition in the 2D case, we find for the Neumann problem
\begin{align}
         \left[ \widetilde Y_{\kk} \right]_{(\tau,l),(\sigma,h)}
    =
    &\,\ii \frac{a^2}{4}
    \int_{-1}^{1}
    \int_{-1}^{1}\!\!\!\,\mathrm{d}v\,\mathrm{d}u \sqrt{1-u^2}
        U_l(u)\nonumber \\
        &\times \left[\partial_{\bm n_\sigma(v)} \partial_{\bm n_\tau(u)}
        H_0^{(1)}
        \left(\kk D_{\tau\sigma}(u,v)\right)\right]\nonumber\\
        &\times \sqrt{1-v^2}
        U_h(v),\label{NeuamannY2D}
\end{align}
with the derivative $\partial_{\bm n_{\sigma}(v)}$ along the normal of the mirror centered at $x =\sigma L/2$, parametrized by $v$, and the mirror indices $\tau,\sigma$ as in Eq.~\eqref{GalerkinY2D}. In contrast to the Dirichlet problem, the normals enter the Neumann problem explicitly; we take them as mirror images of each other, as in Sec.~\ref{FullModel2DSetup}. Since $\widetilde\mu_\kk$ inherits the parity $(-1)^q$ of the Neumann QNMs, cf.\ App.~\ref{AppEquivY1Y2}, the coefficients on both mirrors are related by $c_{-,l}=(-1)^q\,c_{+,l}$, and the resonance condition separates into even and odd modes as for the Dirichlet problem.
For the scalar QNM we find by means of Eq.\eqref{ModeDoubleLayer} and Eq.~\eqref{EqBasisNeumann} the expression
\begin{align}
    \widetilde\phi_{\kk}(\mathbf r)
    =&\ii
    \frac{a}{4}
    \sum_{l,\sigma}
    c_{\sigma,l}
    \int_{-1}^{1}\!\!\!\! \mathrm{d}v\,
    \left[\partial_{\bm n_{\sigma}(v)} H_0^{(1)}
    \left(\kk|\mathbf r- \bm \gamma_{\sigma}(v)|\right)\right]\nonumber\\
    &\times \sqrt{1-v^2}U_l(v).\label{NeumannPhi2D}
\end{align}
\begin{widetext}
For the 3D case we find 
\begin{align}
    \left[ \widetilde y^{(\ell)}_{\kk}\right]_{(\tau,l),(\sigma,h)}
    &=\frac{R^2a^2}{2}
    \int_{0}^{1}\!\!\dd u
    \int_{0}^{1}\!\!\dd v
    \int_{0}^{2\pi}\!\!\mathrm{d}\delta
    \sin\left(\epsilon u/2\right)
    \sin\left(\epsilon v/2\right)
    \nonumber\\
    &\qquad\times
    \left[\partial_{\bm n_{\sigma}(v)} \partial_{\bm n_{\tau}(u)}\frac{  \exp\left[
            \ii \kk
            D_{\tau\sigma}
            \left(
                u,v,\delta
            \right)
        \right]}{            D_{\tau\sigma}
            \left(
                u,
                v,\delta
            \right)} \right]
         \sqrt{1-v^2}\sqrt{1-u^2}
        U_l(v)
        U_h(u)  e^{\ii \ell\delta},
        \label{NeumannY3D}
\end{align}
and accordingly for the scalar QNM
\begin{align}
        \widetilde\phi_{\kk}(\mathbf r) &= \frac{R a}{4\pi}\sum_{l,\sigma}c_{\sigma,l,\ell}\int_{0}^{1}\!\!\mathrm{d}v\int_{0}^{2\pi}\!\!\mathrm{d}\varphi'\,\sin\left(\frac{\epsilon v}{2}\right)\left[\partial_{\bm n_{\sigma}(v)}\frac{\exp\left[\ii\kk\left|\mathbf r-\bm\gamma_\sigma(v,\varphi')\right|\right]}{\left|\mathbf r-\bm\gamma_\sigma(v,\varphi')\right|}\right]\sqrt{1-v^2}\,U_l(v) e^{\ii \ell \varphi'},
    \label{NeumannPhi3D}
\end{align}
\end{widetext}
with the reduced matrices $\widetilde y^{(\ell)}_\kk$ of the azimuthal blocks and the integration domain of Eq.~\eqref{Parametrization3D}, as in Eqs.~\eqref{eq:BlockDecomposition}--\eqref{DirichletPhi3D}.

\section{Equivalence of $Y_\kk$ and $\tilde Y_\kk$ in the paraxial regime}
\label{AppEquivY1Y2}

The Neumann QNM with longitudinal index $q$ has parity $(-1)^q$, opposite to the parity $(-1)^{q+1}$ of the Dirichlet QNM, as for cosine- and sine-type standing waves with the same longitudinal wavenumber between plane mirrors~\cite{Kogelnik}. Since $\widetilde\mu_\kk=\widetilde\phi_\kk$ on the mirrors, the double-layer potential inherits this parity, which yields for the paraxial one-pass operator
\begin{align}
\begin{split}
    \widetilde U_{\bm j}^{(0)} \left[\widetilde\mu_{\bm j}^{(0)}\right](\tilde {\bm s}) &= \left(\widetilde A^{(0)}_{\bm j} \right)^{-1} \widetilde B^{(0)}_{\bm j} \left[\widetilde\mu_{\bm j}^{(0)}\right](\tilde {\bm s})\\ 
    &= - (-1)^q \widetilde\mu_{\bm j}^{(0)} (\tilde {\bm s}).
    \end{split}
    \label{RoundTripOpTilde}
\end{align}
Equivalently to Eqs.~\eqref{OperatorsAB} we define the mirror-mirror interaction 
\begin{subequations}
\begin{align}
    \widetilde B_{\bm j} [\widetilde\mu_{\bm j}](\bm s)= \int_{\partial \Omega_+} \!\!\ddd^\mathscr{q} s' \Big[ \partial_{\bm n} \partial_{\bm n'}G_{\bm j}(\bm \gamma_-(\bm s), \bm \gamma_+(\bm s') )\Big] \widetilde\mu_{\bm j}(\bm s'), 
\end{align}
and the self-interaction contribution 
\begin{align}
    \widetilde A_{\bm j} [\widetilde\mu_{\bm j}](\bm s)= \int_{\partial \Omega_+} \!\!\ddd^\mathscr{q} s' \Big[ \partial_{\bm n} \partial_{\bm n'}G_{\bm j}(\bm \gamma_+(\bm s), \bm \gamma_+(\bm s') )\Big] \widetilde\mu_{\bm j}(\bm s').
\end{align}
\end{subequations}
For the flat, unbounded mirror, the self-interaction part acts in Fourier space as a multiplication with $\ii\sqrt{\kappa_{\bm j}^2-|\bm k_\perp|^2}/2$, cf. App.~\ref{AppInfMirroApproxForA}. 
In this case, for boundary potentials varying slowly on the wavelength scale, the bulk self-interaction reduces at leading order to a multiplication
\begin{align}
     \widetilde A^{(0)}_{\bm j} [\widetilde\mu_{\bm j}](\tilde {\bm  s}) \simeq \frac{\ii \kappa_{\bm j}}{2}\widetilde\mu_{\bm j} (\tilde{\bm s}),
\end{align}
up to paraxial corrections and edge corrections, with the analogous expansion as shown in Eq.~\eqref{OpAExpansion} for the single layer potential. 
For the mirror-mirror interaction kernel $\widetilde B^{(0)}_{\bm j}$, we define 
\begin{align}
    \mathbfcal{R} = \frac{\bm r - \bm r'}{|\bm r-\bm r'|}.
\end{align}
For a radial isotropic Green's function, i.e.\ $G_\kk(\bm r,\bm r') = G_\kk(|\bm r-\bm r'|)$, we find
\begin{align}
\begin{split}
    \partial_{\bm n} \partial_{\bm n'} G_\kk(\bm r,\bm r') = &\kk^2(\bm n\cdot \mathbfcal{R})(\bm n'\cdot \mathbfcal{R}) G_\kk\\
    &+ \frac{\partial_{|\bm r-\bm r'|}G_\kk(\bm r,\bm r')}{|\bm r-\bm r'|}\\
    &\times\left[\mathrm{D}(\bm n\cdot \mathbfcal{R})(\bm n'\cdot \mathbfcal{R}) - \bm n\cdot \bm n' \right],
    \label{EqB5}
    \end{split}
\end{align}
with $\mathrm{D}=\{2,3\}$ for the 2D or 3D problem, respectively.
In paraxial wave approximation, that is for modes dominant near the optical axis of the two opposing mirrors, we have $\bm n \simeq -\bm n'$. In this regime the vector connecting two points on the opposing mirrors near the optical axis $\mathbfcal{R}$, satisfies the relation
\begin{align}
    (\bm n\cdot \mathbfcal{R})(\bm n'\cdot \mathbfcal{R}) \simeq - 1.
\end{align}
Therefore, in the paraxial regime which is the first order of Eq.~\eqref{EqB5} only, the one-pass operator~\eqref{RoundTripOpTilde} reduces to the one-pass operator in Eq.~\eqref{OnePassOParaxaial}, but with an additional minus sign, i.e.
\begin{align}
    \widetilde U_{\bm j}^{(0)} \left[\widetilde\mu_{\bm j}^{(0)} \right](\tilde {\bm s}) \simeq - U_{\bm j}^{(0)}  \left[\mu_{\bm j}^{(0)} \right](\tilde {\bm s}).
    \label{EqB7}
\end{align}
Inserting Eq.~\eqref{EqB7} into Eq.~\eqref{RoundTripOpTilde} yields $U^{(0)}_{\bm j}[\mu^{(0)}_{\bm j}]=(-1)^q\mu^{(0)}_{\bm j}$, i.e.\ Eq.~\eqref{RoundTripOp2} for the case of infinite mirrors with no restriction on $\mathbf P=\mathbf 1$. Hence, in the paraxial regime the Dirichlet and the Neumann problem yield the same poles $\kappa_{\bm j}$ for the same mode index $q$. As for standing waves between plane mirrors, the Dirichlet solution has nodes on the mirrors and parity $(-1)^{q+1}$, the Neumann solution antinodes and parity $(-1)^q$.

For finite mirrors, the different edge behavior of single- and double-layer potentials, cf.\ Eqs.~\eqref{EqBasisDirichlet} and~\eqref{EqBasisNeumann}, together with the deviation from $(\bm n\cdot \mathbfcal{R})(\bm n'\cdot \mathbfcal{R}) \simeq -1$, lifts this equality of the poles, whereas the parity of each solution, following from the mirror symmetry alone, remains exact.

\section{The mirror-self-interaction operator}
\label{AppMirrorSelfInteraction}
At the heart of our calculation is the mirror-self-interaction part $A_{\bm j}$ of the Kernel, defined in Eq.~\eqref{OperatorA}. In this appendix we show how this singular term is rigorously evaluated numerically and how it is determined analytically in the infinite mirror case by a first order approximation of the kernel $A_{\bm j}$, presented in Eq.~\eqref{AApprox} of the main text. 

\subsection{Full description: Numerical singularity decomposition}
\label{AppMirrorSelfNumerics}

Define the angular separation on one mirror $0\leq\alpha \leq \epsilon$, then we can express the distance on two points on each mirror via 
\begin{align}
    |\bm r - \bm r'| = R \, \Theta,
\end{align}
with \mbox{$\Theta = 2 \sin(\alpha/2)$}. Then the Kernel \mbox{$R \, G_\kk (\bm r, \bm r')$} given by the 3D retarded scalar Green's function reduces to 
\begin{align}
    \frac{e^{\ii k R\Theta}}{\Theta} = \frac{1}{\alpha} + \left[ \frac{1}{2\sin(\alpha/2)} - \frac{1}{\alpha}\right] + \frac{e^{\ii k R \Theta}-1}{\Theta}.
\end{align}
Thus, the singular expression on the left hand side is reduced to three expressions. The last two functions are non singular, when given as the difference of two singular functions each, and can thus be evaluated via a Taylor series for small $\alpha$ in a fast and accurate way. This is especially suitable for the systems under investigation since we have $\epsilon/2 <1$. The function $1/\alpha$ is therefore the only singular part remaining. However, compared to the singularity of the retarded Green's function, this functions singularity is independent of $\mathrm{k}$, geometrically simple and analytically well known, making it suitable for more controlled numerical evaluation for example by a quadrature rule adapted to its known weak singularity. After the $\varphi$ integration in $A_{\bm j}$ this term reduces to a logarithmic kernel whose moments in the chosen Chebyshev basis of Eq.~\eqref{EqBasisDirichlet} are known analytically, such that the $1/\alpha$ part can be precopmputed and reused for every value of $\mathrm{k}$ in the resonance condition of Eq.~\eqref{EqSigma}. This procedure applies in a similar way to the 2D problem, where $1/\alpha$ can be directly evaluated without an integration before. 

\subsection{Infinite mirror approximation}
\label{AppInfMirroApproxForA}

To separate the leading order of the mirror self-interaction from curvature and edge effects recall Eq.~\eqref{ABulkACurv}, where we split $A_{\bm j}$ into two parts, 
\begin{align}
    A_{\bm j} [\mu_{\bm j}](\bm s)= A_{\bm j}^{(\mathrm{bulk})}[\mu_{\bm j}](\bm s) + A_{\bm j}^{(\mathrm{curv})}[\mu_{\bm j}](\bm s).
    \label{ABulkACurvApp}
\end{align}
The bulk part $A_{\bm j}^{(\mathrm{bulk})}$ is the self-interaction of the tangent plane restricted to the mirror domain, while the curvature part $A_{\bm j}^{(\mathrm{curv})}$ contains the geometric effects of the mirror curvature.

When extending the integration limits for $\bm s$ and $\bm s'$ lying within a small distance $|\bm s - \bm s'| \ll \min\{L,R\}$, we find
\begin{align}
    |\bm r - \bm r'| = |\bm s- \bm s'| + \mathcal{O} \left( \frac{| \bm s- \bm s'|^3}{R^2} \right).
\end{align}
Neglecting higher orders in this expansion yields the regime of infinitely extended flat mirrors, marked by the variables $\tilde{\bm s}$.
Applying this regime to the mirror-self-interaction kernel defined in Eq.~\eqref{OperatorA}, we find the self-interaction of the infinite tangent plane
\begin{align}
    A_{\bm j}^{(\infty)}[\mu_{\bm j}](\tilde{\bm s})= \int_{\mathbb{R}^{\mathscr{q}}} \!\! \ddd^\mathscr{q}  \tilde{s}' G_{\bm j}(|\tilde{\bm s} - \tilde{\bm s}'|) \mu_{\bm j}(\tilde{\bm s}'),
    \label{InfA}
\end{align}
with the integration over the infinite (flat) mirror arcs.

We assume that the mirror is locally flat on the scale of the beam on the mirror, $\mathrm{w}_{\bm j}\ll R$, such that
\begin{align}
    \left|A_{\bm j}^{(\mathrm{bulk})}[\mu_{\bm j}](\tilde {\bm s})\right| \gg \left|A_{\bm j}^{(\mathrm{curv})}[\mu_{\bm j}](\tilde {\bm s})\right|,
\end{align}
and the curvature part of the self-interaction can be neglected.
Since the bulk part resembles a locally flat mirror, it follows from the self-interaction $A_{\bm j}^{(\infty)}$ of the infinite tangent plane by means of the projector~\eqref{PCases},
\begin{align}
    A_{\bm j}^{(\mathrm{bulk})}[\mu_{\bm j}] (\bm s)= \mathbf{P}A_{\bm j}^{(\infty)}[\mu_{\bm j}] (\tilde {\bm s}).
    \label{ABulkDef}
\end{align}
Without edges, $A_{\bm j}^{(\infty)}$ is translation invariant in the transverse coordinates. Fourier transforming the boundary potential $\mu_{\bm j}(\tilde{\bm s})$ to $\hat \mu_{\bm j}(\bm k_\perp)$, it thus acts as a multiplication,
\begin{align}
\hat A_{\bm j}^{(\infty)}[\hat \mu_{\bm j}](\bm k_\perp) = \frac{\ii}{2 \sqrt{\kappa_{\bm j}^2 - |\bm k_\perp|^2}} \hat \mu_{\bm j}(\bm k_\perp),
\label{ABulkFourier}
\end{align}
with the transverse wavevector $\bm k_\perp$. Note that the projector $\mathbf P$ breaks this translation invariance near the edges.

In the real space of $\tilde{\bm s}$, $\bm k_\perp$  maps to $-\ii\partial_{\tilde{\bm s}}$. For boundary potentials varying on the inverse length scale $\delta_{\bm j}(\tilde{\bm s})=|\partial_{\tilde{\bm s}}\mu_{\bm j}(\tilde{\bm s})|/|\mu_{\bm j}(\tilde{\bm s})|$, Eq.~\eqref{ABulkFourier} thus expands as
\begin{align}
\begin{split}
    A_{\bm j}^{(\infty)}[\mu_{\bm j}^{\vphantom{(0)}}](\tilde {\bm s}) = &\frac{\ii}{2 \kappa_{\bm j}}\left(1 - \frac{\partial_{\tilde {\bm s}}^2}{2 \kappa_{\bm j}^2} \right) \mu_{\bm j}(\tilde {\bm s})\\ 
    &+ \mathcal{O}\left(\frac{\delta_{\bm j}^4(\tilde {\bm s})}{\kappa_{\bm j}^5}\,\mu_{\bm j}(\tilde{\bm s}) \right).
    \end{split}
    \label{OpAExpansion}
\end{align}
In the paraxial regime, $\delta_{\bm j}(\tilde{\bm s})\ll|\kappa_{\bm j}|$, the Fourier spectrum of the boundary potential is concentrated at $|\bm k_\perp| \ll |\kappa_{\bm j}|$. The factor in Eq.~\eqref{ABulkFourier} is then approximately constant, and the self-interaction reduces at leading order to a multiplication,
\begin{align}
     A_{\bm j}^{(0)}[\mu_{\bm j}^{\vphantom{(0)}}](\tilde {\bm s}) \simeq \frac{\ii}{2\kappa_{\bm j}}\mu_{\bm j}(\tilde{\bm s}),
     \label{AApproxApp}
\end{align}
given by Eq.~\eqref{AApprox} in the main text.

\section{Paraxial limit of the scalar QNMs}
\label{AppParlimitPhi}

By means of the scalar mode reconstruction from the single layer potential of Eq.~\eqref{ModeSingleLayer}, we find for the scalar field modes emerging from the boundary potential of the left/right mirror, cf. Eq.~\eqref{PhiSuperposition}, when evaluated at the $\bm j$-th pole $\kappa_{\bm j}$ of the Green's tensor~\eqref{GreensTensor}
\begin{align}
    \phi_{\bm j}^{(\pm)}(\bm r)
    &=
    - \int_{\partial \Omega_\pm} \!\!\! \ddd^{\mathscr{q}}  s' \,
    G_{\bm j}(\bm r,\gamma_{\pm}(\bm s'))\,
    \mu_{\bm j}(\bm s')\,
    \label{PhiFullSymApp}
\end{align}
In the following we will show how the scalar Hermite-Gaussian/Laguerre Gaussian mode functions $\chi_{\bm j}^{(\pm)}(\bm r)$, cf. Eq.~\eqref{ChiMainText} in the main text, emerge from Eq.~\eqref{PhiFullSymApp}. Therefore, the expansion of Eq.~\eqref{PhiFullSymApp} to infinite mirror arcs is denoted with 
\begin{align}
    \chi_{\bm j}^{(\pm)} (\bm r) =     - \int_{\mathbb{R}^{\mathscr{q}}} \!\!\! \ddd^{\mathscr{q}} \tilde s' \,
    G_{\bm j}(\bm r,\gamma_{\pm}(\tilde{\bm s}'))\,
    \mu_{\bm j}(\tilde{\bm s}'),
    \label{XiAppScalar}
\end{align}
evaluated at the $\bm j$-th wavenumber $k_{\bm j}$ of the Hermite-Gaussian/Laguerre-Gaussian beam. Note that in the case of infinite mirror apertures these poles reduce to the real poles given by the wavenumbers of the Hermite Gaussian beam or the Laguerre Gaussian beam, depending on the dimension of the problem, as it is derived in App.~\ref{AppWaveNumberCorr1}.  

\subsection{2D case}
To elaborate the 2D case we define 
\begin{align}
    |\bm r-\gamma_\pm(s')|
    &\approx
    d_{\pm}(x)
    +
    \frac{(y-s')^2}{2d_\pm(x)}
    -
    \frac{s'^2}{2R}, 
    \label{ExpansionModeChap}
\end{align}
as the distance element in Eq.~\eqref{ScalarModeFull2D}, measured from the mirror $\partial\Omega_\pm$ in paraxial approximation.
Since the mirrors are located at \(x= \pm L/2\), the propagation distance from the mirror \(\partial\Omega_\pm\)
 to an arbitrary observation point \(x\in(-L/2,L/2)\) is
\begin{align}
    d_{\pm}(x)
    &=
    \frac{L}{2} \mp x.
\end{align}
Extending the mirrors over the whole $y$-axis, i.e. in the limit $\bm s\rightarrow \tilde{\bm s}$ when higher orders to $s'$ in Eq.~\eqref{ExpansionModeChap} become neglectable, and expanding the edge weights in Eq.~\eqref{PhiFullSymApp} yields for the scalar mode of Eq.~\eqref{XiAppScalar},
\begin{align}
    \chi_{{qm}}^{(\pm)}(x,y)
    =
    &\frac{
    \exp\left(\mathrm{i}\kappa_{qm}d_{\pm}(x)\right)
    }{
    \sqrt{2\pi \ii \kappa_{qm}d_{\pm}(x)}
    }
    \int_{\mathbb R}
    \mathrm{d}\tilde s'\,
    \exp\left[
    \mathrm{i}\kappa_{qm}
    \frac{(y-\tilde s')^2}{2d_{\pm}(x)}
    \right]\nonumber\\
    &\times 
     \exp\left[-
    \mathrm{i}\kappa_{qm}
    \frac{\tilde s'^2}{2R}
    \right]
    \mu_{{qm}}(\tilde s').
    \label{ScalarModeInt}
\end{align}
We define the partial fractional Fourier angle \(\alpha(x)\) by
\begin{align}
    \cot\alpha(x)
    &=
    \kappa_{qm}\mathrm{w}_{qm}^2
    \left(
    \frac{1}{d_{\pm}(x)}
    -
    \frac{1}{R}
    \right).
    \label{Eq.C5}
\end{align}
With Eq.~\eqref{MirrorWidth} this becomes
\begin{align}
    \cot\alpha(x)
    &=
    \frac{L}{\sin\theta}
    \left(
    \frac{1}{L/2\mp x}
    -
    \frac{1}{R}
    \right).
    \label{Eq.C6}
\end{align}
On top of that the \(x\)-dependent transverse scale \(w(x)\) is given by
\begin{align}
    w(x)
    &=
    \frac{d_{\pm}(x)}{\kappa_{qm}\mathrm{w}_{qm}\sin\alpha(x)}
    \label{Eq.C7}
\end{align}
Then we substitute in coordinates relative to the beam waist, i.e. $y = w(x) \xi$
such that the phase in Eq.~\eqref{ScalarModeInt} becomes
\begin{align}
    &\kappa_{qm}
    \left(
    \frac{(y-\tilde s')^2}{2d_{\pm}(x)}
    -
    \frac{\tilde s'^2}{2R}
    \right)\label{EqPhasePhi2DParaxial}\\
    =
    &\frac{1}{2\sin\alpha(x)}
    \left[
    \left(\xi^2+\eta^2\right)\cos\alpha(x)
    -
    2\xi\eta
    \right]
    +
    \frac{C(x)}{2}\xi^2\nonumber,
\end{align}
where
\begin{align}
    C(x)
    &=
    \frac{\kappa_{qm}w(x)^2}{d_{\pm}(x)}
    -
    \cot\alpha(x).
\end{align}
To not overload the notation we dropped the indexes $(q,m)$ and $(\pm)$ on the beam width $w(x)$, the Gouy phase $\theta$ and the phase contributions $C(x)$ and $\alpha(x)$.
By means of these functions, Eq.~\eqref{ScalarModeInt} yields for the scalar mode 
\begin{align}
    \chi_{{qm}}^{(\pm)}(x,w(x)\xi)
    =
    &\frac{
    \exp\left(\mathrm{i}\kappa_{qm}d_{\pm}(x)\right)\mathrm{w}_{qm}
    }{
    \sqrt{2\pi\ii  \kappa_{qm}d_{\pm}(x)}
    }
    \exp\left(
    \frac{\mathrm{i}}{2}C(x)\xi^2
    \right)\nonumber\\
    &\times
    \int_{\mathbb R}
    \mathrm{d}\eta\,
    K_{{qm}}^{(\pm)} (\eta, \xi) 
    \mu_{qm}(\eta),
    \label{EqFullIntegralScalar}
\end{align}
with the paraxial-integral kernel
\begin{align}
    K_{{qm}}^{(\pm)} (\eta, \xi) = \exp\left[
    \frac{\mathrm{i}}{2\sin\alpha(x)}
    \left(
    \left(\xi^2+\eta^2\right)\cos\alpha(x)
    -
    2\xi\eta
    \right)
    \right].
    \label{ParaxIntKernel}
\end{align}
Using the eigenvalue equation~\eqref{EigenValueEq}, we obtain
\begin{align}
    \chi_{{qm}}^{(\pm)}(x,w(x)\xi)
    =
            &\sqrt{
    \frac{L \sin \alpha(x)}{\kappa_{qm}^2 d_{\pm}(x) \sin \theta}
    }
    \exp\left(\mathrm{i}\kappa_{qm}d_{\pm}(x)\right)\nonumber\\
    &\times\exp\left(
    \frac{\mathrm{i}}{2}C(x)\xi^2
    \right)\label{GeneralMu}\\
    &\times\exp\left[
    -\mathrm{i}
    \left(m+\frac{1}{2}\right)
    \alpha(x)
    \right]
    \mu_{qm}^{(0)}(\xi),\nonumber
\end{align}
Defining the wavefront curvature \(\rho(x)\) by
\begin{align}
    \frac{C(x)}{w(x)^2}
    &=
    \frac{\kappa_{qm}}{\rho(x)}
\end{align}
and returning to physical variables, \(\xi=y/w(x)\), gives
\begin{align}
    \chi_{{qm}}^{(\pm)}(x,y)
    =
    &\sqrt{
    \frac{L \sin \alpha(x)}{\kappa_{qm}^2 d_{\pm}(x) \sin \theta}
    }\\
    &\times \exp\left[\mathrm{i}\kappa_{qm}d_{\pm}(x)\right]
    \exp\left[
    \frac{\mathrm{i}\kappa_{qm}y^2}{2\rho(x)}
    \right]\nonumber\\
    &\times\exp\left[
    -\mathrm{i}
    \left(m+\frac{1}{2}\right)
    \alpha(x)
    \right]
    \mu_{qm}^{(0)}\!\left(\frac{y}{w(x)}\right).\nonumber
\end{align}
The waist-centered parametrization is obtained by introducing the for each $(q,m)$ mode unique Rayleigh length
\begin{align}
    z_R
    &=
    \frac{L}{2\tan(\theta/2)}.
\end{align}
The waist scale is
\begin{align}
    w_0^2 =
     \lim_{x \rightarrow 0} w^2(x)=
    \frac{z_R}{\kappa_{qm}}
    =
    \frac{L}{2\kappa_{qm}\tan(\theta/2)}.
\end{align}
Then the \(x\)-dependent beam parameters are
\begin{align}
    w(x)
     =
    w_0
    \sqrt{
    1+
    \left(
    \frac{x}{z_R}
    \right)^2
    },
    \end{align}
    with
    \begin{align}
    \rho(x)
    &=
    x
    \left[
    1+
    \frac{z_R^2}{x^2}
    \right],
    &\alpha(x)
    =
    \frac{\theta}{2}
    +
    \arctan\left(
    \frac{x}{z_R}
    \right).
\end{align}
The constant term \(\theta/2\) in \(\alpha(x)\) can be absorbed into the overall
normalization. With these quantities at hand one can define the Gouy phase
\begin{align}
    \psi(x)
    &=
    \arctan\left(
    \frac{x}{z_R}
    \right),
\end{align}
such that the scalar Hermite-Gaussian mode can be brought to the familiar form
\begin{align}
    \chi_{qm}^{(\pm)}(x,y)
    =
    &\frac{\mathcal N_{qm}}{\sqrt{w(x)}}
    \exp\left[\mathrm{i}\kappa_{qm}x\right]
    \exp\left[
    \frac{\mathrm{i}\kappa_{qm}y^2}{2\rho(x)}
    \right]\\
    &\times
    \exp\left[
    -\mathrm{i}
    \left(m+\frac{1}{2}\right)
    \psi(x)
    \right]
    \mu_{qm}^{(0)}\!\left(\frac{y}{w(x)}\right)\nonumber,
\end{align}
with the normalization constant $\mathcal N_{qm}$. 
\subsection{3D case}

Due to the cylinder symmetry 
\begin{align}
\bm r = (r_\perp \cos(\varphi), r_\perp \sin(\varphi),z),
\end{align}
the distance element of Eq.~\eqref{DirichletPhi3D}, measured from the mirror $\partial\Omega_\pm$, yields in 3D 
\begin{align}
    &|\bm r- \gamma_\pm(s',\varphi')|\\ \approx &\,\,d_{\pm}(z) + \frac{r_\perp^2 + s'^2 - 2 r_\perp s' \cos(\varphi - \varphi')}{2 d_{\pm}(z)} - \frac{s'^2}{2 R},\nonumber
\end{align}
with $d_\pm(z) = L/2 \mp z$. When going to the infinite mirror regime, we find 
in terms of the dimensionless coordinates $\eta = s'/\mathrm{w}_{\bm j}$ and $\xi = r_\perp/w(z)$, the expression
\begin{align}
    &\kappa_{qp\ell} \left[\frac{r_\perp^2 + \tilde s'^2 - 2 r_\perp \tilde s' \cos(\varphi - \varphi')}{2 d_\pm(z)} - \frac{\tilde s'^2}{2 R} \right]\\
    =   &\frac{1}{2\sin\alpha(z)}
    \left[
    \left(\xi^2+\eta^2\right)\cos\alpha(z)
    -
    2\xi\eta \cos(\varphi -\varphi')
    \right]\nonumber\\
    &+
    \frac{C(z)}{2}\xi^2\nonumber,
\end{align}
analogously to Eq.~\eqref{EqPhasePhi2DParaxial}.
With this substitution, Eq.~\eqref{XiAppScalar} yields
\begin{align}
    &\chi_{{qp\ell}}^{(\pm)}(w(z)\xi,\varphi,z)    \label{EqFullIntegralScalar3D}\\
    =&-
    \frac{\kappa_{qp\ell}
    \exp\left(\mathrm{i}\kappa_{qp\ell}d_\pm(z)\right)\mathrm{w}_{\bm j}^2
    }{
    2\pi\ii d_\pm(z)
    } \exp\left(
    \frac{\mathrm{i}}{2}C(z)\xi^2
    \right)\nonumber\\
    &\times
    \int_0^\infty\mathrm{d}\eta \int_0^{2\pi} d \varphi'
    \, \eta \,
    K_{qp\ell}^{(\pm)} (\xi,\varphi,\eta,\varphi') 
    \mu_{qp\ell}^{(0)}(\eta,\varphi'),\nonumber
\end{align}
where we defined the Kernel for the 3D case
\begin{align}
    &K_{qp\ell}^{(\pm)}(\xi,\varphi,\eta,\varphi')\\ 
    = & \,\exp \left\{\!\frac{\ii}{2\sin\alpha(z)}
    \left[
    \left(\xi^2+\eta^2\right)\cos\alpha(z)
    \!-\!
    2\xi\eta \cos(\varphi -\varphi')
    \right] \!\! \right\}\nonumber
\end{align}
This Kernel is in general identified with the Fresnel propagator.
By means of the eigenvalues equation~\eqref{RoundTripOp2} of the one-pass operator in the paraxial regime, Eq.~\eqref{EqFullIntegralScalar3D} reduces to \begin{align}
    \chi_{qp \ell}^{(\pm)}(r_\perp,\varphi,z)
    =
    &\frac{\mathcal N_{qp\ell}}{w(z)}
    \exp\left(\mathrm{i}\kappa_{qp\ell}z\right)
    \exp\left[
    \frac{\mathrm{i}\kappa_{qp\ell}r_\perp^2}{2\rho(z)}
    \right]\nonumber\\
    &\times
    \exp\left[
    -\mathrm{i}
    \left(2p+|\ell|+1\right)
    \psi(z)
    \right]\nonumber\\
    &\times
    \mu_{qp\ell}^{(0)}\!\left(\frac{r_\perp}{w(z)},\varphi\right),
\end{align}
with the normalization constant $\mathcal N_{qp\ell}$. 

\section{Finite Mirror corrections}
\label{AppFiniteMirrorCorr}

In the following we derive the corrections occurring due to finite mirrors on top of the paraxial solutions for the poles and scalar QNMs presented in Sec.~\ref{EffModel}. These corrections are obtained by projection of the one-pass operator in the paraxial regime presented in the main text.

\subsection{Corrections to the paraxial wavenumbers}

\label{AppWaveNumberCorrections}

In the following we derive the explicit wavenumber corrections for the 2D case presented in Eq.~\eqref{2DCorrectionsMain} in the main text.

\subsubsection{2D clipping loss}

\label{AppClippinglossintegral}

For the fundamental Gaussian mode we find by means of Eq.~\eqref{Hermite} for the single layer potential on the mirrors 
\begin{align}
    \mu_{q0}^{(0)}(\eta) = \frac{e^{-\eta^2/2}}{\mathrm{w}_{q0}^{1/2}\pi^{1/4}},
    \label{FundamentalGuassianPotential}
\end{align}
With this potential we find for the integral in Eq.~\eqref{DelK} for the fundamental Gaussian mode
\begin{align}
    I_{q0}
    &=
    \int_{|\bm s|>a}\!\!\! \ddd s \,\,
    \frac{1}{\sqrt{\pi \mathrm{w}_{q0}^2}}\,
    \exp\left(-\frac{s^2}{\mathrm{w}_{q0}^2}\right)
     =
    \operatorname{erfc}
    \left(
    \frac{a}{\mathrm{w}_{q0}}
    \right).
\end{align}
For modes of higher order in $m$, we define
\begin{align}
    X_{qm}
    &=
    \frac{a}{\mathrm{w}_{qm}} .
\end{align}
The integral of the normalized density is then
\begin{align}
    I_{qm}
    &=
    \int_{|\bm s|>a} \!\dd s\,\mu_{qm}(s)^2 .
    \label{II2D}
\end{align}
With
\begin{align}
    \xi
    &=
    \frac{s}{\mathrm{w}_{q0}},
    \qquad
    \dd s
    =
    \mathrm{w}_{q0}\,\dd \xi ,
\end{align}
one obtains
\begin{align}
    \begin{split}
    I_{qm}
    &=
    \frac{1}{2^m m!\sqrt{\pi}}
    \int_{|\xi|>X_{qm}} \!\dd \xi\,
    H_m(\xi)^2
    \exp(-\xi^2)
    \\
    &=
    \frac{2}{2^m m!\sqrt{\pi}}
    \int_{X_{qm}}^\infty \!\dd \xi\,
    H_m(\xi)^2
    \exp(-\xi^2) .
    \end{split}
\end{align}
Writing this sum in a finite sum gives Eq.~\eqref{IMain2D} in the main text. 
For the first transverse modes this yields
\begin{align}
\begin{split}
    I_{q0}
    &=
    \operatorname{erfc}(X_{q0}),
    \\
    I_{q1}
    &=
    \operatorname{erfc}(X_{q1})
    +
    \frac{2X_{q1}}{\sqrt{\pi}}
    \exp(-X_{q1}^2),
    \\
    I_{q2}
    &=
    \operatorname{erfc}(X_{q2})
    +
    \frac{2X_{q2}^3+X_{q2}}{\sqrt{\pi}}
    \exp(-X_{q2}^2),
    \\
    I_{q3}
    &=
    \operatorname{erfc}(X_{q3})
    +
    \frac{
    4X_{q3}^5
    -
    2X_{q3}^3
    +
    6X_{q3}
    }{
    3\sqrt{\pi}
    }
    \exp(-X_{q3}^2).
    \end{split}
\end{align}

These expressions are obtained by expanding \(H_m(\xi)^2\) as a polynomial and integrating term by term against the Gaussian weight \(\exp(-\xi^2)\). For large apertures,
\begin{align}
    X_{qm}
    &\gg 1 ,
\end{align}
the leading order asymptotics is 
\begin{align}
    I_{qm}
    &\sim
    \frac{2^m}{m!\sqrt{\pi}}
    X_{qm}^{2m-1}
    \exp(-X_{qm}^2).
\end{align}
Hence higher transverse modes have the same exponential suppression, but with a larger polynomial prefactor.

For the term $S_{qm}$ quadratic in $\mathbf Q$, cf.\ Eq.~\eqref{OpExpansionDUMain}, we expand the clipped tail $\mathbf Q[\mu^{(0)}_{qm}]$
in the infinite-aperture basis at the same target wavenumber, yielding in the Hermite-Gaussian basis
\begin{align}
    \mathbf Q\left[\mu_{qm}^{(0)}\right](\xi)
    =
    \sum_{\nu=0}^{\infty}
    \mathscr{C}_{q\nu}^ {(m)}
    \mu_{q \nu}^{(0)}(\xi),
    \label{Eq.ClippedTailExpansion}
\end{align}
where all functions $\mu_{qm}^{(0)}$ are to be evaluated at the same target wavenumber index, and thus the same dimensionless coordinate $\xi = \tilde s/\mathrm{w}_{qm}$ 
throughout the expansion. The expansion coefficients are, analogously to Eq.~\eqref{II2D}, determined to
\begin{align}
      \mathscr{C}_{q\nu}^ {(m)}  =
    \frac{1 + (-1)^{\nu +m}}{\sqrt{2^{\nu+m}\nu!m!\pi}}
    \int_{X_{qm}}^\infty \!\!\ddd \xi\,
    H_\nu(\xi)H_m(\xi)
    \exp(-\xi^2),
\end{align}
and accordingly $\mathscr C_{qm}^{(m)}= I_{qm}$. Here we already used \mbox{$H_\nu (\xi) = (-1)^\nu H_{\nu}(-\xi)$}  yielding the parity prefactor of $1 + (-1)^{\nu +m}$ when restricting the integration to $\xi >0$.

By means of the eigenvalue equation~\eqref{RoundTripOp2} the paraxial one-pass operator at the target wavenumber satisfies $U^{(0)}_{qm}\mu^{(0)}_{q\nu}=(-1)^q e^{-\ii(\nu-m)\theta}\mu^{(0)}_{q\nu}$, such that the expansion Eq.~\eqref{Eq.ClippedTailExpansion} yields
\begin{align}
     U^{(0)}_{qm} \mathbf Q\left[\mu_{qm}^{(0)}\right](\xi)
    =
    (-1)^q \sum_{\nu = 0}^\infty
 \mathscr{C}_{q \nu}^{(m)}    e^{-\mathrm{i}(\nu-m)\theta}
    \mu^{(0)}_{q\nu}(\xi).
    \label{Eq.U0LGDiagonal}
\end{align}
The phase $e^{-\mathrm{i}(\nu-m)\theta}$ is the relative Gouy phase per pass between the modes $\nu$ and $m$. Since $\mathbf Q$ is a symmetric projector, $\mathbf Q^2=\mathbf Q$, and the $\mu^{(0)}_{q\nu}$ are orthonormal, we define
\begin{align}
    \begin{split}
    S_{\bm j}&=(-1)^q\big\langle\mu^{(0)}_{\bm j},\mathbf QU^{(0)}_{\bm j}\mathbf Q\big[\mu^{(0)}_{\bm j}\big]\big\rangle\\&=(-1)^q\big\langle\mathbf Q\mu^{(0)}_{\bm j},U^{(0)}_{\bm j}\mathbf Q\big[\mu^{(0)}_{\bm j}\big]\big\rangle,
    \end{split}
    \label{Rqm}
\end{align}
cf. Eq.~\eqref{OpExpansionDUMain}.
With Eq.~\eqref{Eq.U0LGDiagonal}, we find the sum representation
\begin{align}
    S_{qm}
    \simeq
    \sum_{\nu=0}^{\infty}
    e^{-
        \mathrm{i}(\nu-m)\theta}
    \left|
        \mathscr C_{q\nu}^{(m)}
    \right|^2 ,
    \label{Eq.rqmSeries2D}
\end{align}
and especially for the fundamental Gaussian modes this reduces to 
\begin{align}
    S_{q0}
    =\,
    &\operatorname{erfc}^2(X_{q0})
    +
    \exp(-2X_{q0}^2)    \label{Eq.rq0Hermite}\\
    &\times
    \sum_{\nu=1}^{\infty}
    \exp(-\mathrm{i}\nu\theta)
    \frac{
        \left[1+(-1)^\nu\right]^2
    }{
        2^\nu\nu!\pi
    }
    H_{\nu-1}^2(X_{q0}).\nonumber
\end{align}

\subsubsection{3D clipping loss}

In the 3D case, we obtain 
\begin{align}
    I_{qp\ell}
    =
    \frac{2p!}{(p+|\ell|)!}
    \int_{X_{qp\ell}}^\infty \!\!\ddd \xi\,
    \xi^{2|\ell|+1} e^{-\xi^2}
    \left[
        L_p^{|\ell|}(\xi^2)
    \right]^2,
    \label{Eq.IqplIntegral}
\end{align}
from Eq.~\eqref{DelK} of the main text, when integrating over $\varphi$.
Equivalently, by expanding the associated Laguerre polynomials, this can be
written as the finite sum over the upper incomplete Gamma function presented in Eq.~\eqref{IMain3D} in the main text.
Analogously to Eq.~\eqref{Eq.ClippedTailExpansion} in the 2D case we expand the clipped tail in the infinite-aperture basis at the same target wavenumber, yielding in the Laguerre-Gaussian basis
\begin{align}
    \mathbf Q\left[\mu_{qp\ell}^{(0)}\right](\xi,\varphi)
    =
    \sum_{\nu=0}^{\infty}
    \mathscr{C}_{q\nu p}^{(\ell)}
    \mu_{q\nu\ell}^{(0)}(\xi,\varphi),
    \label{Eq.ClippedTailExpansionSimplify}
\end{align}
where all functions $\mu_{\bm j}^{(0)}(\bm s)$ are to be evaluated at the same target wavenumber index, and thus the same dimensionless coordinate $\xi = s/\mathrm{w}_{qp\ell}$ 
throughout the expansion.
The expansion coefficients are then
\begin{align}
\begin{split}
    \mathscr{C}_{q\nu p}^{(\ell)} \!
    =\, &2
    \sqrt{
        \frac{p!\nu!}{(p+|\ell|)!(\nu+|\ell|)!}
    }\\
    &\times\int_{X_{qp\ell}}^\infty \!\!\!\!\ddd \xi\,
    \xi^{2|\ell|+1} e^{-\xi^2}\!
    L_{\nu}^{|\ell|}(\xi^2) L_p^{|\ell|}(\xi^2),
    \end{split}
    \label{Eq.Cqnupl}
\end{align}
with $\mathscr C_{qpp}^{(\ell)} = I_{qp\ell}$.
By means of Eqs.~\eqref{Eq.ClippedTailExpansionSimplify} and~\eqref{Rqm}, we find
\begin{align}
    S_{qp\ell}
    \simeq
    \sum_{\nu=0}^{\infty}
    e^{-2\mathrm{i}(\nu-p)\theta}
    \left|
        \mathscr{C}_{q\nu p}^{(\ell)}
    \right|^2 .
    \label{Eq.rqplSeries}
\end{align}
For the axisymmetric sector $\ell=0$, this becomes
\begin{align}
    S_{qp0}
    =
    \sum_{\nu=0}^{\infty}
    e^{-2\mathrm{i}(\nu-p)\theta}
    \left|
        \mathscr{C}_{q\nu p}^{(0)}
    \right|^2 .
    \label{Eq.rqp0Series}
\end{align}
For the fundamental Gaussian modes with $p=0$, $\ell=0$, the coefficients reduce to
\begin{align}
    \mathscr{C}_{q\nu0}^{(0)}
    = 2
    \int_{X_{q00}}^\infty \ddd \xi \,
    \xi \,e^{-\xi^2}L_{\nu}(\xi^2).
    \label{Eq.Cqnu00Integral}
\end{align}
Thus
\begin{align}
    \mathscr{C}_{q00}^{(0)}
    =
    e^{-X_{q00}^2},
    \label{Eq.Cq000}
\end{align}
and for $\nu\geq1$
\begin{align}
    \mathscr{C}_{q\nu0}^{(0)}
    =
    e^{-X_{q00}^2}
    \left[
        L_{\nu}(X_{q00}^2)
        -
        L_{\nu-1}(X_{q00}^2)
    \right].
    \label{Eq.Cqnu00}
\end{align}
Inserting Eqs.~\eqref{Eq.Cq000} and~\eqref{Eq.Cqnu00} into Eq.~\eqref{Eq.rqp0Series} yields 
\begin{align}
    S_{q00}
    = & e^{-2X_{q00}^2}\sum_{\nu=1}^{\infty}
        e^{-2\mathrm{i}\nu\theta}
        \left(
            L_{\nu}(X_{q00}^2)
            -
            L_{\nu-1}(X_{q00}^2)
        \right)^2\nonumber\\
            &+
            e^{-2X_{q00}^2}.
    \label{Eq.rq00}
\end{align}

\subsection{Corrections to the paraxial scalar QNMs}

\label{AppCorrParaxialScalarComp}

The corrections to the scalar QNMs $\Delta \chi_{\bm j}(\bm r)$, defined in Eq.~\eqref{DeltaChiMainText},are in both, the 2D Hermite-Gaussian and the 3D Laguerre-Gaussian case, governed by two functions defined in Eq.~\eqref{VWHelperEqs} in the main text.

\subsubsection{2D case}

Finite mirror corrections for the scalar mode are given by projecting on the finite mirror single layer potential.
Applying this projection to Eq.~\eqref{EqFullIntegralScalar}, yields
\begin{align}
\begin{split}
    &\chi_{qm}^{(\pm)}(x,w(x)\xi) + \Delta \chi_{qm}^{(\pm)}(x,w(x)\xi)\\
    =
    &\frac{
    \exp\left(\mathrm{i}\kappa_{qm}d_{\pm}(x)\right)\mathrm{w}_{qm}
    }{
    \sqrt{2\pi\ii  \kappa_{qm}d_{\pm}(x)}
    }
    \exp\left(
    \frac{\mathrm{i}}{2}C(x)\xi^2
    \right)\\
    &\times 
    \int_{|\eta| < X_{qm}}
    \!\!\!\!\!\!\mathrm{d}\eta\,
    K_{qm}^{(\pm)} (\eta, \xi) 
    \mu_{qm}^{(0)}(\eta),
    \end{split}
    \label{EqMirrorIntegralScalarFull}
\end{align}
with the integration restricted over the finite mirrors which is equivalent to the condition $|\bm s|<a$.
Inserting Eq.~\eqref{EqFullIntegralScalar} in Eq.~\eqref{EqMirrorIntegralScalarFull} yields for the finite mirror corrections of Eq.~\eqref{DeltaChiMainText} in the main text for the 2D paraxial resonator
\begin{align}
\begin{split}
    &\Delta \chi_{qm}^{(\pm)}(x,w(x)\xi)\\
    = - 
    &\frac{
    \exp\left(\mathrm{i}\kappa_{qm}d_{\pm}(x)\right)\mathrm{w}_{qm}
    }{
    \sqrt{2\pi\ii  \kappa_{qm}d_{\pm}(x)}
    }
    \exp\left(
    \frac{\mathrm{i}}{2}C(x)\xi^2
    \right)\\
    &\times \int_{|\eta| > X_{qm}}
    \!\!\!\!\!\!\mathrm{d}\eta\,
    K_{qm}^{(\pm)} (\xi,\eta) 
    \mu_{qm}^{(0)}(\eta).
    \end{split}
    \label{EqMirrorIntegralScalarModeCorr}
\end{align}
For the fundamental Gaussian mode we find by means of the kernel~\eqref{ParaxIntKernel} and the single layer potential~\eqref{FundamentalGuassianPotential} the expression
\begin{align}
\begin{split}
    &K_{q0}^{(\pm)} (\xi,\eta)\mu_{q0}^{(0)} (\eta)\\ = &\mathrm{w}_{q0}^{-1/2}\pi^{-1/4} \exp \left[\frac{\ii}{2} \xi^2 \cot \alpha(x) \right]\\
    &\times \exp\left[- \mathcal{V}_{q0}^{(\pm)}(x) \eta^2 -\ii \mathcal{W}_{q0}^{(\pm)}(w(x)\xi,x) \eta\right],
    \end{split}
\end{align}
where we defined, cf. Eq.~\eqref{VWHelperEqs} in the main text, for the 2D paraxial cavity
\begin{align}
    \mathcal{V}_{q0}^{(\pm)}(x) &= \frac{1}{2} \left[1 - \ii \kappa_{q0}\mathrm{w}_{q0}^2 \left(\frac{1}{d_\pm(x)} - \frac{1}{R} \right) \right],\nonumber\\
    \mathcal{W}_{q0}^{(\pm)}(w(x) \xi ,x) &= \frac{\kappa_{q0} \mathrm{w}_{q0} w(x)}{d_\pm(x)} \xi ,
    \label{VWHelperEqs2DApp}
\end{align}
Likewise, the integral in Eq.~\eqref{EqMirrorIntegralScalarFull} can be evaluated analytically, 
\begin{align}
\begin{split}
    &\quad\int_{|\eta| < X_{q0}}
    \mathrm{d}\eta\,
    K_{q0}^{(\pm)} (\xi,\eta) 
    \mu_{q0}^{(0)}(\eta)\\ 
    &= \frac{\pi^{1/4}}{2 \sqrt{\mathrm{w}_{q0}\mathcal{V}_{q0}^{(\pm)}(x)}} \exp \left[ - \frac{{\mathcal{W}_{q0}^{\pm}}^2(w(x)\xi,x)}{4 \mathcal{V}_{q0}^{(\pm)}(x)} \right]\\  &\quad \times \exp \left[\frac{\ii}{2} \xi^2 \cot \alpha(x) \right]\\
    &\quad\times \left[ \mathrm{erfc} \left(  \frac{R \epsilon \sqrt{\mathcal{V}_{q0}^{(\pm)} (x)}}{2 \mathrm{w}_{q0}} + \ii \frac{\mathcal{W}_{q0}^{(\pm)}(w(x)\xi,x)}{2 \sqrt{\mathcal{V}_{q0}^{(\pm)}(x)}}\right)\right.\\ 
    & \quad\left.+ \mathrm{erfc} \left( \frac{R \epsilon \sqrt{\mathcal{V}_{q0}^{(\pm)} (x)}}{2\mathrm{w}_{q0}} - \ii \frac{\mathcal{W}_{q0}^{(\pm)}(w(x)\xi,x)}{2 \sqrt{\mathcal{V}_{q0}^{(\pm)}(x)}}\right)  \right].
    \end{split}
    \label{IntKpmMu0}
\end{align}
Since the Gaussian in $\mu_{qm}^{(0)}(\xi)$ of Eq.~\eqref{GeneralMu} can be again expressed via
\begin{align}
\begin{split}
    \exp\left( -\frac{\xi^2}{2}\right) =  &\exp \left[ \frac{-{\mathcal{W}_{q0}^{\pm}}^2(w(x)\xi,x)}{4 \mathcal{V}_{q0}^{(\pm)}(x)} \right]\\ 
    &\times\exp \left[\frac{\ii}{2} \xi^2 \cot \alpha(x) \right],
    \end{split}
\end{align}
and the identities 
\begin{subequations}
\begin{align}
    2 \ii \mathcal{V}_{q0}^{(\pm)}(x) &= \cot\alpha(x) + \ii = \frac{e^{\ii \alpha(x)}}{\sin \alpha(x)},\\
    \mathcal{W}_{q0}^{(\pm)}(w(x) \xi ,x) &= \frac{\xi}{\sin \alpha (x)}
\end{align}
\end{subequations}
reproducing the Gouy phase, we find for the correction of the scalar mode~\eqref{EqMirrorIntegralScalarModeCorr}, by using $\mathbf{P} = \mathbf{1} - \mathbf{Q}$, a solution of the form
\begin{align}
    \Delta \chi_{q0}^{(\pm)} (\bm r) = \Upsilon_{q0}^{(\pm)} (\bm r) \chi_{q0}^{(\pm)} (\bm r) ,
\end{align}
with the function 

\begin{align}
\begin{split}
    \Upsilon_{q0}^{(\pm)} (\bm r) = &-\frac{1}{2}\left[ \mathrm{erfc} \left(  \frac{a\sqrt{\mathcal{V}_{q0}^{(\pm)} (x)}}{\mathrm{w}_{q0}} - \frac{\mathcal{W}_{q0}^{(\pm)}(w(x)\xi,x)}{2 \sqrt{\mathcal{V}_{q0}^{(\pm)}(x)}}\right)\right.\\ &+ \left.\mathrm{erfc} \left( \frac{a\sqrt{\mathcal{V}_{q0}^{(\pm)} (x)}}{\mathrm{w}_{q0}} + \frac{\mathcal{W}_{q0}^{(\pm)}(w(x)\xi,x)}{2 \sqrt{\mathcal{V}_{q0}^{(\pm)}(x)}}\right)  \right],
    \end{split}
\end{align}
presented in Eq.~\eqref{VW2} in the main text. With the single-layer potential~\eqref{GeneralMu} including also \mbox{$m>0$}, we find 
\begin{align}
\begin{split}
    &K_{qm}^{(\pm)} (\xi,\eta) \mu_{qm}^{(0)}(\eta)\\ 
    = &\frac{\pi^{-1/4}}{\sqrt{2^m m! \mathrm{w}_{qm}}} \exp \left[\frac{\ii}{2} \xi^2 \cot \alpha(x) \right]H_m (\eta)\\ 
    &\times \exp\left[- \mathcal{V}_{qm}^{(\pm)}(x) \eta^2 -\ii \mathcal{W}_{qm}^{(\pm)}(w(x)\xi,y) \eta\right],
    \end{split}
\end{align}
For the Hermite polynomials we use the generating function
\begin{align}
    H_m(\eta) = \partial_\beta^m \exp( 2 \eta \beta - \beta^2)\Big|_{\beta = 0},
\end{align}
yielding the integral
\begin{widetext}
\begin{align}
\begin{split}
    &\quad\int_{|\eta| < \eta_\kk} \!\!\!\!\!\!\!\!\!
    \mathrm{d}\eta\,
    K_{qm}^{(\pm)} (\xi,\eta) 
    \mu_{qm}^{(0)}(\eta)\\ &= \!\frac{\pi^{1/4}}{2 \sqrt{2^m m! \mathrm{w}_{\bm j}\mathcal{V}_{qm}^{(\pm)}(x)}} \exp \left[\frac{\ii}{2} \xi^2 \cot \alpha(x) \right] \partial_\beta^m \left\{ \exp(-\beta^2) \exp \left[ \frac{(2 \beta - \ii \mathcal{W}_{qm}^{(\pm)}(w(x)\xi,x) )^2}{4 \mathcal{V}_{qm}^{(\pm)}(x)} \right]\right.  
    \\
    &\quad\times \left.\left[ \mathrm{erf} \left( \!\!\sqrt{\mathcal{V}_{qm}^{(\pm)} (x)} \eta_{qm} +\ii \frac{\mathcal{W}_{qm}^{(\pm)}(w(x)\xi,x) + 2\beta}{2 \sqrt{\mathcal{V}_{qm}^{(\pm)}(x)}}\!\right) + \mathrm{erf} \left(\!\! \sqrt{\mathcal{V}_{qm}^{(\pm)} (x)} \eta_{qm} - \ii \frac{\mathcal{W}_{qm}^{(\pm)}(w(x)\xi,x) + 2\beta}{2 \sqrt{\mathcal{V}_{qm}^{(\pm)}(x)}}\!\right)\!  \right] \! \right\} \!\Bigg|_{\beta = 0}\\
    &= \partial_\beta^m \mathcal{G}_{qm}(\bm r,\beta) \Big|_{\beta =0},
    \end{split}
    \label{LongIntKpmMu0}
\end{align}
\end{widetext}
where we defined the generator $\mathcal{G}_{qm}(\bm r,\beta)$.
Conclusively, we obtain for the scalar mode with finite mirror corrections in the 2D case
\begin{align}
\begin{split}
     &\chi_{qm} (\bm r) + \Delta \chi_{qm}(\bm r)\\
     = &\frac{\mathrm{w}_{qm}}{\sqrt{2 \pi \ii k d_{\pm}(x)}} \exp \left[\ii \kk d_{\pm}(x)\right] \exp \left[\frac{\ii \kk y^2}{2 \rho(x)}\right]\\&\times\partial_\beta^m \mathcal{G}_{qm}(\bm r,\beta) \Big|_{\beta =0},
    \end{split}
\end{align}
for $\bm r =(x,y)$.
Thus, for the fundamental Gaussian mode $(q,m)=(q,0)$, the finite-mirror correction can be expressed as an analytic amplitude factor multiplying the infinite-mirror solution, whereas this is not possible for higher-order (non-fundamental) modes.

\subsubsection{3D case}

In the 3D domain, Eq.~\eqref{EqFullIntegralScalar3D} yields for the correction $\Delta \chi_{\bm j}$, i.e. Eq.~\eqref{DeltaChiMainText} in the main text, when projecting on the finite mirror domain
    \begin{align}
    &\Delta\chi_{{qp\ell}}^{(\pm)}(w(z)\xi,\varphi,z)    \label{EqFullIntegralScalar3DFinite}\\
    =&
    \frac{\kappa_{qp\ell}
    \exp\left(\mathrm{i}\kappa_{qp\ell}d_\pm(z)\right)
    }{
    2\pi\ii d_\pm(z)
    } \exp\left(
    \frac{\mathrm{i}}{2}C(z)\xi^2
    \right)\nonumber\\
    &\times
    \int_{X_{qp\ell}}^\infty\mathrm{d}\eta \int_0^{2\pi} \mathrm{d} \varphi'
    \, \eta \,
    K_{{qp\ell}}^{(\pm)} (\xi,\varphi,\eta,\varphi') 
    \mu_{qp\ell}^{(0)}(\eta,\varphi'),\nonumber
\end{align}
with $X_{qp\ell} = a/\mathrm{w}_{qp\ell}$.
In the 3D case we will focus on the fundamental Gaussian case, i.e. $(q,p,\ell) = (q,0,0)$, as for the non fundamental Gaussian case the symmetry of the integrand in Eq.~\eqref{EqFullIntegralScalar3DFinite} becomes in general more complex, obscuring further analytic approximations.
For the fundamental Gaussian mode the kernel and the boundary potential are symmetric in $\varphi$ and $\varphi'$. We use the integral representation 
\begin{align}
    \int_0^{2 \pi} \!\! \ddd \varphi' \, \exp\left[- \ii f(\xi,z) \eta \cos (\varphi - \varphi')\right] = 2 \pi J_0(f(\xi,z) \eta),
    \label{BesselIndentity}
\end{align}
with a function $f(\xi,z)$ not depending on $\varphi'$ and the zeroth order Bessel function $J_0$.
Therefore, we find by means of Eq.~\eqref{VWHelperEqs} in the main text, which for the 3D paraxial cavity reads
\begin{align}
    \mathcal{V}_{q00}^{(\pm)}(z) &= \frac{1}{2} \left[1 - \ii \kappa_{q00}\mathrm{w}_{q00}^2 \left(\frac{1}{d_\pm(z)} - \frac{1}{R} \right) \right],\nonumber\\
    \mathcal{W}_{q00}^{(\pm)}(w(z) \xi ,z) &= \frac{\kappa_{q00} \mathrm{w}_{q00} w(z)}{d_\pm(z)} \xi ,
    \label{VWHelperEqs3DApp}
\end{align}
for the correction of the scalar QNMs 
\begin{align}
\begin{split}
        &\Delta\chi_{{q00}}^{(\pm)}(w(z)\xi,\varphi,z) \\
    =&
    \frac{\kappa_{q00}
    \exp\left(\mathrm{i}\kappa_{q00}d_\pm(z)\right)
    }{
    \ii \sqrt{\pi} d_\pm(z)
    } \exp\left(
    \frac{\mathrm{i}}{2}C(z)\xi^2
    \right)\\
    &\times
    \int_{X_{q00}}^\infty \ddd
    \eta \,\eta \, \exp \left( -\mathcal{V}_{q00}^{(\pm)}(z) \eta^2\right) J_0 \left(\mathcal{W}_{q00}^{(\pm)}(w(z)\xi,z) \eta \right).
    \end{split}
    \label{EqFullIntegralScalar3DFiniteAngInt}
\end{align}
This integral over $\eta$ can in general not be given as a closed analytic amplitude, as found for the 2D analog in Eq.~\eqref{IntKpmMu0}. Nevertheless, via Eq.~\eqref{EqFullIntegralScalar3DFiniteAngInt} the scalar QNMs of the finite mirrors description can be obtained from the scalar QNM of the infinite mirror problem via 
\begin{align}
    \chi_{q00}^{(\pm)} (\bm r) + \Delta \chi_{q00}^{(\pm)}(\bm r)  = \left[1  + \Upsilon_{q00}^{(\pm)} (\bm r) \right] \chi_{q00}^{(\pm)}(\bm r),
    \label{DumbDecomp}
\end{align}
with the correction amplitude, i.e.\ the negative ratio of clipping of the scalar QNMs,
\begin{align}
    \begin{split}
    &\quad\Upsilon_{q00}^{(\pm)} (\bm r)\\
     &= -\frac{ \int_{X_{q00}}^\infty \ddd
    \eta \,\eta \, \exp \left( -\mathcal{V}_{q00}^{(\pm)}(z) \eta^2\right) J_0 \left(\mathcal{W}_{q00}^{(\pm)}(r_\perp,z) \eta \right)}{ \int_{0}^\infty \ddd
    \eta \,\eta \, \exp \left( -\mathcal{V}_{q00}^{(\pm)}(z) \eta^2\right) J_0 \left(\mathcal{W}_{q00}^{(\pm)}(r_\perp,z) \eta \right)}\\
    &= -2 \mathcal{V}_{q00}^{(\pm)}(z) 
    \exp\left( \frac{\mathcal{W}_{q00}^{(\pm)}(r_\perp,z)^2}{4 \mathcal{V}_{q00}^{(\pm)}(z)} \right) \\
    &\quad \times\int_{X_{q00}}^\infty \ddd
    \eta \,\eta \, \exp \left( -\mathcal{V}_{q00}^{(\pm)}(z) \eta^2\right) J_0 \left(\mathcal{W}_{q00}^{(\pm)}(r_\perp,z) \eta \right),
    \end{split}
\end{align}
with $\bm r = (r_\perp,z)$, as given in Eq.~\eqref{IntegralLaguerreGaussCorr} in the main text. This function can also be expressed in terms of the Marcum $Q$-function~\cite{Marcum}.
Due to the paraxial regime, the correction amplitude can be expanded near the optical axis via
\begin{align}
\begin{split}
    \Upsilon_{q00}^{(\pm)}(\bm r) \simeq \,\,&-\exp \left( -\mathcal{V}_{q00}^{(\pm)}(z) X_{q00}^2\right)\\  
    &\times \left[1 - \frac{X_{q00}^2}{4} \mathcal{W}_{q00}^{(\pm)}(r_\perp,z)^2\right],
    \end{split}
    \label{ExprQ00App}
\end{align}
given in Eq.~\eqref{ExprQ00} in the main text,
with the next term in the expansion being of the order \mbox{$ \mathcal{O}[(\kappa_{q00} R \epsilon r_\perp/(2 d_\pm(z)))^4]$}. On the optical axis, expression~\eqref{ExprQ00App} reduces to its first term,
\begin{align}
    \Upsilon_{q00}^{(\pm)}(\bm r) =  -\exp \left( -\mathcal{V}_{q00}^{(\pm)}(z) X_{q00}^2\right).
\end{align}

\subsubsection{Beyond the finite mirror correction}
\label{AppBeyondClipping}

In the following we derive the corrections $\Xi_{\bm j}^{(\pm)}(\bm r)$, cf. Eq.~\eqref{ModeFuncXi}, discussed in Sec.~\ref{BeyondCorr} in the main text. We start by inserting Eq.~\eqref{3ChebExpXi} into Eq.~\eqref{a1a2Cond}. This yields the coefficient-matrix equation 
\begin{align}
    \begin{pmatrix}
        C_{11} & C_{12}\\
        C_{12} & C_{22}
    \end{pmatrix}
    \begin{pmatrix}
        \Delta b_{\bm j,2}\\
        \Delta b_{\bm j,4}
    \end{pmatrix}
    &=
    -
    \begin{pmatrix}
        d_1\\
        d_2
    \end{pmatrix}.
\end{align}
and thus 
\begin{subequations}
\begin{align}
    \Delta b_{\bm j,2} &= - \frac{C_{22} d_1 - C_{12} d_2}{C_{11}C_{22}- C_{21}C_{12}},\\
    \Delta b_{\bm j,4} &= - \frac{C_{11} d_2 - C_{21} d_1}{C_{11}C_{22}- C_{21}C_{12}},
\end{align}
\end{subequations}
With the definition of $\psi_{\bm j,l}$, cf. Eq.~\eqref{FuncPsiCoeffR} in the main text, these coefficients can be determined for the fundamental Gaussian modes via the scalar products
\begin{align}
    C_{il}
    &= \int_{0}^1 \mathrm{d}u \int_{0}^1 \mathrm{d}u' \psi_i(u)
        Y^{(\mathrm{bulk})}_{q00}(u,u')\psi_l(u')
    \\
    d_i
    &=
    \int_{0}^1 \mathrm{d}u \int_{0}^1 \mathrm{d}u' \psi_i(u)
        Y^{(\mathrm{bulk})}_{q00}(u,u')\mu^{(0)}_{q00}(u').
\end{align}
Here $\mu_{q00}(u')$ resembles the boundary potential defined in Eq.~\eqref{Mu3D}, for the (radial symmetric) fundamental Gaussian modes parametrized in the dimensionless coordinate $u'$.
According to Eq.~\eqref{a1a2Cond}, we decompose $Y_{q00}^{(\mathrm{bulk})}$ in a mirror-self-interaction part and a mirror-mirror-interaction part
\begin{align}
    Y_{q00}^{(\mathrm{bulk})}(u,u')
    =
    Y_{q00}^{(A)}(u,u')
    - (-1)^q
    Y_{q00}^{(B)}(u,u').
    \label{YBulkYAYB}
\end{align}
By means of the integral representation of the zeroth-order Bessel function, cf.~\eqref{BesselIndentity}, we find 
\begin{widetext}
\begin{align}
    Y_{q00}^{(A)}(u,u')
    =
    \ii\pi\,
    J_\perp(u)J_\perp(u')
    \int_0^\infty\!\ddd k_\perp\,
    \frac{
        k_\perp
    }{
        \sqrt{
            \kappa_{\bm j}^2-k_\perp^2
        }
    }
    J_0\left(
        k_\perp\varrho(u)
    \right)
    J_0\left(
        k_\perp\varrho(u')
    \right),
    \label{YA}
\end{align}
for the mirror-self-interaction part, where we defined the transverse radius of the mirror point,
$\varrho(u)=R\sin(\epsilon/2 u)$.
Since the Fourier transform of $A^{(\infty)}_{\bm j}$, cf. Eq.~\eqref{ABulkFourier}, is translationally invariant along the mirror, it is naturally formulated with respect to the projected transverse plane of the mirrors. Transforming the mirror coordinate $u$ to the transverse radial coordinate $\varrho(u)$ thus introduces the projection 
\begin{align}
    \begin{split}
    J_\perp(u)
    &= \varrho(u) \partial_u \varrho (u) =
    R a \,
    \sin \left(\frac{\epsilon u}{2} \right)\cos\left(\frac{\epsilon u}{2} \right).
    \end{split}
\end{align}
Formulating the bulk operator in the projected transverse plane is in contrast to the parametrization of the full operator \(Y_{\bm j}\), where the integration is performed directly over the spherical mirror surface and therefore carries the surface measure proportional to \(\left|\sin(\epsilon u/2)\right|\), cf. Eq.~\eqref{DirichletY3D}. Accordingly, the radial measure has to be transformed to \(\varrho\,\mathrm{d}\varrho\), giving the additional projection factor \(\cos(\epsilon u/2)\).
By means of Eq.~\eqref{BesselIndentity} and the paraxial kernel of Eq.~\eqref{Green3DParaxial} we find 
\begin{align}
    Y_{q00}^{(B)}(u,u')
    =
    \frac{
        \pi
    }{
        L
    }
    e^{\ii\kappa_{q00}L}
    J_\perp(u)J_\perp(u')
    \exp\left[
        \frac{
            \ii\kappa_{q00}g
        }{
            2L
        }
        \left(
            \varrho^2(u)+\varrho^2(u')
        \right)
    \right]
    J_0\left(
        \frac{
            \kappa_{q00}
        }{
            L
        }
        \varrho(u)\varrho(u')
    \right),
    \label{YB}
\end{align}
for the mirror-mirror-interaction part in Eq.~\eqref{YBulkYAYB}.

Although the resulting matrix elements in Eqs.~\eqref{YA} and~\eqref{YB} are not available in closed analytical form, they reduce to low-dimensional integral expressions that can be evaluated to high accuracy with standard numerical quadrature at negligible computational cost. The square-root structure in the integral of Eq.~\eqref{YA} does not introduce any practical difficulty, if one chooses the outgoing branch of \(\sqrt{\kappa_{q00}^2-k_\perp^2}\). This fixes the analytic continuation uniquely, and the remaining integral can be evaluated robustly by separating the propagating and evanescent sectors.

\section{Normalization}
\label{AppNormalization}

In the following we derive the analytical and semi-analytical expressions for the normalization constants of $\phi_{\bm j}$.
First, we derive the normalization constants in case of the 3D Laguerre Gaussian modes, for the finite mirror losses, i.e. $\phi_{\bm j}^{(\pm)} = \chi_{\bm j}^{(\pm)} + \Delta \chi_{\bm j}^{(\pm)}$.
In this case the solutions of both parities differ only by the sign $(-1)^q$ of the standing wave, cf. Eq.~\eqref{eq:ResEigVal}, which drops out of the normalization, and the normalization constant reduces to the inverse square root of the residue normalization i.e to $\left(D_{\bm j}^{(\Delta \chi)}\right)^{-1/2}$.

Second, we also derive a correction to the finite mirror normalization accounting for the corrections $\Xi^{(\pm)}_{\bm j}$, presented in Sec.~\ref{BeyondCorr}.
Both calculations are only given for the 3D case as the 2D case follows analogously by the derivation given in this appendix and the 2D expressions presented in this article. 
\subsection{Finite mirror losses}

Neglecting contributions of $\mathcal{O}(k^2- \kappa_{\bm j}^2)$, i.e. near a resonance pole, the normalization of the residue reads
\begin{align}
    D_{\bm j}^{(\Delta \chi)} = 2\Big\langle \mathbf P \mu^{(0)}_{\bm j}, {Y_{\bm j}^{(0)}}'\mathbf P \left[\mu^{(0)}_{\bm j}\right]\Big\rangle,
    \label{EqPmuYPmu}
\end{align}
with the factor $2$ emerging due to the standing wave as a superposition from the boundary potentials of both mirrors, and the Gaussian boundary potentials normalized on the extended mirror, $\langle\mu^{(0)}_{\bm j},\mu^{(0)}_{\bm j}\rangle=1$.
Here, $Y^{(0)}_\kk=A^{(0)}_\kk-(-1)^qB^{(0)}_\kk$ is the operator of the paraxial resonance condition, cf.\ Eq.~\eqref{eq:ResEigVal}, and its derivative at the pole is
\begin{align}
    {Y_{\bm j}^{(0)}}' = \lim_{\mathrm{k} \rightarrow \kappa_{\bm j}} \partial_{\mathrm{k}}^{\vphantom{(0)}} Y_{\kk}^{(0)},
\end{align}
reading in terms of the paraxial one-pass operator and the mirror-self-interaction operator $A^{(0)}_{\bm j}$, cf.\ Eq.~\eqref{AApprox}, with ${A^{(0)}_{\bm j}}'=-\ii/(2\kappa_{\bm j}^2)$,
\begin{align}
    {Y_{\bm j}^{(0)}}'
    =
    {A_{\bm j}^{(0)}}'
    \left[
        1-(-1)^q U_{\bm j}^{(0)}
    \right]
    -
    (-1)^q A_{\bm j}^{(0)}
    {U_{\bm j}^{(0)}}'.
    \label{EqDervY}
\end{align}
From this, Eq.~\eqref{EqPmuYPmu} transforms by means of Eq.~\eqref{AFGedenkFormel} into the four contributions
\begin{align}
\begin{split}
    \frac{D_{\bm j}^{(\Delta \chi)}}{2} \simeq{}& 
    \frac{L}{2\kappa_{\bm j}}e^{\ii\Delta k_{\bm j}L}-\frac{\ii}{2\kappa_{\bm j}^2}\left(1-e^{\ii\Delta k_{\bm j}L}\right) - \Big\langle \mathbf Q \mu^{(0)}_{\bm j}, {Y_{\bm j}^{(0)}}' \left[ \mu^{(0)}_{\bm j}\right]\Big\rangle\\
    &-  \Big\langle \mu^{(0)}_{\bm j}, {Y_{\bm j}^{(0)}}' \mathbf Q\left[ \mu^{(0)}_{\bm j}\right]\Big\rangle +  \Big\langle \mathbf Q \mu^{(0)}_{\bm j}, {Y_{\bm j}^{(0)}}' \mathbf Q\left[ \mu^{(0)}_{\bm j}\right]\Big\rangle.
\end{split}
    \label{EqFourExpanded}
\end{align}
The derivative of the paraxial one pass operator $U_{\bm j}^{(0)}$ acts on the neighboring Laguerre Gaussian modes of the system.
This coupling stems from the dependence of the beam width on the wavenumber, $\mathrm w_{\bm j}^2\propto L/\kk$, cf.\ Eq.~\eqref{BeamWidth2}, as the derivative of a Gaussian boundary potential with respect to $\kk$ is a dilation, $\partial_\kk\mu^{(0)}_{\bm j}=\mathcal D\mu^{(0)}_{\bm j}/(2\kk)$, with the operator
\begin{align}
    \mathcal{D} \mu^{(0)}_{\bm j} = \sqrt{(p+1)(p + |\ell|+1)} \mu_{q,p+1,\ell}^{(0)} - \sqrt{p(p + |\ell|)} \mu_{q,p-1,\ell}^{(0)}.
    \label{EqDFull}
\end{align}
This operator connects the Laguerre-Gaussian mode with $\bm j=(q,p,\ell)$ to its two neighbors, and thus is antisymmetric with respect to the bilinear form. Accordingly, the derivative of the paraxial one-pass operator splits into a linear term and a commutator with $\mathcal D$,
\begin{align}
    {U_{\bm j}^{(0)}}'
    =
    \ii L U_{\bm j}^{(0)}
    +
    \frac{1}{2\kappa_{\bm j}}
    \left[
        \mathcal{D},U_{\bm j}^{(0)}
    \right].
    \label{EqUDervExpansion}
\end{align}
The first term in Eq.~\eqref{EqFourExpanded} is $\langle\mu^{(0)}_{\bm j},{Y^{(0)}_{\bm j}}'\mu^{(0)}_{\bm j}\rangle$, evaluated, as the other three terms, at the pole, where $U^{(0)}_{\bm j}[\mu^{(0)}_{\bm j}]=(-1)^qe^{\ii\Delta k_{\bm j}L}\mu^{(0)}_{\bm j}$, cf.\ Eq.~\eqref{EqPhaseFactor}. The commutator in Eq.~\eqref{EqUDervExpansion} does not contribute, $\langle\mu^{(0)}_{\bm j},[\mathcal D,U^{(0)}_{\bm j}]\mu^{(0)}_{\bm j}\rangle=0$, since $\mu^{(0)}_{\bm j}$ is an eigenfunction of the reciprocal operator $U^{(0)}_{\bm j}$.
For the remaining terms, we find for $|\Delta k_{\bm j}| \ll k_{\bm j}$, cf. Eq.~\eqref{EqPhaseFactor}, the connection
\begin{align}
\begin{split}
    \Big\langle \textbf{Q} \mu^{(0)}_{\bm j}, {U_{\bm j}^{(0)}}' \left[ \mu^{(0)}_{\bm j}\right]\Big\rangle  \simeq{}& (-1)^q\, \ii e^{\ii \Delta k_{\bm j}L} L I_{\bm j}\\
    &+ \frac{1}{2 \kappa_{\bm j}} \Big\langle \textbf{Q} \mu^{(0)}_{\bm j}, \left((-1)^q e^{\ii \Delta k_{\bm j}L} -{U_{\bm j}^{(0)}}\right) \mathcal{D}\left[ \mu^{(0)}_{\bm j}\right]\Big\rangle.
\end{split}
    \label{EqQmuYmu}
\end{align}
Owing to reciprocity 
\begin{align}
     \Big\langle \textbf{Q} \mu^{(0)}_{\bm j}, {Y_{\bm j}^{(0)}}' \left[ \mu^{(0)}_{\bm j}\right]\Big\rangle =  \Big\langle \mu^{(0)}_{\bm j}, {Y_{\bm j}^{(0)}}' \textbf{Q}\left[ \mu^{(0)}_{\bm j}\right]\Big\rangle,
\end{align}
we find by means of Eqs.~\eqref{EqDFull} and~\eqref{EqQmuYmu}, for the third and fourth expressions on the right hand side of Eq.~\eqref{EqFourExpanded}, the formulations
\begin{align}
\begin{split}
    \Big\langle \textbf{Q} \mu^{(0)}_{\bm j}, {Y_{\bm j}^{(0)}}' \left[ \mu^{(0)}_{\bm j}\right]\Big\rangle
    &= \Big\langle \textbf{Q} \mu^{(0)}_{\bm j}, {A_{\bm j}^{(0)}}' \left(1 - (-1)^q U_{\bm j}^{(0)} \right) \left[ \mu^{(0)}_{\bm j}\right]\Big\rangle 
    - (-1)^q\Big\langle \textbf{Q} \mu^{(0)}_{\bm j}, {A_{\bm j}^{(0)}}   {U_{\bm j}^{(0)}}' \left[ \mu^{(0)}_{\bm j}\right]\Big\rangle
    \\
    &\simeq -\, \ii L A^{(0)}_{\bm j}  e^{\ii \Delta k_{\bm j}L} I_{\bm j}  +   {A^{(0)}_{\bm j}}' (1 - e^{\ii \Delta k_{\bm j}L})I_{\bm j} -(-1)^q \frac{A_{\bm j}^{(0)}}{2 \kappa_{\bm j}} \Big\langle \textbf{Q} \mu^{(0)}_{\bm j}, \left((-1)^q e^{\ii \Delta k_{\bm j}L} -{U_{\bm j}^{(0)}}\right) \mathcal{D}\left[ \mu^{(0)}_{\bm j}\right]\Big\rangle\\
    &=  \frac{L}{2 \kappa_{\bm j}}  e^{\ii \Delta k_{\bm j}L} I_{\bm j} - \ii \frac{1}{2 \kappa_{\bm j}^2} (1 - e^{\ii \Delta k_{\bm j}L })  I_{\bm j} -(-1)^q \frac{\ii}{(2 \kappa_{\bm j})^2} \Big\langle \textbf{Q} \mu^{(0)}_{\bm j}, \left((-1)^q e^{\ii \Delta k_{\bm j}L} -{U_{\bm j}^{(0)}}\right) \mathcal{D}\left[ \mu^{(0)}_{\bm j}\right]\Big\rangle\\
    &= \frac{L}{2 \kappa_{\bm j}}  e^{\ii \Delta k_{\bm j}L}I_{\bm j} - \ii \frac{1}{2 \kappa_{\bm j}^2} (1 - e^{\ii \Delta k_{\bm j}L } ) I_{\bm j} - \frac{\ii e^{\ii \Delta k_{\bm j}L}}{(2 \kappa_{\bm j})^2} \mathscr{C}^{(\ell)}_{q,p+1,p} \sqrt{(p+1)(p+|\ell| +1)}(1 - e^{-2 \ii \theta} ) \\
    &\quad + \frac{\ii e^{\ii \Delta k_{\bm j}L}}{(2 \kappa_{\bm j})^2}  \mathscr{C}^{(\ell)}_{q,p-1,p} \sqrt{p(p+|\ell|)}(1 - e^{2 \ii \theta} ). 
    \label{EqQmuYPmuCalc}
\end{split}
\end{align}
Using Eq.~\eqref{EqDervY} we find for the last term on the right hand side of Eq.~\eqref{EqFourExpanded} the expression 
\begin{align}
    \Big\langle
        \mathbf Q \mu^{(0)}_{\bm j},
        {Y_{\bm j}^{(0)}}'
        \mathbf Q\left[\mu^{(0)}_{\bm j}\right]
    \Big\rangle
    =&\;
    {A_{\bm j}^{(0)}}'
    \left[
        \Big\langle
            \mathbf Q\mu^{(0)}_{\bm j},
            \mathbf Q\mu^{(0)}_{\bm j}
        \Big\rangle
        -
        (-1)^q
        \Big\langle
            \mathbf Q\mu^{(0)}_{\bm j},
            U_{\bm j}^{(0)}
            \mathbf Q\left[\mu^{(0)}_{\bm j}\right]
        \Big\rangle
    \right]
    \nonumber\\
    &-
    (-1)^q A_{\bm j}^{(0)}
    \Big\langle
        \mathbf Q\mu^{(0)}_{\bm j},
        {U_{\bm j}^{(0)}}'
        \mathbf Q\left[\mu^{(0)}_{\bm j}\right]
    \Big\rangle .
    \label{EqQmuYQmuExpansionFull}
\end{align}

By means of the expansion
\begin{align}
    \mathbf Q \left[\mu^{(0)}_{\bm j}\right]
    =
    \sum_{\nu=0}^{\infty}
    \mathscr C_{q\nu p}^{(\ell)}
    \mu_{q\nu\ell}^{(0)},
\end{align}
cf. Eq.~\eqref{Eq.ClippedTailExpansionSimplify}, with $\bm j = (q,p,\ell)$ we find for the paraxial one-pass operator the identity
\begin{align}
    U_{\bm j}^{(0)}
    \left[
        \mu_{q\nu\ell}^{(0)}
    \right]
    =
    (-1)^q
    e^{\ii\Delta k_{\bm j}L}
    e^{-2\ii(\nu-p)\theta}
    \mu_{q\nu\ell}^{(0)} .
    \label{EqF12}
\end{align}
Due to the orthogonality of the (paraxial) infinite mirror potentials, the mirror potentials projected outside the mirrors obey 
\begin{align}
    \Big\langle
        \mathbf Q\mu^{(0)}_{\bm j},
        \mathbf Q\mu^{(0)}_{\bm j}
    \Big\rangle
    =
    \sum_{\nu=0}^{\infty}
    \left(
        \mathscr C_{q\nu p}^{(\ell)}
    \right)^2
    =
    I_{\bm j},
    \label{EqFirstTermXiNCorr}
\end{align}
yielding the first expression on the right hand side of Eq.~\eqref{EqQmuYQmuExpansionFull}.
By means of this identity and Eq.~\eqref{EqF12}, we also find the closed form  
\begin{align}
    \Big\langle
        \mathbf Q\mu^{(0)}_{\bm j},
        U_{\bm j}^{(0)}
        \mathbf Q\left[\mu^{(0)}_{\bm j}\right]
    \Big\rangle
    =
    (-1)^q
    e^{\ii\Delta k_{\bm j}L}
    \sum_{\nu=0}^{\infty}
    \left(
        \mathscr C_{q\nu p}^{(\ell)}
    \right)^2
    e^{-2\ii(\nu-p)\theta}.
    \label{EqSecondTermXiNCorr}
\end{align}
of the second term in Eq.~\eqref{EqQmuYQmuExpansionFull}.
For the last term on the right hand side of Eq.~\eqref{EqQmuYQmuExpansionFull}, we use the decomposition~\eqref{EqUDervExpansion} of the derivative of the paraxial one-pass operator.
For the commutator we find by means of Eq.~\eqref{EqF12} the expression
\begin{align}
    \left[
        \mathcal{D},U_{\bm j}^{(0)}
    \right]
    \mu_{q\nu\ell}^{(0)}
    =&\;
    (-1)^q
    e^{\ii\Delta k_{\bm j}L}
    e^{-2\ii(\nu-p)\theta}
    \sqrt{(\nu+1)(\nu+|\ell|+1)}
    \left(
        1-e^{-2\ii\theta}
    \right)
    \mu_{q,\nu+1,\ell}^{(0)}
    \nonumber\\
    &-
    (-1)^q
    e^{\ii\Delta k_{\bm j}L}
    e^{-2\ii(\nu-p)\theta}
    \sqrt{\nu(\nu+|\ell|)}
    \left(
        1-e^{2\ii\theta}
    \right)
    \mu_{q,\nu-1,\ell}^{(0)},
\end{align}
yielding when applied to the paraxial boundary potential projected outside the mirrors
\begin{align}
    \Big\langle
        \mathbf Q\mu^{(0)}_{\bm j},
        \left[
            \mathcal{D},U_{\bm j}^{(0)}
        \right]
        \mathbf Q\left[\mu^{(0)}_{\bm j}\right]
    \Big\rangle
    =&\;
    2(-1)^q
    e^{\ii\Delta k_{\bm j}L}
    \sum_{\nu=0}^{\infty}
    \mathscr C_{q\nu p}^{(\ell)}
    \mathscr C_{q,\nu+1,p}^{(\ell)}
    \nonumber\\
    &\times
    \sqrt{(\nu+1)(\nu+|\ell|+1)}
    e^{-2\ii(\nu-p)\theta}
    \left(
        1-e^{-2\ii\theta}
    \right).
\end{align}
Adding the projection of the linear term on these boundary potentials we find
\begin{align}
    \Big\langle
        \mathbf Q\mu^{(0)}_{\bm j},
        {U_{\bm j}^{(0)}}'
        \mathbf Q\left[\mu^{(0)}_{\bm j}\right]
    \Big\rangle
    =&\;
    \ii L(-1)^q
    e^{\ii\Delta k_{\bm j}L}
    \sum_{\nu=0}^{\infty}
    \left(
        \mathscr C_{q\nu p}^{(\ell)}
    \right)^2
    e^{-2\ii(\nu-p)\theta}
    \nonumber\\
    &+
    \frac{(-1)^q e^{\ii\Delta k_{\bm j}L}}{\kappa_{\bm j}}
    \sum_{\nu=0}^{\infty}
    \mathscr C_{q\nu p}^{(\ell)}
    \mathscr C_{q,\nu+1,p}^{(\ell)}
    \nonumber\\
    &\times
    \sqrt{(\nu+1)(\nu+|\ell|+1)}
    e^{-2\ii(\nu-p)\theta}
    \left(
        1-e^{-2\ii\theta}
    \right).
    \label{EqLastTermRHSXiNCorr}
\end{align}
Plugging this term and Eqs.\eqref{EqFirstTermXiNCorr} and~\eqref{EqSecondTermXiNCorr} into Eq.~\eqref{EqQmuYQmuExpansionFull} yields by means of the paraxial mirror-self-interaction $ A_{\bm j}^{(0)} = \,\ii/(2 \kappa_{\bm j})$, cf.\ Eq.~\eqref{AApprox}, and its derivative the last term on the right hand side of Eq.~\eqref{EqFourExpanded} with
\begin{align}
    \Big\langle
        \mathbf Q\mu^{(0)}_{\bm j},
        {Y_{\bm j}^{(0)}}'
        \mathbf Q\left[\mu^{(0)}_{\bm j}\right]
    \Big\rangle
    =&\;
    -\frac{\ii}{2\kappa_{\bm j}^{2}}
    \left[
        I_{\bm j}
        -
        e^{\ii\Delta k_{\bm j}L}
        \sum_{\nu=0}^{\infty}
        \left(
            \mathscr C_{q\nu p}^{(\ell)}
        \right)^2
        e^{-2\ii(\nu-p)\theta}
    \right]
    \nonumber\\
    &+
    \frac{L}{2\kappa_{\bm j}}
    e^{\ii\Delta k_{\bm j}L}
    \sum_{\nu=0}^{\infty}
    \left(
        \mathscr C_{q\nu p}^{(\ell)}
    \right)^2
    e^{-2\ii(\nu-p)\theta}
    \nonumber\\
    &-
    \frac{\ii e^{\ii\Delta k_{\bm j}L}}{2\kappa_{\bm j}^{2}}
    \sum_{\nu=0}^{\infty}
    \mathscr C_{q\nu p}^{(\ell)}
    \mathscr C_{q,\nu+1,p}^{(\ell)}
    \nonumber\\
    &\times
    \sqrt{(\nu+1)(\nu+|\ell|+1)}
    e^{-2\ii(\nu-p)\theta}
    \left(
        1-e^{-2\ii\theta}
    \right),
\end{align}
and thus in combination with Eq.~\eqref{EqQmuYPmuCalc} the full analytic form of the normalization of the finite mirror corrections.

\subsubsection{Fundamental Gaussian modes}

For the the normalization of $\chi + \Delta \chi$, we use, based on the mechanism above, the function $\mathscr C^{(0)}_{q\nu0}=I_{\bm j}\big[L_\nu(X_{\bm j}^2)-L_{\nu-1}(X_{\bm j}^2)\big]$, cf Eq.~\eqref{Eq.Cqnupl}, with $L_{-1}\equiv0$.
In the case of fundamental Gaussian modes we have
    $I_{\bm j}
    =
    \exp\left(-X_{\bm j}^2\right)$,
reducing this function to
\begin{align}
    \mathscr C_{q10}^{(0)}
    =
    -X_{\bm j}^2
    \exp\left(-X_{\bm j}^2\right)
    =
    -X_{\bm j}^2 I_{\bm j}.
\end{align}

Using the relative Gouy phase
$\exp(-2\mathrm{i}\nu\theta)$, the term linear in
$\mathbf Q$ of Eq.~\eqref{EqFourExpanded} becomes
\begin{align}
    \left\langle
        \mathbf Q \mu^{(0)}_{\bm j},
        {Y_{\bm j}^{(0)}}'
        \left[\mu^{(0)}_{\bm j}\right]
    \right\rangle
    =&\;
    \frac{L}{2\kappa_{\bm j}}
    \exp\left(\mathrm{i}\Delta k_{\bm j}L\right)
    I_{\bm j}
    -
    \frac{\mathrm{i}}{2\kappa_{\bm j}^2}
    \left[
        1-
        \exp\left(\mathrm{i}\Delta k_{\bm j}L\right)
    \right]
    I_{\bm j}
    \nonumber\\
    &+
    \frac{
        \mathrm{i}
        \exp\left(\mathrm{i}\Delta k_{\bm j}L\right)
    }{
        4\kappa_{\bm j}^2
    }
    X_{\bm j}^2 I_{\bm j}
    \left(
        1-\exp(-2\mathrm{i}\theta)
    \right).
    \label{EqF13}
\end{align}

For the term quadratic in $\mathbf Q$, we use $S_{\bm j}$ of Eq.~\eqref{Rqm}, which for the fundamental modes reads
\begin{align}
    S_{\bm j}
    =
    \sum_{\nu=0}^{\infty}
    \left(
        \mathscr C_{q\nu0}^{(0)}
    \right)^2
    \exp(-2\mathrm{i}\nu\theta),
\end{align}
and
\begin{align}
    T_{\bm j}
    =
    \left(
        1-\exp(-2\mathrm{i}\theta)
    \right)
    \sum_{\nu=0}^{\infty}
    (\nu+1)
    \mathscr C_{q\nu0}^{(0)}
    \mathscr C_{q,\nu+1,0}^{(0)}
    \exp(-2\mathrm{i}\nu\theta).
\end{align}

By means of these definitions, the last term on the right hand side of Eq.~\eqref{EqFourExpanded}  can be written as
\begin{align}
    \left\langle
        \mathbf Q \mu^{(0)}_{\bm j},
        {Y_{\bm j}^{(0)}}'
        \mathbf Q\left[\mu^{(0)}_{\bm j}\right]
    \right\rangle
    =&\;
    -\frac{\mathrm{i}}{2\kappa_{\bm j}^2}
    \left[
        I_{\bm j}
        -
        \exp\left(\mathrm{i}\Delta k_{\bm j}L\right)
        S_{\bm j}
    \right]
    \nonumber\\
    &+
    \frac{L}{2\kappa_{\bm j}}
    \exp\left(\mathrm{i}\Delta k_{\bm j}L\right)
    S_{\bm j}
    -
    \frac{
        \mathrm{i}
        \exp\left(\mathrm{i}\Delta k_{\bm j}L\right)
    }{
        2\kappa_{\bm j}^2
    }
    T_{\bm j}.
    \label{EqF16}
\end{align}
If we insert the expressions provided by Eqs.~\eqref{EqF13} and~\eqref{EqF16} into the normalization defined in Eq.~\eqref{EqFourExpanded} we find
\begin{align}
    \frac{D_{\bm j}^{(\Delta \chi)}}{2}
    \simeq&
    \frac{L}{2\kappa_{\bm j}}\exp\left(\mathrm{i}\Delta k_{\bm j}L\right)
    -
    \frac{L}{\kappa_{\bm j}}
    \exp\left(\mathrm{i}\Delta k_{\bm j}L\right)
    I_{\bm j}
    +
    \frac{L}{2\kappa_{\bm j}}
    \exp\left(\mathrm{i}\Delta k_{\bm j}L\right)
    S_{\bm j}
    \nonumber\\
    &-\frac{\mathrm{i}}{2\kappa_{\bm j}^2}\left[1-\exp\left(\mathrm{i}\Delta k_{\bm j}L\right)\right]
    +
    \frac{\mathrm{i}}{\kappa_{\bm j}^2}
    \left[
        1-
        \exp\left(\mathrm{i}\Delta k_{\bm j}L\right)
    \right]
    I_{\bm j}
    -
    \frac{\mathrm{i}}{2\kappa_{\bm j}^2}
    \left[
        I_{\bm j}
        -
        \exp\left(\mathrm{i}\Delta k_{\bm j}L\right)
        S_{\bm j}
    \right]
    \nonumber\\
    &-
    \frac{
        \mathrm{i}
        \exp\left(\mathrm{i}\Delta k_{\bm j}L\right)
    }{
        2\kappa_{\bm j}^2
    }
    X_{\bm j}^2 I_{\bm j}
    \left(
        1-\exp(-2\mathrm{i}\theta)
    \right)
    -
    \frac{
        \mathrm{i}
        \exp\left(\mathrm{i}\Delta k_{\bm j}L\right)
    }{
        2\kappa_{\bm j}^2
    }
    T_{\bm j}.
\end{align}
Collecting equal orders on the right hand side of this equation yields
\begin{align}
        \frac{D_{\bm j}^{(\Delta \chi)}}{2}
    \simeq&
    \frac{L}{2\kappa_{\bm j}}\exp\left(\mathrm{i}\Delta k_{\bm j}L\right)\left[1-2I_{\bm j}+S_{\bm j}\right]
    \nonumber\\
    &+
    \frac{\mathrm{i}}{2\kappa_{\bm j}^2}
    \Bigg[
        -\left(1-\exp\left(\mathrm{i}\Delta k_{\bm j}L\right)\right)+
        \left(
            1-
            2\exp\left(\mathrm{i}\Delta k_{\bm j}L\right)
        \right)
        I_{\bm j}
        +
        \exp\left(\mathrm{i}\Delta k_{\bm j}L\right)
        S_{\bm j}
    \nonumber\\
    &\qquad\qquad
        -
        \exp\left(\mathrm{i}\Delta k_{\bm j}L\right)
        X_{\bm j}^2 I_{\bm j}
        \left(
            1-\exp(-2\mathrm{i}\theta)
        \right)
        -
        \exp\left(\mathrm{i}\Delta k_{\bm j}L\right)
        T_{\bm j}
    \Bigg].
    \label{EqDNormGeneral}
\end{align}

We want to emphasize that the clipped tail $\mathbf Q[\mu^{(0)}_{\bm j}]$ is discontinuous at the mirror edge. Thus, the sum in $T_{\bm j}$ converges only slowly. This is nevertheless irrelevant here, as $T_{\bm j}$ enters at order $1/\kappa_{\bm j}^2$, i.e.\ with a relative weight of order $I_{\bm j}/(|\kappa_{\bm j}|L)\lesssim10^{-3}$, letting the error when truncating this sum stay small.

Since $e^{\ii\Delta k_{\bm j}L}-1=\mathcal O(I_{\bm j})$, the phase factor cannot be set to unity while keeping the terms of order $I_{\bm j}$. Instead, at the analytic pole, Eqs.~\eqref{EqDeltaKLog} and~\eqref{DelK} with the contribution $\langle\mathbf QU^{(0)}_{\bm j}\mathbf Q\rangle$ retained yield $e^{\ii\Delta k_{\bm j}L}\left(1-2I_{\bm j}+S_{\bm j}\right)=1-I_{\bm j}$, such that
\begin{align}
        \frac{D_{\bm j}^{(\Delta \chi)}}{2}
    \simeq&
    \frac{L}{2\kappa_{\bm j}}\left(1-I_{\bm j}\right)=\frac{L}{2\kappa_{\bm j}}\Big\langle\mu^{(0)}_{\bm j},\mathbf P\left[\mu^{(0)}_{\bm j}\right]\Big\rangle,
\end{align}
with the second term of Eq.~\eqref{EqDNormGeneral} being negligible if $|\kappa_{\bm j}|L\gg 1$.
If, as in Sec.~\ref{Sec:PurcellCoeff}, the poles of the full description are used, $\Delta k_{\bm j}=\kappa_{\bm j}-k_{\bm j}$ in Eq.~\eqref{EqDNormGeneral}. For the fundamental Gaussian modes, these poles agree with the leading-order poles of Eq.~\eqref{EqGammaLoss}, which neglect $\langle\mathbf QU^{(0)}_{\bm j}\mathbf Q\rangle$, within a few percent of the linewidth. Eq.~\eqref{EqDNormGeneral} then differs from the simplified form by the factor $(1-2I_{\bm j}+S_{\bm j})/(1-2I_{\bm j})$, i.e.\ by less than $2\,\%$ in magnitude and $1^\circ$ in phase for $\epsilon=20^\circ$, and negligibly for $\epsilon=30^\circ$.

\subsection{Higher order contributions to the normalization}

Before adding the edge corrections to the normalization, note that we assume 
\begin{align}
    \Big|D_{\bm j}^{(\Delta \chi)}\Big| \gg \Big|\Big\langle \mathbf P \Delta\mu_{\bm j}, {Y_{\bm j}^{(0)}}' \mathbf P \left[\Delta\mu_{\bm j}\right]\Big\rangle \Big|.
\end{align}

For the smallest aperture considered here, $\epsilon=20^\circ$ and $g=0.3$, this approximation holds within $0.5\,\%$.
We also neglect higher order in $A_{\bm j}$ and go on with the leading (paraxial order) $A^{(0)}_{\bm j}$ of the mirror-self interaction operator, as the normalization is less sensitive to higher orders in the operator expansion than the QNMs presented in Sec.~\ref{BeyondCorr}. 
Consequently we define for the normalization 
\begin{align}
    D_{\bm j}^{(\Xi)} = D_{\bm j}^{(\Delta \chi)} + 4\Big\langle  \Delta\mu_{\bm j}, {Y_{\bm j}^{(0)}}'\mathbf P \left[\mu^{(0)}_{\bm j}\right]\Big\rangle,
    \label{EqXiCorrNorm}
\end{align}
With the decomposition of Eq.~\eqref{AFGedenkFormel}, the second term on the right hand side of Eq.~\eqref{EqXiCorrNorm} decomposes as
\begin{align}
     \Big\langle  \Delta\mu_{\bm j}, {Y_{\bm j}^{(0)}}'\mathbf P \left[\mu^{(0)}_{\bm j}\right]\Big\rangle =  \Big\langle  \Delta\mu_{\bm j}, {Y_{\bm j}^{(0)}}' \left[\mu^{(0)}_{\bm j}\right]\Big\rangle -  \Big\langle  \Delta\mu_{\bm j}, {Y_{\bm j}^{(0)}}'\textbf{Q} \left[\mu^{(0)}_{\bm j}\right]\Big\rangle,
     \label{EqDecompXiYP}
\end{align}
By means of Eq.~\eqref{EqQmuYmu}, with $\mathbf Q\mu^{(0)}_{\bm j}$ replaced by $\Delta\mu_{\bm j}$, -- note that outside the mirror the boundary potential $\Delta\mu_{\bm j}$ vanishes and that on the mirror it is orthogonal to the Gaussian boundary potential, such that $\langle\Delta\mu_{\bm j},\mu^{(0)}_{\bm j}\rangle=0$, cf.\ Eq.~\eqref{OrthogXiChi}, and the terms with ${A^{(0)}_{\bm j}}'$ and $\ii L$ drop out -- we find
\begin{align}
\begin{split}
    \Big\langle  \Delta\mu_{\bm j}, {Y_{\bm j}^{(0)}}' \left[\mu^{(0)}_{\bm j}\right]\Big\rangle
    &=  - \frac{\ii e^{\ii \Delta k_{\bm j}L}}{(2 \kappa_{\bm j})^2}  \sqrt{(p+1)(p+|\ell| +1)}(1 - e^{-2 \ii \theta} )\left\langle \Delta\mu_{\bm j},\mu_{q,p+1,\ell}^{(0)}\right\rangle \\
    &\quad + \frac{\ii e^{\ii \Delta k_{\bm j}L}}{(2 \kappa_{\bm j})^2}  \sqrt{p(p+|\ell|)}(1 - e^{2 \ii \theta} ) \left\langle \Delta\mu_{\bm j},\mu_{q,p-1,\ell}^{(0)}\right\rangle
    \label{EqXiYPFirstRightSide}
\end{split}
\end{align}
Due to the additional mapping of $\mu_{\bm j}^{(0)}$ outside the mirror arcs, the calculation of the second term on the right hand side of Eq.~\eqref{EqDecompXiYP} is more involved. However, by means of Eqs.~\eqref{Eq.Cqnupl} and~\eqref{EqXiYPFirstRightSide} we encounter the expression 
\begin{align}
\begin{split}
    &\Big\langle
        \Delta\mu_{\bm j},
        {Y_{\bm j}^{(0)}}'
        \mathbf Q\left[\mu_{\bm j}^{(0)}\right]
    \Big\rangle
    \\
    =&
    e^{\ii\Delta k_{\bm j}L}
    \left(
        \frac{L}{2\kappa_{\bm j}}
        +
        \frac{\ii}{2\kappa_{\bm j}^{2}}
    \right)
    \sum_{\nu=0}^{\infty}
    \mathscr C_{q\nu p}^{(\ell)}
    e^{-2\ii(\nu-p)\theta}
    \Big\langle
        \Delta\mu_{\bm j},
        \mu_{q\nu\ell}^{(0)}
    \Big\rangle
    \\
    &-
    \frac{
        \ii e^{\ii\Delta k_{\bm j}L}
    }{
        (2\kappa_{\bm j})^{2}
    }
    \left(
        1-e^{-2\ii\theta}
    \right)
    \sum_{\nu=0}^{\infty}
    \mathscr C_{q\nu p}^{(\ell)}
    e^{-2\ii(\nu-p)\theta}
    \sqrt{(\nu+1)(\nu+|\ell|+1)}
    \\
    &\qquad\times
    \Big\langle
        \Delta\mu_{\bm j},
        \mu_{q,\nu+1,\ell}^{(0)}
    \Big\rangle
    \\
    &+
    \frac{
        \ii e^{\ii\Delta k_{\bm j}L}
    }{
        (2\kappa_{\bm j})^{2}
    }
    \left(
        1-e^{2\ii\theta}
    \right)
    \sum_{\nu=0}^{\infty}
    \mathscr C_{q\nu p}^{(\ell)}
    e^{-2\ii(\nu-p)\theta}
    \sqrt{\nu(\nu+|\ell|)}
    \\
    &\qquad\times
    \Big\langle
        \Delta\mu_{\bm j},
        \mu_{q,\nu-1,\ell}^{(0)}
    \Big\rangle,
    \label{EqXiYPSecondRightSide}
\end{split}
\end{align}
where we used that the term ${A^{(0)}_{\bm j}}'\langle\Delta\mu_{\bm j},\mathbf Q\mu^{(0)}_{\bm j}\rangle$ vanishes, since $\Delta\mu_{\bm j}$ is supported only on the mirror.

Therefore, the normalization corrections emerging when lifting the finite mirror description to the edge correction, reduce to infinite sums and the amplitudes 
$\Big\langle
\Delta\mu_{\bm j},
\mu_{q,\nu,\ell}^{(0)}
\Big\rangle$. These amplitudes, however, can be implemented straightforward by means of the expressions provided in Sec.~\ref{BeyondCorr} and App.~\ref{AppBeyondClipping}.
\end{widetext}

\section{Effective description of the scattering Green's function and remainder}
\label{AppRefRemainder}

In the following we derive the effective scattering Green's function~\eqref{EqEffRemainderReflection1} from the closed matrix form~\eqref{eq:GscattMatrix}. The first part is exact within the scalar reduction~\eqref{eq:ScalarScatt}. It uses the symmetric alignment of the mirrors, reciprocity, and a complete spectrum of the one-pass operator. The second part introduces the two approximations named in Sec.~\ref{Sec:EffModelRemainder},
\begin{itemize}
    \item[(A1)] the one-pass operator changes with the wavenumber only through the phase $\kk L$ accumulated in one pass along the optical axis, while the Gouy phase, the clipping loss and the transverse structure of its eigenfunctions remain unchanged, cf.\ Eq.~\eqref{EqPhaseFactor}, 
    \item[(A2)] the coupling of source and observation point to the mirrors is evaluated at the pole. 
\end{itemize}
Physically, this requires the detuning between the emitter and the pole to be small compared to the free spectral range $\pi/L$, unless source and observation point are close to the cavity center. In this case (A2) holds for any detuning. For the parity class opposite to the resonant one, the detuning is of the order of the free spectral range, such that (A2) requires $|z|,|z'|\ll L/\pi$. Both (A1) and (A2) thus hold for wavenumbers $|\kk-\kappa_{\bm j}|\ll\kappa_{\bm j}$ and for source and observation points close to the optical axis.

\subsection{Exact reformulation}
\label{AppRemainderExactReformulation}

Equation~\eqref{eq:GscattMatrix} is the representation of the single-layer potential~\eqref{eq:ScattSingleLayer} and the driven integral equation~\eqref{eq:DrivenBIE} in the weighted Chebyshev basis. We therefore work with the boundary potential $\vartheta_\kk$ directly, and denote by $\vartheta_{\kk,\sigma}(\bm s)=\vartheta_\kk(\bm\gamma_\sigma(\bm s),\bm r')$ its restriction to the mirror $\sigma=\pm$, cf. Fig.~\ref{FigMirrors}, suppressing the dependence on the source position $\bm r'$, for the sake of a more compact notation. In contrast to the boundary potentials of the scalar QNMs, which solve the homogeneous problem and thus coincide on both mirrors up to the sign $(-1)^{q+1}$, cf.\ Eq.~\eqref{PhiSuperposition}, the boundary potentials $\vartheta_{\kk,+}$ and $\vartheta_{\kk,-}$ differ in general. While the kernels are symmetric under the reflection through the midplane, a source outside the midplane, $z'\neq0$, breaks this symmetry, as its distances to the two mirrors differ, and the mirrors are illuminated differently. For a source in the midplane, $z'=0$, both boundary potentials coincide.
Due to the midplane symmetry, the kernels acting within one mirror and between the mirrors are given by $A_\kk$ and $B_\kk$ of Eqs.~\eqref{OperatorsAB} for both mirrors, cf.\ Sec.~\ref{FullModel3DSetup}. The driven integral equation~\eqref{eq:DrivenBIE} thus splits into
\begin{align}
    A_\kk\big[\vartheta_{\kk,\sigma}\big](\bm s)+B_\kk\big[\vartheta_{\kk,-\sigma}\big](\bm s)=G_\kk\big(\bm\gamma_\sigma(\bm s),\bm r'\big),
    \label{AppRemBIESplit}
\end{align}
for $\sigma \in \{+,-\}$.

For the scalar QNMs, each solution has a definite parity under the reflection through the midplane, such that a single boundary potential, taken with the relative sign $-(-1)^q$ on the two mirrors, describes both mirrors, cf.\ Eqs.~\eqref{eq:ResEigVal} and~\eqref{PhiSuperposition}. The driven boundary potential, in contrast, has no definite parity for a source outside the midplane and thus contains contributions of both parities. We therefore decompose it into its two parity components, each of which has the structure of the QNMs,
\begin{subequations}
\begin{align}
    \vartheta^{[q]}_\kk(\bm s)&=\frac{1}{2}\Big(\vartheta_{\kk,-}(\bm s)-(-1)^q\,\vartheta_{\kk,+}(\bm s)\Big),\\
    G^{[q]}_\kk(\bm s,\bm r)&=\frac{1}{2}\Big(G_\kk\big(\bm\gamma_-(\bm s),\bm r\big)-(-1)^q\,G_\kk\big(\bm\gamma_+(\bm s),\bm r\big)\Big),
\end{align}
\label{AppRemParity}%
\end{subequations}
where only the parity of $q$ enters, and decompose the incident field in the same way. Hence $\vartheta_{\kk,-}=\sum_{q}\vartheta^{[q]}_\kk$ and $\vartheta_{\kk,+}=-\sum_{q}(-1)^q\vartheta^{[q]}_\kk$, where here and in the following $\sum_q$ runs over the two parities, $q$ even and $q$ odd. For a source in the midplane, $z'=0$, the incident field is the same on both mirrors, and only the component of odd $q$ is excited. Combining Eqs.~\eqref{AppRemBIESplit} accordingly decouples the two parities,
\begin{align}
    \Big(A_\kk-(-1)^qB_\kk\Big)\Big[\vartheta^{[q]}_\kk\Big](\bm s)=G^{[q]}_\kk(\bm s,\bm r'),
    \label{AppRemBIEParity}
\end{align}
i.e.\ the driven counterpart of Eq.~\eqref{eq:ResEigVal}, each parity component being driven by the corresponding component of the incident field.

Inserting the boundary potentials into Eq.~\eqref{eq:ScattSingleLayer} and using reciprocity, $G_\kk(\bm r,\bm\gamma_\sigma(\bm s))=G_\kk(\bm\gamma_\sigma(\bm s),\bm r)$, yields
\begin{align}
    G^{\rm scatt}_\kk(\bm r,\bm r')=&-2\sum_q\int_{\partial\Omega_+}\!\!\mathrm d^{\mathscr q}s\;G^{[q]}_\kk(\bm s,\bm r)    \label{AppRemGscattParity}\\
    &\times\Big(A_\kk-(-1)^qB_\kk\Big)^{-1}\Big[G^{[q]}_\kk\Big](\bm s,\bm r').\nonumber
\end{align}
In the weighted Chebyshev basis, as used for the full description, Eq.~\eqref{AppRemGscattParity} is Eq.~\eqref{eq:GscattMatrix} with $Y_\kk$ block-diagonalized in the two parities. 
With the one-pass operator $U_\kk=A_\kk^{-1}B_\kk$, cf. Eq.~\eqref{EqOnePassOpFull}, we write 
\begin{align}
\begin{split}
    \Big(A_\kk-(-1)^qB_\kk\Big)^{-1}&=\Big(1-(-1)^qU_\kk\Big)^{-1}A_\kk^{-1}\\
    &=\sum_{n\geq0}\Big((-1)^qU_\kk\Big)^nA_\kk^{-1},
    \end{split}
       \label{AppRemNeumann}
\end{align}
where in the last step we used the geometric sum identity.
For $A_\kk^{-1}[G^{[q]}_\kk]$, i.e. the boundary potential induced by the direct illumination of a single mirror, each factor $(-1)^qU_\kk$ adds one pass to the opposite mirror including the reflection there. The series converges if all eigenvalues of $(-1)^qU_\kk$ lie inside the unit circle. The following steps use only the resolvent on the left-hand side.
At the poles, the boundary potentials $\mu_{\bm j}$ of the scalar QNMs are eigenfunctions of the one-pass operator with eigenvalue $(-1)^q$, cf.\ Eq.~\eqref{EqOnePassOpFull}. Between the poles, $U_\kk$ depends on $\kk$ through its kernels. Under (A1), this dependence reduces to the phase accumulated in one pass along the optical axis, as for the paraxial one-pass operator in Eq.~\eqref{EqPhaseFactor},
\begin{align}
    U_\kk\simeq e^{\ii(\kk-\kappa_{\bm j})L}\,U_{\bm j},
    \label{AppRemA1}
\end{align}
such that the boundary potentials $\mu_{\bm j}$ remain eigenfunctions also between the poles,
\begin{align}
    U_\kk\big[\mu_{\bm j}\big]\simeq(-1)^q\,e^{\ii(\kk-\kappa_{\bm j})L}\,\mu_{\bm j},
    \label{AppRemEig}
\end{align}
where each transverse index and parity class is represented by its member $\bm j$ closest to $\kk$. We assume that these eigenfunctions form a complete set.
In Eq.~\eqref{AppRemNeumann}, the powers of $U_\kk$ act on the boundary potential $A_\kk^{-1}[f]$. Since each eigenfunction is only multiplied by its eigenvalue in every pass, cf. Eq.~\eqref{AppRemEig}, we decompose $A_\kk^{-1}[f]$ into the eigenfunctions $\mu_{\bm j}$, which requires their orthogonality relation. Therefore, consider two boundary potentials $\mu_{\bm j}$ and $\mu_{\bm j'}$ with the same parity of $q$ but different transverse index, i.e.\ different $(p,\ell)$ in 3D and different $m$ in 2D. By Eq.~\eqref{AppRemEig} we find, \mbox{$B_\kk[\mu_{\bm j}]=\beta_{\bm j}A_\kk[\mu_{\bm j}]$} with \mbox{$\beta_{\bm j}=(-1)^q e^{\ii(\kk-\kappa_{\bm j})L}$}, where the eigenvalues differ due to the different Gouy phases and clipping losses. Since $A_\kk$ and $B_\kk$ are symmetric by reciprocity, evaluating \mbox{$\langle\mu_{\bm j},B_\kk[\mu_{\bm j'}]\rangle$} with $B_\kk$ acting either to the right or to the left yields \mbox{$(\beta_{\bm j}-\beta_{\bm j'})\langle\mu_{\bm j},A_\kk[\mu_{\bm j'}]\rangle=0$}. Boundary potentials with different transverse index are thus orthogonal with respect to $A_\kk$. Those with equal Gouy phase but different $\ell$ are orthogonal already through their azimuthal dependence. For infinite mirrors, $A_\kk$ reduces to a constant, cf.\ Eq.~\eqref{AApprox}, and this relation reduces to the orthogonality of the Laguerre-Gaussian modes. For finite mirrors, the boundary potentials are no longer orthogonal in the usual sense, but remain orthogonal with respect to $A_\kk$. As $A_\kk$ changes with $\kk$ only by relative corrections of order $|\kk-\kappa_{\bm j}|/\kappa_{\bm j}$, we evaluate it at the pole,
\begin{align}
    \big\langle\mu_{\bm j},A_{\bm j}[\mu_{\bm j'}]\big\rangle=\delta_{\bm j\bm j'}N_{\bm j},
\end{align}
with the same abbreviation of the finite mirror integrals by the bilinear form $\langle f,g\rangle=\int_{\partial\Omega_+}\mathrm d^{\mathscr q}s\,f(\bm s)\,g(\bm s)$, as in App.~\ref{AppNormalization}.
Expanding $A_\kk^{-1}[f]$ in the eigenfunctions, Eq.~\eqref{AppRemNeumann} becomes
\begin{align}
    \Big(A_\kk-(-1)^qB_\kk\Big)^{-1}[f]\simeq\sum_{\bm j}\frac{\mu_{\bm j}\,\langle\mu_{\bm j},f\rangle}{N_{\bm j}\big(1-e^{\ii(\kk-\kappa_{\bm j})L}\big)},
    \label{AppRemResolvent}
\end{align}
where the sum runs over the transverse indices of the respective parity class.

Thus, with the fields radiated from both mirrors, Eq.~\eqref{AppRemGscattParity} becomes
\begin{subequations}
\begin{align}
    G^{\rm scatt}_\kk(\bm r,\bm r')\simeq\ii L\sum_{\bm j}\frac{\mathscr{Z}_{\kk,\bm j}(\bm r,\bm r')}{1-e^{\ii(\kk-\kappa_{\bm j})L}},
    \label{GscattFullApp}
\end{align}
with
\begin{align}
\begin{split}
    \mathscr{Z}_{\kk,\bm j}(\bm r,\bm r')={}&-\frac{1}{2\ii L\,N_{\bm j}}\int_{\partial\Omega_+}\!\!\mathrm d^{\mathscr q}s\,\Big[G_\kk\big(\bm\gamma_-(\bm s),\bm r\big)\\
    &\quad \quad-(-1)^q\,G_\kk\big(\bm\gamma_+(\bm s),\bm r\big)\Big]\,\mu_{\bm j}(\bm s)\\
    &\times\int_{\partial\Omega_+}\!\!\mathrm d^{\mathscr q}s'\,\Big[G_\kk\big(\bm\gamma_-(\bm s'),\bm r'\big)\\
    &\quad \quad-(-1)^q\,G_\kk\big(\bm\gamma_+(\bm s'),\bm r'\big)\Big]\,\mu_{\bm j}(\bm s').
\end{split}
\end{align}
\label{AppRemFamilies}%
\end{subequations}
The sum runs over all transverse indices and both parities of $q$ in Eq.~\eqref{GscattFullApp}, and since $e^{2\pi\ii n}=1$, the denominator  vanishes at all poles $\kappa_{\bm j}+2\pi n/L$ with the same transverse index and parity of $q$, i.e.\ at all longitudinal orders. 
Moreover, writing $A_\kk-(-1)^qB_\kk=A_\kk\big(1-(-1)^qU_\kk\big)$, the normalization~\eqref{YNorms} in the form of Eq.~\eqref{eq:ResEigVal} becomes
\begin{align}
    D_{\bm j}&=2\Big\langle\mu_{\bm j},\partial_\kk\Big[A_\kk\big(1-(-1)^qU_\kk\big)\Big]\big[\mu_{\bm j}\big]\Big\rangle\Big|_{\kk=\kappa_{\bm j}}\nonumber\\
    &=-2(-1)^q\Big\langle\mu_{\bm j},A_{\bm j}\,\partial_\kk U_\kk\big|_{\kk=\kappa_{\bm j}}\big[\mu_{\bm j}\big]\Big\rangle\nonumber\\
    &\simeq-2(-1)^q\,\ii L\,\Big\langle\mu_{\bm j},A_{\bm j}U_{\bm j}\big[\mu_{\bm j}\big]\Big\rangle\nonumber\\
    &=-2\ii L\,N_{\bm j}.
    \label{AppRemNormA1}
\end{align}
In the second line, the term with $\partial_\kk A_\kk$ drops out, since $\big(1-(-1)^qU_{\bm j}\big)[\mu_{\bm j}]=0$ at the pole. In the third line, we used $\partial_\kk U_\kk\simeq\ii L\,U_\kk$ from (A1), Eq.~\eqref{AppRemA1}, and $U_{\bm j}[\mu_{\bm j}]=(-1)^q\mu_{\bm j}$, Eq.~\eqref{EqOnePassOpFull}.
At the pole, the integrals in Eq.~\eqref{AppRemFamilies} are thus the scalar QNMs normalized by $D_{\bm j}$, cf.\ Eq.~\eqref{PhiSuperposition}, and $\mathscr{Z}_{\mathrm{k},\bm j}(\bm r,\bm r')$ coincides with the residue~\eqref{eq:residue},
\begin{align}
    \bm e_{\rm p}\cdot\mathsf Z_{\bm j}(\bm r,\bm r')\cdot\bm e_{\rm p} = \phi_{\bm j}(\bm r)\,\phi_{\bm j}(\bm r'),
\end{align}
Near $\kappa_{\bm j}$, the corresponding term of Eq.~\eqref{AppRemFamilies} thus reproduces the pole term of Eq.~\eqref{GreensTensor}, independent of $\mathrm{k}$. In contrast to $\mathsf Z_{\bm j}$, between the poles, $\mathscr{Z}_{\kk,\bm j}$ contains the fields radiated by $\mu_{\bm j}$ at the real wavenumber $\kk$.
Exactly this radiation is omitted when considering solely the pole contribution and is recovered within approximations (A1) and (A2) in the following.
As under (A1), the boundary potentials $\mu_{\bm j}$ and their norms $N_{\bm j}$ in Eq.~\eqref{AppRemFamilies} are independent of $\kk$. The coefficient $\mathscr{Z}_{\kk,\bm j}$ thus depends on $\kk$ only through the Green's functions $G_\kk(\bm\gamma_\sigma(\bm s),\bm r)$, which propagate the field between the mirror $\sigma$ and the points $\bm r$ and $\bm r'$. For points close to the optical axis at the axial position $z$, this propagation carries the axial phase $e^{\ii\kk(L/2-\sigma z)}$, while its transverse structure changes only by relative corrections of order $|\kk-\kappa_{\bm j}|/\kappa_{\bm j}$, as for (A1). Within the integrals of Eq.~\eqref{AppRemFamilies}, we therefore write
\begin{align}
    G_\kk\big(\bm\gamma_\sigma(\bm s),\bm r\big)\simeq e^{\ii(\kk-\kappa_{\bm j})(L/2-\sigma z)}\,G_{\bm j}\big(\bm\gamma_\sigma(\bm s),\bm r\big),
    \label{AppRemPhase}
\end{align}
where $G_{\bm j}$ denotes the Green's function at the pole $\kappa_{\bm j}$.

With Eq.~\eqref{AppRemPhase}, the two contributions in each bracket of Eq.~\eqref{AppRemFamilies} acquire the common phase $e^{\ii(\kk-\kappa_{\bm j})L/2}$ and the relative phases $e^{\pm\ii(\kk-\kappa_{\bm j})z}$. Approximation (A2) evaluates the latter at the pole, which yields
\begin{align}
    \mathscr{Z}_{\kk,\bm j}(\bm r,\bm r')\simeq &\phi_{\bm j}(\bm r) \phi_{\bm j}(\bm r')\,e^{\ii(\kk-\kappa_{\bm j})L}    \label{AppRemA2}\\
    &\times\Big[1+\mathcal O\big(|\kk-\kappa_{\bm j}|\,(|z|+|z'|)\big)\Big]. \nonumber
\end{align}
At the cavity center, both propagation paths have the length $L/2$, and Eq.~\eqref{AppRemA2} holds without the correction. Off center, the error is of order $|\kk-\kappa_{\bm j}|\,|z|$ and therefore for the pole closest to $\kk$, $|\kk-\mathrm{Re}\,\kappa_{\bm j}|\leq\pi/L$. The error thus vanishes on resonance for the parity of the resonant mode and is at most of order $\pi|z|/L$ for the opposite parity.

Inserting Eq.~\eqref{AppRemA2} into Eq.~\eqref{GscattFullApp} and expanding in a geometric series yields
\begin{align}
\begin{split}
    G^{\rm scatt}_\kk(\bm r,\bm r')&\simeq\ii L\sum_{\bm j}\phi_{\bm j}(\bm r) \phi_{\bm j}(\bm r')\,\frac{e^{\ii(\kk-\kappa_{\bm j})L}}{1-e^{\ii(\kk-\kappa_{\bm j})L}}\\
    &=\ii L\sum_{n\geq1,\,\bm j}\mathscr Z_{\bm j}(\bm r,\bm r')\,e^{\ii n(\kk-\kappa_{\bm j})L},
\end{split}
\end{align}
which is Eq.~\eqref{EqEffRemainderReflection1} in the main text, with the amplitude 
\begin{align}
    \mathscr Z_{\bm j}(\bm r,\bm r')=\mathscr Z_{\kappa_{\bm j},\bm j}(\bm r,\bm r')=\phi_{\bm j}(\bm r)\,\phi_{\bm j}(\bm r'),
\end{align}
at the pole, in agreement with the result of Sec.~\ref{Sec:EffModelRemainder}, which was obtained there by matching the residues. Here $n$ counts the reflections, and for source and observation point at the center, $nL$ is the length of the corresponding path. The sum over $\bm j$ runs over all transverse indices and both parities of $q$, each represented by the pole closest to $\kk$. For points on the optical axis in 3D, only $\ell=0$ contributes. At the cavity center, $G_\kk(\bm\gamma_-(\bm s),0)=G_\kk(\bm\gamma_+(\bm s),0)$ by symmetry, such that the brackets in Eq.~\eqref{AppRemFamilies} vanish for even $q$, and only odd $q$ contributes.

\end{document}